\documentclass[12pt]{article}
\usepackage[margin=1in]{geometry}
\usepackage{amsmath,amssymb,amsthm,mathtools,booktabs,array,tabularx,enumitem,microtype}
\usepackage[T1]{fontenc}
\usepackage{lmodern}
\usepackage{tikz}
\usepackage[authoryear,round]{natbib}
\usepackage{setspace}
\usepackage[hidelinks]{hyperref}
\hypersetup{pdftitle={Public vs Private Communication in Bayesian Games},pdfauthor={Keita Kuwahara, Sho Mikami, and Yuichi Yamamoto},pdfkeywords={Information design, public communication, privacy, equilibrium selection, continuous actions}}
\allowdisplaybreaks[2]
\newtheorem{theorem}{Theorem}[section]
\newtheorem{proposition}[theorem]{Proposition}
\newtheorem{lemma}[theorem]{Lemma}
\newtheorem{corollary}[theorem]{Corollary}
\newtheorem{assumption}[theorem]{Assumption}
\theoremstyle{definition}

\theoremstyle{remark}

\newcommand{\E}{\mathbb E}
\newcommand{\Prb}{\mathbb P}
\newcommand{\R}{\mathbb R}
\newcommand{\1}{\mathbf 1}
\newcommand{\ind}{\perp\!\!\!\perp}

\newcommand{\Prob}{\mathbb P}

\newcommand{\one}{\mathbf 1}

\title{Public vs Private Communication in Bayesian Games\thanks{This work was supported by JST ERATO Grant Number JPMJER2301, Japan. Kuwahara and Yamamoto also acknowledge support from JSPS KAKENHI Grant Numbers JP26KJ0921 and JP25K04999, respectively.}}

\author{Keita Kuwahara\thanks{Graduate School of Economics, The University of Tokyo. E-mail: \href{mailto:kuke0303@g.ecc.u-tokyo.ac.jp}{kuke0303@g.ecc.u-tokyo.ac.jp}.} \and Sho Mikami\thanks{Graduate School of Economics, The University of Tokyo. E-mail: \href{mailto:mikami-sho910@g.ecc.u-tokyo.ac.jp}{mikami-sho910@g.ecc.u-tokyo.ac.jp}.} \and Yuichi Yamamoto\thanks{Department of Economics, The University of Tokyo. E-mail: \href{mailto:yyamamoto@e.u-tokyo.ac.jp}{yyamamoto@e.u-tokyo.ac.jp}.}}

\date{\today}
\begin{document}
\maketitle
\begin{abstract}
This paper considers information design when the designer observes players' private types. Assuming that the marginal type distribution is atomless and satisfies a certain absolute continuity condition, we show that any Bayes-correlated equilibrium in any finite-action game can be attained as a Bayesian--Nash equilibrium outcome under privacy-preserving public communication. So any equilibrium outcome induced by private communication is also achievable by public communication. In games with strategic complementarities, the smallest and largest equilibria induced by any private communication policy can be attained as the smallest and largest equilibria under some public communication policy, which means that the designer's optimal worst-case payoff under private communication is the same as that under public communication. A similar result holds even without strategic complementarities, if we restrict attention to private communication policies which satisfy a certain regularity condition. An application to regulatory disclosure shows that collecting confidential records can substitute for private communication and improve the targeting of information. We also establish similar irrelevance results for games with continuous actions.
\end{abstract}

\section{Introduction}\label{sec:introduction}

When a designer provides information to players in a Bayesian game, she may disclose the information publicly, or she may send different messages to different players in private. The latter communication technology may seem more powerful, because the designer can give different players different information and thereby induce them to choose different actions. For example, a financial regulator may wish to give different investors different information about the financial condition of a bank, so that investors do not all withdraw their funds even when the bank is vulnerable to a self-fulfilling run. Another potential disadvantage of public communication is a privacy concern; the information disclosed by the designer is often observable by outsiders, and these outsiders may learn confidential information of players from it. However, in practice,  there are situations in which public communication is preferred, for reasons such as the transparency of her policy. Also, there may be situations in which the designer does not have a private communication channel with each player, and hence needs to communicate publicly. So it seems important to understand how much we lose by using public communication instead of private communication. Our main result shows that for an economically relevant class of games, there is irrelevance between \textit{unrestricted private communication} and \textit{privacy-preserving public communication}, in that any equilibrium outcome under some private communication is also attainable under privacy-preserving public communication. So in the class of games we study,   the two potential disadvantages of public communication discussed above are absent, and public communication can be as effective as private communication.  

We consider an incomplete-information game with finitely many players, each of whom has private information about an economic state, her cost, her valuation, and so on. The designer knows players' types and has (possibly partial) information about an economic fundamental. This setup covers a range of economic applications, including a financial regulator who has access to confidential records of financial institutions, an organization which collects information from its members and makes an announcement to them, an employer who uses personnel records to give workers feedback on their relative performance, and a tax authority that uses tax returns to notify firms of discrepancies in reported revenues.\footnote{\citet{BN11} report that a German firm used its employees' individual performance records, each of which was known to the corresponding employee, to provide information about their relative productivity. \citet{BCLMM} study an employer's use of retirement savings records to inform employees about the saving decisions of their peers. \citet{CPS} report that the Ecuadorian tax authority notified firms of discrepancies between the revenues they reported and those reported by third parties.} To ensure that public communication does not compromise individual privacy, we require that an outsider who observes the public signal alone does not update her belief about any individual player's type. Formally, the public signal is required to be independent of each player's type (but not necessarily of the entire type profile). A public signal satisfying this requirement is called privacy-preserving.

Suppose that each player has finitely many actions, each player's type has an atomless distribution, and the joint distribution of types has a density with respect to the product of the marginal distributions. Under these assumptions, we show that every Bayes correlated equilibrium (BCE) of \cite{BM} can be implemented by a pure-strategy Bayes--Nash equilibrium (BNE) under a privacy-preserving public signal. The result allows for correlated types and arbitrary bounded measurable payoff functions.

Why do we have such a general irrelevance result? A key is that even if all players receive the same public signal, they may interpret it differently, depending on their own private information. This idea itself is not new.  For example, \cite{LS} show that a designer can reproduce private recommendations through a public announcement, provided that in addition to the original payoff-relevant type, each player can privately communicate with the designer prior to the public announcement and convey a randomly generated ``auxiliary type.'' Such prior private communication about auxiliary types is useful, because these types can be subsequently used for encrypting and decoding a private recommendation from the designer. A novelty of this paper is that we ask \textit{what the designer can do  when the information available to her is exogenously given}.  In particular, we do not allow players to provide additional information such as auxiliary types through prior private communication. Of course, the designer can still encrypt her private recommendation by using players' payoff-relevant types (rather than payoff-irrelevant auxiliary types) as encryption keys; but then the resulting public message may reveal additional  payoff-relevant information to players, which potentially undermines their incentives. Our theoretical contribution is to show how the designer can effectively communicate via a public signal, without sacrificing players' incentives or privacy, in such a restricted environment. We will illustrate our construction through an example in Section \ref{sec:proof-idea}.

A possible concern with the irrelevance result above is that the designer may be unable to control equilibrium selection. For example, a public signal which induces a desirable equilibrium may also induce an undesirable equilibrium, while the latter equilibrium may not be present under the original private communication policy. To address such a concern, in Section~\ref{sec:adversarial}, we establish an irrelevance result robust to such equilibrium selection. Specifically, by focusing on games with strategic complementarities, we show that given any private communication policy, there is a single privacy-preserving public signal such that the smallest and largest equilibria induced by this public signal yield outcomes equivalent to those attained by the smallest and largest equilibria under the original private communication. For the special case in which the designer's payoff is increasing in players' actions, this leads to irrelevance of the designer's worst-case payoff. That is, given any private communication policy, there is a privacy-preserving public communication policy under which the designer's worst equilibrium payoff under this public communication is the same as that under the original private communication. 

We also show that the irrelevance of the worst-case payoff extends to games without strategic complementarities, if we restrict attention to a special class of private communication which satisfies a condition called \textit{absolute continuity}. Absolute continuity is a familiar condition in the literature on the existence of Bayesian Nash equilibrium (\cite{MW}). We show that any private communication policy which satisfies absolute continuity can be replaced with  a (suitably chosen) privacy-preserving communication policy, as long as the designer's worst equilibrium payoff is concerned.

In Section~\ref{sec:stress}, we apply our results to a regulator who wishes to prevent a run on a financial institution. Our key finding is that the regulator can benefit from collecting the creditors' confidential assessments of the institution's financial condition even when she already knows the fundamental. The reason is that such additional information allows the regulator to target her messages more effectively. In particular, we identify conditions under which a public announcement based on the records prevents runs more often than any private communication policy based only on the fundamental.

With continuous actions, each player has infinitely many possible deviations. This means that there are infinitely many incentive conditions to be preserved when we construct an encryption system, which complicates our analysis. However, if each player's payoff is concave in her own action, her incentive compatibility condition is characterized by a simple first-order condition, which allows us to  establish positive results. For example, if we additionally impose a certain \textit{monotonicity condition} on players' payoffs, then  we can show that every BCE outcome can be approximated by exact equilibria under privacy-preserving public communication, just as in the finite-action case. The monotonicity assumption is satisfied in various economic examples, such as Cournot competition and the quadratic game of \citet{BM13}. We also show that the monotonicity assumption is dispensable if we focus on private communication policies which satisfy absolute continuity.

Our research question is closely related to that of \cite{LS}, who show that public communication can reproduce equilibrium outcomes attainable by private communication. As noted earlier, a critical difference is that they consider the case in which there is pre-communication about private auxiliary types, which can be subsequently used for encrypting and decoding a personal recommendation. In contrast, we ask what the designer can do when the information available to the designer is exogenously given. 

Our paper belongs to the literature on information design in Bayesian games. \citet{BM} characterize the set of outcomes which can arise as Bayes--Nash equilibria when players receive additional information, using the concept of BCE. We take their set of BCE outcomes as our benchmark, and ask whether it changes when the designer is required to communicate publicly and preserve individual privacy. \citet{BM13} consider the information design problem for quadratic games where the designer has access to each player's private information. Our result implies that, in the finite-player version of their model,  restricting the designer to privacy-preserving public communication does not reduce her optimal value. 

There is also a literature on information design when the designer cannot choose which equilibrium will be played. Under a dominance-state assumption, \citet{MOT} characterize the outcomes implementable in the smallest equilibrium of binary-action supermodular games. Their \href{https://www.oyama.e.u-tokyo.ac.jp/papers/MorrisOyamaTakahashiEcta24supp.pdf#page=11}{supplemental appendix} shows that private communication can improve the designer's guaranteed value. A similar result is obtained in the supplementary material of \citet{IP}, who study how a regulator can communicate with investors to coordinate their actions under adverse equilibrium selection. We show that the benefit of private communication under adversarial equilibrium selection vanishes if players have private information and the designer can use that information for communication.

Our paper also relates to the analysis of privacy-constrained disclosure. \citet{SY} study a stronger notion of privacy than ours, requiring that the disclosed signal reveal no information about protected characteristics jointly, rather than individually. Our 
notion of privacy is essentially the same as that of \citet{RRG}, who require the disclosed signal to be independent of each individual data sample, but not necessarily of the entire dataset. \citet{KM} also consider the same privacy notion in the context of optimal mechanism design with information disclosure. Our setup is different from that of \cite{KM}, because we take the game as fixed and ask whether the designer can effectively communicate via a public signal while preserving incentives under the original private communication.  

Our regulatory disclosure application is related to the literature on stress-test disclosure. \citet{GL} study disclosure in a model where transparency can destroy risk-sharing opportunities, and \citet{DLY} study how disclosure of bank-specific information influences systemic runs. \citet{CNZ} study how stress-test disclosure and anticipated bailouts influence the coordination of banks' risk-taking decisions. In a model with large investors, \citet{AZ} study persuasion when the investors have private information. In our model, the regulator can influence funding decisions without revealing anything about the fundamental to the market. We examine how much information she can reveal if she also wishes to inform the market while preventing inefficient runs. See \citet{GS} for a detailed review.

\section{Setup}\label{sec:model}

There are $n \geq 2$ players indexed by $i$, and a designer. Let \(\theta \in \Theta\) denote an economic fundamental, \(x_i\in X_i\) denote player \(i\)'s private information, and \(\omega \in \Omega\) denote the designer's private information. Let $x=(x_1,\ldots,x_n)$ denote a type profile. The joint distribution of \((\theta,\omega,x)\) is common knowledge. We assume that each player \(i\) observes only \(x_i\), while the designer observes \((\omega,x)\). Each player \(i\) chooses an action \(a_i\in A_i\). Given an action profile \(a=(a_1,\ldots,a_n)\), player \(i\)'s payoff is \(u_i(a,\theta,\omega,x)\), and the designer's payoff is \(W(a,\theta,\omega,x)\).

Since neither the players nor the designer has information about \(\theta\) beyond \((\omega,x)\), we can model this situation as a Bayesian game with state \(\xi=(\omega,x)\). Let \(P\) denote the marginal distribution of \((\omega,x)\). With a slight abuse of notation, we define player \(i\)'s payoff and the designer's payoff in this reduced-form game by
\[
u_i(a,\xi)
=
\mathbb{E}[u_i(a,\theta,\omega,x)\mid\omega,x]
\]
and
\[
W(a,\xi)
=
\mathbb{E}[W(a,\theta,\omega,x)\mid\omega,x],
\]
respectively. In what follows, we will work with this reduced-form Bayesian game.

A critical assumption in this setup is that the designer has access to the players' private information $x$. This assumption is motivated by various economic applications. Examples include a financial regulator with access to nonpublic information about banks (\cite{GL} and \cite{CNZ}), a trade association which collects private information from its member firms (\cite{BM13}), a data intermediary that collects and processes consumers' private information (\cite{BBG}), and a school-choice platform that uses applicants' private information to provide personalized advice on their application decisions (\cite{AKNZ} and \cite{EM}).

For the special case in which $\omega=\theta$, the designer knows both the fundamental $\theta$ and the players' private information $x$. This environment is what \cite{BM19} call \textit{omniscient information design}, and is treated as a leading case in their survey. At the other extreme, when $|\Omega|=1$, the designer has no information about the fundamental $\theta$ beyond $x$. This corresponds to the finite-player information-sharing arrangement discussed by \cite{BM13} when all firms transmit their private information to the intermediary (e.g., a trade association) without noise.

We consider two communication technologies. Under private communication, the designer draws a profile of messages $m=(m_1,\ldots,m_n)\in\prod_i M_i$, where $M_i$ is player $i$'s message space, according to a distribution $\pi(dm\mid\xi)$, and each player $i$ observes only her own message $m_i$, in addition to $x_i$. Under public communication, the designer draws a signal $s\in S$, where $S$ is the public signal space, according to $K(ds\mid\xi)$, and every player observes the same signal $s$, in addition to her own type. The designer commits to the communication policy before the state is realized, and the communication policy is common knowledge. All state, action, and message spaces are standard Borel. 

Given a communication policy, let $t_i$ denote player $i$'s entire information: $t_i=(x_i,m_i)$ under private communication and $t_i=(x_i,s)$ under public communication. Let $t=(t_1,\ldots,t_n)$, and let $\mathcal I_i$ denote the sigma-field generated by $t_i$. \textit{Player $i$'s strategy} $\sigma_i$ is a measurable mapping from player $i$'s information space to $\Delta(A_i)$, the set of probability distributions on $A_i$. A pure strategy assigns probability one to a single action for almost every $t_i$; for such a strategy we write $\sigma_i(t_i)\in A_i$ for that action. Write $\sigma=(\sigma_i)_{i=1}^n$ for a strategy profile. For a pure strategy profile, write $\sigma(t)=(\sigma_i(t_i))_{i=1}^n$ and $\sigma_{-i}(t_{-i})=(\sigma_j(t_j))_{j\ne i}$ for the prescribed action profiles. In proofs, we sometimes abbreviate the induced random actions by writing $a_i=\sigma_i(t_i)$ for a pure strategy. A strategy profile $\sigma$ is a \textit{Bayes--Nash equilibrium (BNE)} if, for each player and almost every realization of her information, her strategy maximizes her conditional expected payoff given the other players' strategies. A BNE is pure if every player's strategy is pure. 

Throughout this paper, we will maintain the following assumption on the type distribution. 

\begin{assumption}[Type distribution]\label{ass:records}
Every marginal $F_i$ of $x_i$ is atomless, and $F_x\ll\bigotimes_i F_i$.
\end{assumption}

The second requirement in this assumption is that the joint distribution of $x$ be absolutely continuous with respect to the product of the marginal distributions of $x_i$. This allows ordinary correlation across players' types. This condition rules out certain extreme forms of correlation. For example, if two players $i$ and $j$ always have the same type so that $x_i=x_j$ with probability one, the assumption above is not satisfied.\footnote{ This assumption is stronger than necessary for most of our results. Suppose that each player $i$'s type can be written as $x_i=(z_i,\varepsilon_i)$, and that there are atomless probability measures $\mu_i$ such that
\[
 P_{z,\varepsilon}\ll
 P_z\otimes\bigotimes_i\mu_i.
\]
Then all our results, except the ones which impose the absolute continuity (\ref{eq:adversarialAC}), continue to hold. This weaker assumption allows, for example, players' types to have a common component $z =z_i$.}

In particular, under this assumption, the opponents $-i$  face uncertainty about player $i$’s type $x_i$ even after they know their own types $x_{-i}$, and think that $x_i$ is continuously distributed. As we will show in the proof of the main theorem,  the designer can exploit this feature to encrypt her personal recommendation to player $i$ using $x_i$ as an encryption key exclusive for player $i$, while preserving the opponents’ incentives.

A public signal $s$ (and the public communication policy generating it) is  \emph{privacy-preserving} if
\begin{equation}\label{base:eq:privacy}
 s\ind x_i\quad\text{for every }i.
\end{equation}
Intuitively, an outside observer who knows only the public signal does not learn anything about any particular player's type. This requirement protects individual privacy but does not preclude disclosure of information about the joint type profile. Note also that a player who observes both her own type and the public signal may learn about the other players' types. Hence different players may have quite different posterior beliefs even though they all observe the same public signal. As discussed in the introduction, this is a key property which we will exploit. 

We call a joint distribution $\nu$ of the whole state $\xi$ and the action profile $a$ an \textit{outcome}, or a \textit{state--action law}. An outcome $\nu$ is a \textit{Bayes correlated equilibrium (BCE)} if the marginal distribution of $\xi$ coincides with $P$ and, for each player $i$ and every measurable deviation $\sigma_i:X_i\times A_i\to A_i$, it satisfies the obedience condition
\begin{equation}\label{base:eq:obedience}
 \E[u_i(a,\xi)-u_i(\sigma_i(x_i,a_i),a_{-i},\xi)\mid x_i,a_i]\geq0
 \quad\text{almost surely}.
\end{equation}
As shown by \cite{BM}, the set of BCE outcomes is exactly the set of BNE outcomes under private communication. 


\section{Main Theorem}\label{sec:finite}
\subsection{Irrelevance for Games with Finite Actions}

Our main result is:

\begin{theorem}[Equivalence of private and public communication]\label{base:thm:main}
Suppose that Assumption~\ref{ass:records} holds and each player has finitely many actions. Then every BCE outcome can be attained by a pure-strategy BNE under a privacy-preserving public signal. Also, the public signal $s$ and the implementing pure BNE $\sigma$ can be chosen so that $s$ is independent of $\sigma(t)$. 
\end{theorem}

This theorem establishes that the sets of BCE outcomes, BNE outcomes under privacy-preserving public communication, and BNE outcomes under unrestricted private communication coincide. Hence the designer can restrict attention to privacy-preserving public communication without loss of generality, as far as outcome implementability is concerned. Independence of $s$ from $\sigma(t)$ means that an outside observer who observes only the signal learns nothing about the action profile played in the implementing equilibrium. 

In the proof, we construct a sequence of binary public signals sent by the designer. A standard binary-expansion argument shows that such a signal sequence is effectively replaced by a single signal $s$ uniformly distributed on $[0,1]$. So for the theorem above, without loss of generality, we can focus on public communication where the designer sends a single signal which follows the uniform distribution on $[0,1]$.

The following corollary shows that, with an additional assumption, we can strengthen the independence property stated in the theorem above. 

\begin{corollary}[Strong independence]\label{base:cor:generalstate}
Suppose that, in addition to the assumptions of Theorem~\ref{base:thm:main}, we have $P_{x,\omega}\ll P_x\otimes P_\omega$. (This holds if $\omega$ is countably valued.) Then the public signal $s$ and the implementing pure BNE $\sigma$ in Theorem~\ref{base:thm:main} can be chosen so that $s$ is independent of $(\omega,\sigma(t))$ jointly.
\end{corollary}

The additional assumption $P_{x,\omega}\ll P_x\otimes P_\omega$ requires that the conditional distribution of $\omega$ given $x$ be absolutely continuous with respect to its marginal distribution for almost every $x$. This does not rule out correlation between the state $\omega$ and private information $x$. Independence of $s$ from the pair $(\omega,\sigma(t))$ ensures that observing the signal does not change outsiders' beliefs about $\omega$, either before or after they observe the equilibrium actions. For the special case of the omniscient designer (i.e., $\omega=\theta$), this means that outsiders cannot learn the fundamental $\theta$ from the public signal $s$.

The formal proofs of Theorem~\ref{base:thm:main} and Corollary~\ref{base:cor:generalstate} are in Appendix~\ref{app:finiteproofs}.

\subsection{Proof Idea of Theorem~\ref{base:thm:main}}

\label{sec:proof-idea}

We will illustrate the main idea of our proof using an example. There are two players, whose types $x_1,x_2\in[0,1]$ are independently and uniformly distributed. The designer knows them, while each player knows her own. The designer also knows the state $\omega \in \{-1,1\} $, which takes either value with equal probability and is independent of the private information $(x_1,x_2)$. Actions are binary, so that $A_1=\{-1,1\}$ and $A_2=\{0,1\}$.

The payoffs are
\[
 u_1(a,x)= a_1 (1_{x_2\leq x_1 } -x_1),
 \qquad
 u_2(a,x)= a_1a_2 1_{x_1\leq x_2}. 
\]
Suppose that the designer always sends the same recommendation
$\ell_2=0$ to player 2 while her recommendation to player $1$ is $\ell_1=\omega$. That is, the designer wants player $1$'s action to match the state. 
Following such a recommendation is a BNE. Indeed, for player $1$, the payoff difference between the two actions is
\[ u_1(1,a_2,x) - u_1(-1,a_2,x) = 2(1_{x_2\leq x_1 } -x_1). \]
Regardless of her type $x_1$ and recommendation $\ell_1$, player $1$ thinks that the probability of $x_2\leq x_1$ is exactly $x_1$, and hence the expected value of the difference above is zero. Hence player $1$ is indifferent between the two actions. For player $2$, regardless of her private information $x_2$, following the recommendation and choosing $a_2=0$ yields a payoff of zero, while the expected payoff from deviating to $a_2=1$ is also zero. Hence she is also indifferent. Our goal is to show that this BNE outcome is also attainable by a  BNE under some public communication technology.

\paragraph{Communication mechanism and fictitious types} 
We will consider public communication which takes the following form. Suppose that, in addition to observing player $2$'s actual type $x_2$, the designer independently draws $N-1$ fictitious types of
player $2$ from the uniform distribution on $[0,1]$. Then she randomly permutes these $N$ types (one of which is the true type and the remaining ones are fictitious types) to obtain a list $Y=(y_1,\ldots,y_N)$. Let $J$ denote the index of the actual type, i.e., $y_J=x_2$. With this permutation, even if we told player $1$ the entire list $Y$, she would think that each of the $N$ types is equally likely to be the actual type. This property will play an important role in the following analysis. 

Given such a list $Y$ and an index $J$, the designer sends a binary public signal $s\in\{-1,1\}$ according to
\begin{equation}
\label{stochastic-communication}
s=
\begin{cases}
 e(x_1)\ell_1    & \text{with prob }q_J(x_1)\\
 1 \textrm{ or } -1 \textrm{ with a fair coin}& \text{with prob }1-q_J(x_1)
 \end{cases}. 
\end{equation}
Here, $e:[0,1]\to\{-1,1\}$ is an \textit{encryption key}, which is a function of player $1$'s type $x_1$ and takes either $1$ or $-1$. As we will show, the designer can confidentially tell her recommendation to player $1$ using this key, even though she can send only a public message.  $q_n: [0,1]\to [0,1]$ is a \textit{precision function}, which represents the informativeness of the public signal $s$ when player $1$'s type is $x_1$ and the index for the actual type is $J = n$. 

To see how this communication mechanism (\ref{stochastic-communication}) works, pick a function $e$ in such a way that $\Pr(e(x_1)=1)=\Pr(e(x_1)=-1)=1/2$, so from player $2$'s point of view, the chances of $e(x_1)=1$ and $e(x_1)=-1$ are fifty-fifty. Set $q_n(x_1)= 1$ for all $n$ and $x_1$, so that the designer simply sends the public signal $s = \ell_1 e(x_1) $ with probability one. In this case, player $1$ can identify the original message $\ell_1$ from the public signal $s$, using the formula $\ell_1=s/e(x_1)$. On the other hand, player $2$ does not know the encryption key $e(x_1)$, and hence she learns nothing about the original message $\ell_1$ from $s$. We will call this the \textit{full-precision encryption mechanism}; player $1$ successfully decodes the original message $\ell_1$ from the public signal $s$, while player $2$ receives no information about $\ell_1$. 

When we set $q_n(x_1)<1$, with probability $1-q_n(x_1)$, the public signal $s$ is determined by a fair coin, so it contains less information about the original message $\ell_1$. In particular, when $q_n(x_1)=0$, the public signal $s$ conveys no information about $\ell_1$. This is why the function $q$ is called a precision function. In what follows, we will explain that the original BNE can be reproduced by the public communication with this structure, by choosing an appropriate encryption key $e$ and precision functions $q_n$.

\paragraph{Failure of full-precision encryption}
Pick an arbitrary encryption key $e$ as above. Set $q_n(x_1)=1$ for all $n$ and $x_1$, so that the signal $s$ has full precision about $\ell_1$, i.e.,  player $1$ can successfully decode the original message $\ell_1$ from the public signal $s$. 

Unfortunately, this full-precision encryption does not preserve player $2$'s incentive. The reason is that this encryption creates a new correlation between player $1$'s type $x_1$ and the recommendation $\ell_1$ conditional on the public signal $s$, which influences player $2$'s expected payoffs. To be more precise, suppose that player $2$'s type is $x_2$ and she observes a public signal $s$. Since she understands that
the opponent is going to choose the action $a_1=\ell_1=s/e(x_1)$, her expected payoff from deviating to $a_2=1$ is
\[
 \int_0^{x_2}\frac{s}{e(x_1)}\,dx_1. 
\]
Accordingly, for player $2$ to be indifferent between the two actions, the function $f(x_2)=\int_0^{x_2}\frac{1}{e(x_1)}\,dx_1$ must be constant and take the value zero for all $x_2$. However, this is impossible
regardless of the specification of $e$, since we have $f^{\prime}(x_2)=\frac{1}{e(x_2)}\in \{-1,1\}$ for almost every $x_2$, which means that the function $f$ cannot be constant.

\paragraph{Small correction to rows}
We will now show that the problem can be resolved by making a small modification to the precision function $q_n$ and choosing an appropriate encryption key $e$. 

A major complication is that we need to find a modification under which player $2$'s indifference condition is recovered, while player $1$'s incentive is maintained.  To do so, we fix a list $Y$, which consists of the true type $x_2$ and many fictitious types, and consider the following table, which has  a continuum of rows indexed by player $1$'s type $x_1$ and $N$ columns indexed by each type $y_n$ in the list $Y$. Each cell describes the corresponding value $e(x_1)q_n(x_1)$. 
\[
 \begin{array}{c|cccc}
     &  y_1         &y_2&\cdots&y_N\\ \hline
 x_1 &e(x_1)q_1(x_1)&e(x_1)q_2(x_1)&\cdots&e(x_1)q_N(x_1) \\ 
 x_1^{\prime} &e(x_1^{\prime})q_1(x_1^{\prime})&e(x_1^{\prime})q_2(x_1^{\prime})&\cdots&e(x_1^{\prime})q_N(x_1^{\prime}) \\ 
\vdots
 \end{array}
\]

Using this table, we will choose the communication mechanism (i.e., the encryption key $e$ and the precision functions $ q_n$) in two steps. In the first step, we choose the precision function $q_n(x_1)$ carefully, so that  a \textit{stronger version of player $1$'s incentive condition}, which is robust to a choice of the encryption key $e$, is satisfied.  Recall that in our communication mechanism,  the designer sends the encrypted recommendation \(s=\ell_1 e(x_1)\) with probability \(q_J(x_1)\), while she determines \(s\) by tossing a fair coin with the remaining probability. Let $E$ denote the former event where the designer sends the intended message. Then for each row (or each type $x_1$), we choose $(q_n(x_1))_{n}$ in such a way that it solves 
\begin{equation}
\label{equation:row-primitive}
   E[ u_1(1, a_2, x) - u_1(-1, a_2, x) \mid x_1, \ell_1, Y, E] =0, 
\end{equation}
i.e., player $1$ would be indifferent even if she were told that the designer's original recommendation is $\ell_1$, the realized list is $Y$, and the event $E$ occurred so that the designer did not use a fair coin. Note that if player $1$ were told that the list is $Y$ and the event $E$ occurred, she would learn the opponent's type $x_2$ from it, and attach probability proportional to $q_n(x_1)$ to each type \(y_n\) being the actual type. Hence (\ref{equation:row-primitive}) can be simplified as 
\begin{equation}
\label{equation:row}
 \frac1N\sum_{n=1}^N \bigl(\mathbf{1}_{\{y_n\leq x_1\}}-x_1\bigr)q_n(x_1)=0. 
\end{equation}

As we show in the proof, this condition (\ref{equation:row}) automatically implies  player $1$'s  incentive compatibility in the usual sense \textit{for any choice of the encryption key $e$}. That is, player $1$ is indifferent conditional on any $(x_1,s,\ell_1)$, given any encryption key $e$. This property is critical,
because later in the proof, we will choose the encryption key $e$ in such a way that player $2$'s incentive is recovered. The robustness property here ensures that this choice of $e$ does not influence player $1$'s incentive. 

Also, when $N$ is sufficiently large, this stronger incentive condition (\ref{equation:row}) can be satisfied \textit{with little cost of signal precision}. That is, with high probability (i.e., for most realizations of the list $Y$), the precision function $q_n(x_1)$ takes a value close to one for all $n$. The reason is that (\ref{equation:row}) is approximately satisfied by setting \(q_n(x_1)=1\) for all \(n\); this follows from the law of large numbers, which ensures that for each \(x_1\in(0,1)\), the empirical distribution of $y_n$ is close to the actual distribution of $x_2$. Hence we can satisfy (\ref{equation:row}) exactly by slightly reducing the precision for those types which are overrepresented in the list.

\paragraph{Small correction to columns}
Now we will choose the encryption key $e$ in such a way that player $2$'s incentive is recovered, while player $1$'s incentive is unaffected. For this, it is useful to generalize the notion of encryption key and communication mechanism. So far, we have considered a function $e$ whose value is either $-1$ or $1$. Now we consider a more general function $e: [0,1] \to [-1,1]$, which can take any value in the interval $[-1,1]$.  Consider the communication mechanism in which the designer sends the public message $s$ according to  
\begin{equation}
\label{stochastic-communication-2}
s=
\begin{cases}
 \textrm{sgn}(e(x_1))\ell_1    & \text{with prob }|e(x_1)|q_J(x_1)\\
 1 \textrm{ or } -1 \textrm{ with a fair coin}& \text{with prob }1-|e(x_1)|q_J(x_1)
 \end{cases}. 
\end{equation}
Note that when $e(x_1)$ takes values from $\{-1,1\}$, this mechanism reduces to the original mechanism (\ref{stochastic-communication}).

Recall that, under the full-precision encryption discussed earlier, there was a continuum of player $2$'s incentive constraints, one for each possible type $x_2$, and no encryption key $e$ could satisfy them simultaneously. We avoid this problem by imposing only \textit{finitely many incentive conditions} for each list $Y$.

Specifically, we will consider the following, \textit{stronger version of player $2$'s incentive compatibility}: Given a list $Y=(y_1,\cdots,y_N)$, 
\begin{equation}
\label{equation:column-primitive}
 E[ u_2(\ell_1,1,x) - u_2(\ell_1,0,x) \mid x_2,Y,J=n,s] =0
 \qquad\text{for each } n=1,\ldots,N \textrm{ and } s.
\end{equation}
That is, expecting that player $1$ successfully decodes the original recommendation (which will actually happen with probability one), player $2$ would be indifferent even if she were told that the list is $Y$ and the index is $J=n$. 

To compute the left-hand side of (\ref{equation:column-primitive}), note that 
\begin{align*} 
\Pr(\ell_1=1\mid x_1,Y,J=n,s)
&=\frac{
\Pr(s\mid x_1,Y,J=n,\ell_1=1)
\Pr(\ell_1=1\mid x_1,Y,J=n)}{\Pr(s\mid x_1,Y,J=n)} \\
&=\frac{\frac{1+se(x_1)q_n(x_1)}{2}
\cdot\frac12}{\frac12} \\
&=\frac{1+se(x_1)q_n(x_1)}{2}.
\end{align*}
Similarly, $\Pr(\ell_1=-1\mid x_1,Y,J=n,s)=\frac{1-se(x_1)q_n(x_1)}2$. Taken together,  
\[ E[\ell_1\mid x_1,Y,J=n,s]=se(x_1)q_n(x_1). \] 
Then, since $u_2(\ell_1,1,x) - u_2(\ell_1,0,x) =\ell_1 {1}_{x_1\leq x_2}$, the incentive condition (\ref{equation:column-primitive}) reduces to 
\begin{equation}
\label{equation:column}
 \int_0^{y_n}e(x_1)q_n(x_1)\,dx_1=0
 \qquad\text{for each } n=1,\ldots,N.
\end{equation}

We will show that this system (\ref{equation:column}) can be satisfied by a suitable choice of the encryption key $e$. Our starting point is that, for any $N$, this incentive condition (\ref{equation:column}) is approximately satisfied by a simple encryption key. Given player $1$'s type $x_1$, consider its binary expansion $x_1=0.x_1^1x_1^2x_1^3\cdots$, where $x_1^m$ is either zero or one for each $m$. Then given a natural number $m$, consider the encryption key $e_m:[0,1]\to \{-1,1\}$ defined as 
\[
 e_m(x_1)=(-1)^{x_1^m} \quad \forall x_1.
\]
For sufficiently large $m$, this encryption key $e_m$ takes the values $1$ and $-1$ alternately on increasingly short intervals. Hence, for any integrable function $g$, we have 
\[
\lim_{m\to\infty} \int_0^1 e_m(x_1)g(x_1)\,dx_1 = 0.
\]
In particular, given any realized list $Y=(y_1,\cdots,y_N)$, 
\[
\lim_{m\to\infty} \int_0^1 e_m(x_1)1_{x_1 \leq y_n}q_n(x_1) \,dx_1 = 0 \qquad \forall n =1,\cdots,N.
\]
Accordingly, (\ref{equation:column}) is approximately satisfied for $e_m$ with sufficiently large $m$.

Then a standard continuity argument ensures that, given each list $Y=(y_1,\cdots,y_N)$, there is an encryption key $e_{m}^Y(x_1)$ which exactly satisfies the incentive condition (\ref{equation:column}) and is close to $e_{m}$.\footnote{ See the projection and rescaling argument in the formal proof.  } Here the superscript $Y$ indicates that different lists $Y$ induce different systems  (\ref{equation:column}), so that a solution to the system depends on $Y$. Hence in our communication mechanism, the designer uses different encryption keys $e_{m}^Y$ depending on the realized lists $Y$. Also, as we show in the proof, these different encryption keys $(e_{m}^Y)_Y$ can be constructed by perturbing the same encryption key $e_{m}$. On top of that, our strong incentive condition (\ref{equation:row}) ensures that player $1$'s incentive is preserved under this choice of $e$. 


The resulting  encryption system allows  player $1$ to successfully decode the original message $\ell_1$ with probability close to one. This is so because, for most realized lists $Y$, (i) the probability $|e_m^Y(x_1)|q_J(x_1)$ of the designer sending the actual recommendation $s = \textrm{sgn}(e_m^Y(x_1))\ell_1$ is close to one,  and (ii) although player $1$ does not observe the list $Y$ and hence does not know $e_{m}^Y(x_1)$, we have $\textrm{sgn}(e_{m}^Y(x_1)) = \textrm{sgn}(e_{m}(x_1))$, so that player $1$ can successfully decode the message using $\textrm{sgn}(e_{m}(x_1))$. Of course, there is a small chance that player $1$ fails to decode the original message (this happens conditional on a rare draw of $Y$). However, as we show in the proof, by letting the designer send similar messages repeatedly, we can ensure that the message $\ell_1$ is successfully transmitted with probability one.

In general games, the designer may have to preserve several expected payoff differences for each type and recommendation, while conveying recommendations to several players. Lemma~\ref{lem:localcorrection} in the proof shows how to correct the rows and columns when each involves finitely many such restrictions, which generalizes the argument presented here.

\section{Adverse Equilibrium Selection}
\label{sec:adversarial}

One may be concerned that, even though the public signal constructed in Theorem~\ref{base:thm:main} has an equilibrium which is desirable for the designer, it may also have other equilibria which are much less desirable. For example, consider a financial regulator who wishes to prevent a self-fulfilling run. Even if the regulator can find a public disclosure policy under which investors do not withdraw in one equilibrium, the same policy may induce another equilibrium in which all investors withdraw. This section studies whether restricting the designer to public communication has a cost when she evaluates an information structure by its worst equilibrium. Following the literature (e.g., \citealp{MOT,IP}), we start by focusing on games with strategic complementarities.

\subsection{Smallest Equilibrium under Strategic Complementarities}
\label{sec:strongfull}

Suppose that each player $i$ has a finite, ordered action set $A_i$, with smallest action $\underline a_i$. We assume that payoffs have \textit{increasing differences}: for every $i$, every state $\xi$, and every pair of action profiles $a,a^{\prime}$ satisfying $a_j^{\prime}\geq a_j$ for all $j$,
\[
u_i(a_i^{\prime},a_{-i}^{\prime},\xi)-u_i(a_i,a_{-i}^{\prime},\xi)
\geq u_i(a_i^{\prime},a_{-i},\xi)-u_i(a_i,a_{-i},\xi).
\]

Fix a communication policy (either private or public) and let $t_i$ be player $i$'s information, as defined in Section~\ref{sec:model}. A pure BNE $\underline{\sigma}$ is called the \textit{smallest equilibrium} if $\underline{\sigma}_i(t_i)\leq\sigma_i(t_i)$ 
holds almost surely, for every pure BNE $\sigma$ under the same policy and every $i$. Under increasing differences, the smallest equilibrium exists. Indeed, the smallest equilibrium can be found by solving the following \textit{lower best-response iteration}. Set $\sigma_i^0(t_i)=\underline a_i$ for every $i$, and let
\[
 \sigma_i^{r+1}(t_i)=\min\left(\operatorname*{arg\,max}_{a_i\in A_i}
 \E[u_i(a_i,\sigma_{-i}^r(t_{-i}),\xi)\mid t_i]\right), 
\]
i.e., $\sigma_i^{r+1}(t_i)$ is the lowest action within the best-response set against $\sigma_{-i}^r$. In Appendix~\ref{app:extremal}, we show that this iteration indeed yields the smallest equilibrium. 

Reversing the action order, we define the \textit{largest equilibrium} $\overline{\sigma}$ analogously to the smallest equilibrium. Under increasing differences, the largest equilibrium also exists, and the actions induced by every equilibrium, including mixed equilibria, lie almost surely between $\underline{\sigma}(t)$ and $\overline{\sigma}(t)$. Hence, the equilibrium is unique if and only if the smallest and largest equilibria coincide.

The following theorem extends the equivalence between private and public communication established in Section~\ref{sec:finite} to outcomes induced by the smallest equilibrium.

\begin{theorem}[Adversarial irrelevance]\label{thm:strongfull}
Maintain Assumption~\ref{ass:records}. Suppose that each player has a finite ordered action set and payoffs have increasing differences. For every unrestricted private communication policy, there is a privacy-preserving public communication policy such that  the outcomes of the smallest and largest equilibria under public communication are the same as those under private communication. 
\end{theorem}

This theorem shows that the designer's access to players' private information has a substantial impact on the relative ranking of private and public communication under adversarial equilibrium selection. As we noted in the introduction, \citet{MOT} and \citet{IP} consider the case in which the designer does not share any information with players prior to communication, and show that private communication performs better than public communication.

The proof of the theorem can be found in Appendix~\ref{app:adversarialproofs}, and its idea is as follows. Pick a private communication technology, and consider the lower best-response iteration presented above. Since the action set is finite, player~$i$'s action $\sigma_i^{r}(t_i)$ can increase only finitely many times for almost every $t_i$. Hence, her entire iteration path can be described by recording the rounds in which her action strictly increases and the updated action at each such round. To implement the smallest equilibrium under public communication, we let the designer tell this record to each player through a public signal, while preserving both the incentive to choose the terminal action and the incentives to increase her action along the way; the communication protocol presented in Section~\ref{sec:proof-idea} ensures that such communication is indeed possible. Under this communication technology, the iteration of the lowest best response proceeds exactly as in the case of private communication, and hence yields the same smallest equilibrium.\footnote{   In fact, we establish a more general result in the proof, based on the argument above. Specifically, we show that the set of interim correlated rationalizable actions under private communication can be reproduced under public communication, for general games which need not have increasing differences. }

\subsection{General Games}\label{sec:generaladversarial}

The results in the preceding subsection rely on the assumption of increasing payoff differences. For general games, the smallest equilibrium need not exist, so we consider adversarial selection in terms of the designer's payoff. Specifically, given any communication policy $\rho$ admitting a BNE, let
\[
 V(\rho)=\inf_{\sigma\in\mathrm{BNE}(\rho)}\E_{\rho,\sigma}[W(a,\xi)]
\]
be the designer's guaranteed payoff, where the infimum is taken over all BNE given $\rho$, including mixed equilibria. 
We will show that a similar irrelevance result holds for this guaranteed payoff, provided that we focus on a restricted class of private communication technologies. Throughout this subsection, the action set $A_i$ need not be finite.

A private communication policy $\pi$ provides \textit{absolutely continuous information} if the joint distribution of players' information $t_i=(x_i,m_i)$ satisfies
\begin{equation}\label{eq:adversarialAC}
 P_t\ll\bigotimes_i P_{t_i}.
\end{equation}
Under Assumption~\ref{ass:records}, this condition is satisfied whenever the private message spaces are finite or countable. Note that absolute continuity of the joint distribution of initial types alone does not imply \eqref{eq:adversarialAC}, since the designer may send correlated messages with a singular joint distribution.

The absolute continuity condition above is familiar in the literature on the existence of Bayesian Nash equilibria. The existence result of \cite{MW} assumes precisely this condition. Without this condition, a BNE need not exist, even when each player has finitely many actions (\cite{Simon} and \cite{Hellman}). Also, this condition ensures a certain continuity of the equilibrium set, which turns out to be useful for our analysis.\textit{ More formally, this condition ensures upper hemicontinuity of the set of $\varepsilon$-BNE in the limit as $\varepsilon$ goes to zero.  }

The following theorem establishes adversarial irrelevance for the classical class of information structures under which BNE existence is guaranteed. It also shows that a finite-valued public signal is sufficient. 

\begin{theorem}[Adversarial irrelevance for general games]\label{thm:generaladversarial}
Maintain Assumption~\ref{ass:records}. Suppose that each $A_i$ is a nonempty compact metric space, the players' payoffs are bounded, jointly measurable, and continuous in $a$ for almost every $\xi$, and the designer's payoff is bounded, jointly measurable, and lower semicontinuous in $a$ for almost every $\xi$. For every private communication policy $\pi$ satisfying \eqref{eq:adversarialAC} and every $\varepsilon>0$, there is a finite-valued privacy-preserving public communication policy $K$ such that
\[
 V(K)\geq V(\pi)-\varepsilon.
\]
Consequently,
\begin{equation}\label{eq:generaladversarialvalues}
 \sup_{\pi}V(\pi)
 =\sup_{\pi^{\prime}}V(\pi^{\prime})
 =\sup_{K}V(K)
\end{equation}
where $\pi$ ranges over all absolutely-continuous private communication policies, $\pi^{\prime}$ ranges over all private communication policies with a finite message space, and $K$ ranges over privacy-preserving public communication policies with a finite message space. 
\end{theorem}

In the proof, 
we first discretize each player's private information and message. We then construct a finite public signal from which each player can recover her discretized message with high probability. A key property of our construction is that the likelihood of each public signal realization is approximately a product of individual likelihoods, each depending only on one player's type and discretized message. This property allows us to associate each equilibrium under public communication with a distribution over strategy profiles in the original game under private communication whose average regret is small. Under absolute continuity, profiles with small regret give the designer at least her worst equilibrium payoff up to a small error, which implies the result we want.

The next lemma shows that imposing absolute continuity on the communication technology is without loss when the players' payoffs exhibit increasing differences and the designer's objective is monotone. 

\begin{lemma}[Finite approximation under strategic complementarities]\label{lem:monotonefiniteprivate}
Maintain Assumption~\ref{ass:records}. Suppose that each $A_i$ is a nonempty compact subset of $\R$, and that the players' payoffs are bounded, jointly measurable, continuous in $a$ for almost every $\xi$, and have increasing differences. Suppose also that the designer's payoff $W(a,\xi)$ is bounded, jointly measurable, lower semicontinuous and nondecreasing in $a$. Then for every private communication policy $\pi$, there is a sequence $(\pi_k)_{k}$ of finite-valued private communication policies such that 
\[
 \liminf_{k\to\infty} V(\pi_k)\geq V(\pi).
\]
The same result holds if $W$ is nonincreasing rather than nondecreasing.
\end{lemma}

The next corollary shows that when private communication induces a unique pure equilibrium (and no other BNE), finite public communication can approximate not only the designer's guaranteed payoff but also the equilibrium outcome itself, uniformly across all BNE. Again, the proof can be found in Appendix~\ref{app:adversarialproofs}.

\begin{corollary}[Irrelevance with a unique equilibrium]\label{cor:finiteunique}
Maintain the assumptions of Theorem~\ref{thm:generaladversarial}. Suppose that a private communication policy $\pi$ induces a unique BNE, which is pure. Let $a^*$ denote the actions induced by this BNE. Assume that either $\pi$ satisfies \eqref{eq:adversarialAC} or each $A_i$ is a nonempty compact subset of $\R$ and the players' payoffs have increasing differences. Then, for every compatible metric $d_A$ on $A$ and every $\varepsilon>0$, there is a finite-valued privacy-preserving public signal and a coupling with the original private information structure, with the same state $\xi$, such that every BNE under the public signal induces an action profile $\widehat a$ satisfying
\[
 \E[d_A(\widehat a,a^*)]<\varepsilon.
\]
\end{corollary}

One may wonder whether absolute continuity can be dispensed with, at least when action spaces and the space of payoff-relevant fundamentals are finite. The following proposition shows that this is not the case. The proof is given in Appendix~\ref{app:generaladversarial}.

\begin{proposition}[Role of absolute continuity]\label{prop:generaladversarialgap}
There is a Bayesian game satisfying Assumption~\ref{ass:records}, with finite action sets, a finite-valued $\omega$, and bounded payoffs that depend only on $(a,\omega)$, such that
\[
 \sup_{\pi\,\text{unrestricted}} V(\pi)=1
 \quad\text{and}\quad
 \sup_{\pi\,\text{absolutely continuous}} V(\pi)=0.
\]
Here, in taking the supremum over unrestricted private communication, we restrict attention to policies admitting a BNE.
\end{proposition}

\subsection{Application: Regulatory Disclosure and Funding Runs}
\label{sec:stress}

Financial regulators collect confidential information from financial institutions and use public disclosure to influence market participants' behavior. We examine whether access to creditors' private information eliminates the need for private communication and whether it is valuable even when private communication is unrestricted. We also study how much information the regulator can disclose about the fundamental while preventing funding runs. All the proofs are in Appendix~\ref{app:gaussianstress}.

\subsubsection{Model}\label{sec:gaussianstress}

Following \cite{RV}, we study the possibility of a run by wholesale creditors. 
Consider a financial institution which relies on short-term funding from $n\geq2$ regulated financial institutions, supervised by a common regulatory authority. Each creditor privately assesses the creditworthiness of the borrowing institution and decides whether to roll over her lending ($a_i=1$) or withdraw ($a_i=0$).\footnote{For evidence on the sensitivity of interbank lending to counterparty risk during the financial crisis, see \citet{AKS}.} We assume an omniscient designer, and the fundamental $\omega=\theta$ takes three values $\theta_B<\theta_M<\theta_H$, abbreviated $B,M,H$. At $B$ the borrowing institution is insolvent and collapses irrespective of funding decisions. At $H$ it survives irrespective of those decisions. At $M$ it is viable but vulnerable to a run; it collapses if at least $k$ creditors withdraw, where $1\leq k\leq n-1$. Write $m=n-k+1$ for the number of creditors that must maintain funding for survival at $M$. Payoffs are
\[
 u_i(1,a_{-i},\xi)=\1_{\{\mathrm{survival}\}},\qquad
 u_i(0,a_{-i},\xi)=1-c, 
\]
where survival in the first expression is evaluated at $(1,a_{-i})$ and $c \in (0,1)$ is the cost of withdrawal.\footnote{A similar payoff structure is used by
\citet{AGM} in their analysis of rollover risk in
interbank lending markets. In particular, their
foreclosure game in Section~3.1 corresponds to our
game in state $M$, up to a normalization of payoffs
and differences in the specification of private
information.} Thus funding at $M$ is profitable if at least $m-1$ other creditors fund. The game has increasing differences, and the smallest funding equilibrium minimizes survival. We exclude $m=1$, where revealing whether the borrower is insolvent suffices for full stabilization, i.e., survival at $M$ almost surely in every equilibrium.

Institution $i$ observes the confidential record
\[
 x_i=\theta+\sigma_x\epsilon_i,\qquad
 \epsilon_i\overset{\mathrm{iid}}{\sim}N(0,1),\quad \sigma_x>0,
\]
where the noises are independent of $\theta$. One may think of \(x_i\) as institution \(i\)'s internal assessment of the creditworthiness of the borrowing institution. These assessments are informative about all three regimes.

The regulator observes $\theta$, and in the record-dependent environment she also observes $x=(x_1,\ldots,x_n)$. Access to $x$ is motivated by supervisory reporting, although
observing all private information is an idealization.\footnote{
For example, the Federal Reserve's \href{https://www.federalreserve.gov/apps/reportingforms/Report/Index/FR_2052a}{FR 2052a} collects
confidential information about funding and liquidity exposures
of supervised institutions. More directly related to our model,
Schedule H.1 of the Federal Reserve's \href{https://www.federalreserve.gov/apps/reportingforms/Report/Index/FR_Y-14Q}{FR Y-14Q} requires reporting
institutions to report their internal risk ratings of borrowers,
including those associated with certain loans to banks.
Using corporate loan data from the same schedule,
\citet{HW} show that banks' internal assessments of default
probabilities contain information useful for predicting
subsequent defaults beyond that contained in observable
borrower and loan characteristics.
} Before observing her information, the regulator commits either to a public report $R$ or to private messages. Her objective is to maximize the chance of survival at the smallest equilibrium. We take access to records and other regulatory instruments as given.\footnote{The Federal Reserve's \href{https://www.federalreserve.gov/frrs/regulations/appendix-b-stress-testing-policy-statement.htm}{Stress Testing Policy Statement}, Sections 2.2(a)--(b), generally favors public disclosure of stress-test information, while allowing certain firm-specific communications. Our private-communication benchmark does not presume that the regulator can dispense with legally required public disclosures.}

Let $(\pi_B,\pi_M,\pi_H)$ denote the prior state probabilities, and define
\[
 z_i=\frac{x_i-\theta_M}{\sigma_x},\qquad d=\frac{\theta_H-\theta_M}{\sigma_x}>0,\qquad
 \rho=\frac{\pi_H}{\pi_M}\quad (\pi_M>0).
\]
Let $\phi$ and $\Phi$ be the  density and CDF of the  standard normal distribution. Then the densities of $z_i$ at $M$ and $H$ are $\phi(z)$ and $\phi(z-d)$, respectively, with likelihood ratio $\ell(z)=\exp(dz-d^2/2)$ of $H$ relative to $M$. 

We compare four communication technologies, denoting the supremum of worst-case survival probabilities by\footnote{Formally, the survival probability $V_{\mathrm{pub}}^\theta$ is defined as 
\[
V_{\mathrm{pub}}^\theta
=
\sup_{K}
\left\{
\pi_H+
\pi_M\Pr_K\left(
\left.
\sum_{i=1}^n\underline{\sigma}_i^K(x_i,R)
\geq m
\right|\theta=\theta_M
\right)
\right\},
\]
where the supremum is taken over the set of all public communication technologies $K$ which depend only on $\theta$. Other probabilities are similarly defined. }
\begin{center}
\begin{tabular}{lcc}
\toprule
 & Observes only $\theta$ & Observes $(\theta,x)$\\
\midrule
Public communication & $V_{\mathrm{pub}}^{\theta}$ & $V_{\mathrm{pub}}^{\theta,x}$\\
Private communication & $V_{\mathrm{priv}}^{\theta}$ & $V_{\mathrm{priv}}^{\theta,x}$\\
\bottomrule
\end{tabular}
\end{center}
All four benchmarks allow unrestricted communication policies given the indicated informational access. Note that the survival probability is at most $1-\pi_B$. In the following analysis, we will fix this upper bound, i.e., we will fix $\pi_B$.

\subsubsection{The Value of Confidential Information} 
\label{sec:stressvalue}

The first implication of our general theorem is that access to the records makes public communication as powerful as private communication. In fact, the regulator can preserve both individual privacy and the market's beliefs about the fundamental.

\begin{proposition}[Public communication without information leakage]\label{prop:marketneutral}
Suppose that the regulator observes both $\theta$ and $x$. Every outcome induced by the smallest equilibrium under private communication can also be attained by the smallest equilibrium under some public communication technology.\footnote{ As we show in the proof, we can choose the communication technology so that, letting $R$ be the public signal and $a$ be the action profile induced by the smallest equilibrium, we have $R\ind x_i$ for all $i$ and $R\ind(\theta,a)$. } In particular,
\[
 V_{\mathrm{pub}}^\theta\leq V_{\mathrm{priv}}^\theta\leq
 V_{\mathrm{pub}}^{\theta,x}=V_{\mathrm{priv}}^{\theta,x}=:V^*.
\]
\end{proposition}

This proposition shows that access to the records  weakly improves the regulator's objective. The next proposition shows that the improvement is strict, at least under public communication, when the probability $\pi_H$ of the strong fundamental approaches zero, holding \(\pi_B\) fixed. Intuitively, this
 limit corresponds to economies in which financial institutions are extremely fragile.

\begin{proposition}[The value of confidential records] 
\label{prop:stressrare}
Fix $\pi_B<1$, and suppose that $\pi_M,\pi_H>0$.
\begin{enumerate}[label=(\roman*),leftmargin=*]
\item If $c\geq (m-1)/n$, then for any $\pi_M,\pi_H>0$, 
\[
 V_{\mathrm{priv}}^\theta=V_{\mathrm{pub}}^{\theta,x}=V_{\mathrm{priv}}^{\theta,x}=1-\pi_B.
\]
Also as $\pi_H\downarrow0$, with $\pi_M=1-\pi_B-\pi_H$, we have $V_{\mathrm{pub}}^\theta\to0$.
\item If $c<(m-1)/n$, then for all sufficiently small positive $\pi_H$,
\[
 V_{\mathrm{pub}}^\theta\leq V_{\mathrm{priv}}^\theta<
 V_{\mathrm{pub}}^{\theta,x}=V_{\mathrm{priv}}^{\theta,x}.
\]
In particular, for $c$ sufficiently close to $(m-1)/n$ from below and sufficiently small positive $\pi_H$, the first inequality is also strict.
\end{enumerate}
\end{proposition}

Part (i) shows that when the cost $c$ of withdrawal is at least $(m-1)/n$, private communication eliminates all inefficient funding runs even without access to the records. Thus, the value of observing the records comes entirely from enabling the regulator to achieve the benefits of private communication through public communication. Indeed, as $\pi_H$ approaches zero, the gain from observing the records under public communication approaches the maximum feasible survival probability.

In contrast, part (ii) shows that when withdrawal is less costly (in this case, withdrawal yields a better payoff, and hence it is harder to persuade creditors than in part (i)), access to the records is valuable even under private communication. Without access to the records, the regulator may persuade some creditors to maintain funding in cases where a collapse occurs, thereby wasting favorable information. Observing the records allows the regulator to target her messages more effectively and prevent more inefficient funding runs. Notably, this benefit arises even though the regulator already knows the fundamental.

\subsubsection{Full Stabilization}
We now characterize when the regulator can prevent all inefficient funding runs in every equilibrium. It turns out that a key is whether the ratio $\rho=\frac{\pi_H}{\pi_M}$, which measures the robustness of the economy,  
exceeds a certain threshold value. In general, higher $\rho$ implies more opportunities for the regulator to send favorable information to the receivers, which helps to eliminate an inefficient collapse.

\begin{proposition}[Stabilization thresholds]\label{prop:stress}
Suppose $\pi_M,\pi_H>0$. There are thresholds $\rho^*$ and $\rho_{\mathrm{pub}}^*$, depending only on $(d,c,n,m)$, which satisfy the following properties.\footnote{
 These values  $\rho^*$ and $\rho_{\mathrm{pub}}^*$ can be computed as follows.  
For each $0\leq t\leq1$, let 
\[
 G_{n,m-1}(t)=\E[(N_t-(n-m+1))_+],\qquad N_t\sim\operatorname{Bin}(n,t).
\]
Set $\rho^*=0$ when $c\geq(m-1)/n$, and otherwise define
\begin{equation}\label{eq:stress-critical}
 \rho^*(d,c,n,m)=\sup_{0<t<1}
 \frac{[G_{n,m-1}(t)/(cn)-t]_+}{\Phi(\Phi^{-1}(t)-d)}.
\end{equation}
Also, let 
\[
 C(z)=\Prb\{\operatorname{Bin}(n-1,\Phi(z))\geq k\},\qquad
 \rho_{\mathrm{pub}}^*=\max_{z\in\R}\frac{[C(z)/c-1]_+}{\ell(z)}.
\]
Here $C(z)$ is the probability of collapse at $M$ if a creditor maintains funding and the other creditors withdraw when their normalized records are below $z$. }

\begin{enumerate}[label=(\roman*),leftmargin=*]
 \item Under record-dependent communication, $V_{\mathrm{pub}}^{\theta,x}=V_{\mathrm{priv}}^{\theta,x}=1-\pi_B$ and the supremum is exactly achieved if and only if $\rho>\rho^*$. If $\rho=\rho^*$, then $V_{\mathrm{pub}}^{\theta,x}=V_{\mathrm{priv}}^{\theta,x}=1-\pi_B$, but the supremum is not attained. If $\rho<\rho^*$, then $V_{\mathrm{pub}}^{\theta,x}=V_{\mathrm{priv}}^{\theta,x}<1-\pi_B$.
 \item Under fundamental-only public communication, $V_{\mathrm{pub}}^{\theta}=1-\pi_B$ and the supremum is exactly achieved if and only if $\rho>\rho_{\mathrm{pub}}^*$. If $\rho=\rho_{\mathrm{pub}}^*$, then $V_{\mathrm{pub}}^\theta=1-\pi_B$, but the supremum is not attained. If $\rho<\rho_{\mathrm{pub}}^*$, then $V_{\mathrm{pub}}^\theta<1-\pi_B$.
 \item The thresholds satisfy $\rho^*<\rho_{\mathrm{pub}}^*$. If $c<(m-1)/n$, then $\rho^*$ is finite, strictly increasing in $d>0$, and satisfies
 \[
 \rho^*>\frac{m-1-cn}{cn},\qquad
 \lim_{d\downarrow0}\rho^*=\frac{m-1-cn}{cn},\qquad
 \lim_{d\to\infty}\rho^*=\infty.
 \]
\end{enumerate}
\end{proposition}

In part (i), the policy attaining full stabilization can be chosen so that all creditors withdraw at $B$ and maintain funding at $M,H$ in every equilibrium. By Proposition~\ref{prop:stressrare}(i) and the definition of $\rho^*$, $c\geq(m-1)/n$ is necessary and sufficient for record-dependent communication to attain full stabilization for all positive prior odds, uniformly over Gaussian signal precisions. 

To better understand the role of the threshold $(m-1)/n$, note that the first $m-1$ creditors to fund in a vulnerable system in the best-response iteration face an incentive cost of $1-c$ each, since their funding would not yet prevent collapse. The remaining $n-m+1$ creditors can benefit from funding by at most $c$ each. Thus, the net incentive benefit of stabilizing a vulnerable system is at most $(n-m+1)c - (m-1)(1-c) = cn - m +1$. The condition $c\geq(m-1)/n$ guarantees that this benefit is positive, in which case full stabilization is attainable for all priors. On the other hand, when $c<(m-1)/n$, this benefit is negative, so the regulator needs favorable information from the strong fundamental to compensate for the incentive deficit. This requires the favorable state to occur with sufficiently high probability, which yields the thresholds $\rho^*$ and $\rho_{\mathrm{pub}}^*$. 

Perhaps interestingly, this threshold $\rho^*$ is increasing in $d$, which means that it is more difficult to sustain full stabilization when the creditors have more precise information about the fundamental. The point is that as the records become more precise, creditors with pessimistic records are increasingly likely to face the vulnerable rather than the strong fundamental. This means that the regulator has less scope to persuade them that the fundamental is strong, and consequently, greater precision of private information raises the prior odds required for full stabilization.

Also, the proposition shows that $\rho^*<\rho_{\mathrm{pub}}^*$, which means that access to confidential records makes it easier to sustain full stabilization under public communication. Without such information, the regulator cannot selectively persuade creditors based on their realized records and must instead provide sufficiently favorable public information to eliminate every self-fulfilling withdrawal cutoff. This leads to the higher threshold $\rho_{\mathrm{pub}}^*$ for the prior odds $\rho$. For example, when $n=m=2$, $c=1/4$, and $d=2$, numerical evaluation gives $\rho^*\simeq4.063$ and $\rho_{\mathrm{pub}}^*\simeq7.601$. For prior odds strictly between these thresholds, record-dependent public communication can prevent every inefficient collapse, whereas fundamental-only public communication cannot.

\subsubsection{Market Transparency}
\label{sec:optimalreport}

So far, we have focused on how the regulator can influence the funding decisions of regulated financial institutions. In practice, public disclosure by regulators serves another important role: It provides information to other market participants, which can potentially facilitate informed investment decisions and strengthen market discipline (e.g., \citealp{GS}). Now we ask how informative the public report can be to these market participants while attaining full stabilization. 

For $q\in[0,1]$, let $Q_q$ be a signal which reveals $B$, reports $M$ at $M$, and reports $M$ with probability $q$ at $H$ (and $H$ otherwise). A smaller $q$ is more informative in the Blackwell order about $\theta$. We use this family to compare record-dependent reports, rather than assuming a mandatory report.

The following corollary shows that near-full transparency need not prevent full stabilization, when the cost $c$ of withdrawal is above the threshold. In contrast, below the threshold, positive pooling of strong and vulnerable fundamentals must occur.

\begin{corollary}[Transparency and full stabilization]\label{cor:almosttransparency}
Suppose $\pi_M,\pi_H>0$ and the regulator observes the records.
\begin{enumerate}[label=(\roman*),leftmargin=*]
\item If $c\geq(m-1)/n$, for every $q>0$ there is a public report Blackwell equivalent (about $\theta$) to $Q_q$ that attains full stabilization. Exact revelation of $\theta$ cannot attain full stabilization.
\item If $c<(m-1)/n$, every public report $R$ attaining full stabilization satisfies $\Prb(H\mid R)>A\Prb(M\mid R)$ almost surely on $\{\Prb(M\mid R)>0\}$, where $A=(m-1-cn)/(cn)>0$. In particular, a report equivalent to $Q_q$ must have $q>A/\rho$.
\end{enumerate}
\end{corollary}

\section{Games with Continuous Actions}
\label{sec:continuous}

Theorem \ref{base:thm:main} shows irrelevance of public and private communication in general finite-action games. Finiteness of actions ensures that there are only finitely many conditional payoff comparisons to preserve, which is useful for our communication mechanism to work. This section examines to what extent the analysis extends to games with continuous actions. There are two technical complications. First, there are potentially infinitely many incentive constraints. Second, there may be a continuum of possible recommendations. We will show that these problems can be handled in an economically-relevant class of games. The proofs of the theorems in this section are in Appendix~\ref{app:continuousproofs}.

\subsection{Monotone Games}

Suppose that the action set $A_i\subset\R^{d_i}$ is nonempty, closed and convex, and that payoffs are differentiable in own action, with gradients measurable in the state. At a boundary point, the gradient with respect to a player's own action represents the right derivative of the payoff at $t=0$ along each feasible segment $a_i+t(a_i^{\prime}-a_i)$, where $a_i^{\prime}\in A_i$. Throughout this subsection, we maintain Assumption~\ref{ass:records}.

In this subsection, we will assume that payoffs are \textit{strictly monotone} or \textit{strongly monotone} in the sense of \cite{Ui}. Formally, let $\Psi_i(a,\xi)=-\nabla_{a_i} u_i(a,\xi)$ and $\Psi(a,\xi)=(\Psi_i(a,\xi))_{i=1}^n$. Payoffs are \textit{strictly monotone} if for almost every $\xi$ and for all distinct $a,b\in A$, 
\begin{equation}\label{eq:strictmono}
 (\Psi(a,\xi)-\Psi(b,\xi))\cdot(a-b)>0. 
\end{equation}
Also, payoffs are 
\textit{strongly monotone} if there is a constant $m>0$ such that for almost every $\xi$ and for all distinct $a,b\in A$, 
\begin{equation}
 (\Psi(a,\xi)-\Psi(b,\xi))\cdot(a-b)\geq m\|a-b\|^2. 
\end{equation}
Strict monotonicity implies strict concavity of each player's payoff in her own action, as is seen by considering profiles that differ only in that player's action. Strong monotonicity strengthens strict monotonicity by imposing a uniform quadratic lower bound on the monotonicity inequality. Intuitively, the curvature of payoffs in own actions must dominate the potentially destabilizing effects of strategic interactions. Strict monotonicity ensures equilibrium uniqueness, while strong monotonicity also provides quantitative control over the effects of perturbations to incentives.

The following examples illustrate that the strong monotonicity condition is satisfied in various economic models. 

\emph{Cournot competition.} Suppose that firms choose quantities $q_i$, with linear inverse demand $P(Q,\omega)=\alpha(\omega)-\beta Q$, where $Q=\sum_i q_i$ and $\beta>0$. Firm $i$'s profit is $P(Q,\omega)q_i-C_i(q_i,x_i)$, where $C_i$ is differentiable and convex. Given two quantity profiles $q$ and $\widetilde q$, let $h=q-\widetilde q$. Then the left-hand side of \eqref{eq:strictmono} is at least
\[
 \beta\left[\left(\sum_i h_i\right)^2+\sum_i h_i^2\right]\geq\beta\|h\|^2.
\]
So the monotonicity condition holds even when there are many firms, and quantities are strategic substitutes. With a square-integrable demand intercept and continuous marginal costs satisfying $|C_i^{\prime}(q_i,x_i)|\leq h_i(x_i)+K|q_i|$ for $h_i\in L^2$, the conditions of Theorem~\ref{thm:strongmono} below hold.

\emph{Price competition with differentiated products.} Consider two firms selling differentiated products and choosing prices $p_i$. Let firm $i$'s demand be $\alpha_i(\omega)-\beta p_i+\gamma p_{-i}$, where $\beta>0$ and $0\leq\gamma<\beta$, and let its constant marginal cost be $c_i(x_i)$. Its profit is the product of its price-cost margin and its demand. Consider a price domain on which this linear demand specification is valid. Given two price profiles, let $h$ denote their difference. The left-hand side of \eqref{eq:strictmono} is
\[
 2\beta(h_1^2+h_2^2)-2\gamma h_1h_2
 \geq(2\beta-\gamma)\|h\|^2.
\]
In contrast to the Cournot example, prices are strategic complements when $\gamma>0$. Nonetheless, the game satisfies the same monotonicity condition. Intuitively, the strategic complementarity is not strong enough to overturn the effect of increasing one's price on one's marginal profit.

\emph{Quadratic games and information sharing.} More generally, consider a linear-quadratic game
\[
 u_i(a,\xi)=-\tfrac12c_i a_i^2+v_i(\xi)a_i+\sum_{j\ne i}g_{ij}a_i a_j,
\]
where $c_i>0$. Write $C=\mathrm{diag}(c_i)$ and let $G=(g_{ij})$ have zero diagonal. The game is strongly monotone if the symmetric matrix $C-(G+G^\top)/2$ is positive definite. This condition allows asymmetric interactions and accommodates games in which actions are complements for some pairs of players and substitutes for other pairs. In particular, consider the finite-player counterpart of the quadratic game of \citet{BM13}, with $c_i=1$, $g_{ij}=r/(n-1)$, and $v_i(\xi)=s\omega+k$. The eigenvalues of $C-(G+G^\top)/2$ are $1-r$ and $1+r/(n-1)$, so the condition holds whenever $-(n-1)<r<1$. For any fixed $r<1$, it holds for all sufficiently large finite markets. This is useful for studying an information-sharing problem in which firms choose continuous actions given their private information about an unknown fundamental.

The following theorem shows that, for games with strict monotonicity, the irrelevance result holds approximately, in the sense that any BCE outcome can be approximated by a public communication outcome. Let $\|z\|_{L^2}=(\E[\|z\|^2])^{1/2}$ for a random vector $z$.

\begin{theorem}[Irrelevance in compact monotone games]
\label{thm:compactmono}
Suppose that the action set $A_i$ is compact and convex, $u_i$ is bounded and differentiable, and $\Psi$ is uniformly bounded and continuous in actions for each state. Assume strict monotonicity. Then for every BCE outcome $\nu$ and every $\varepsilon>0$, there is a finite-valued, privacy-preserving public information structure with a unique BNE, which is pure and induces an outcome $\hat\nu$, such that $\nu$ and $\hat\nu$ admit a coupling $(\xi,a,\hat a)$ satisfying $\|a-\hat a\|_{L^2}<\varepsilon$.
\end{theorem}

To describe a proof idea, consider a BCE in which the designer sends a continuum of recommendations to some type $x_i$. This happens, for example, when there is a continuum of economic states $\omega$ and the designer wants the action to be adjusted depending on the realization of $\omega$. As noted earlier, there are two complications. First, this type $x_i$ has a continuum of possible deviations, and hence there is a continuum of incentive compatibility constraints. Second, the correction argument presented in Section \ref{sec:proof-idea} does not extend when we want to encode a continuum of recommendations in a public signal. 

The first complication is handled by concavity of payoffs, which follows from strict monotonicity. A point is that one's optimality is characterized by the first-order conditions in concave games.
So in order to preserve a player's incentives, it suffices to preserve the conditional expectation of the gradient of her payoff with respect to her own action. This effectively allows us to replace infinitely many incentive constraints with finitely many conditional moments to preserve, which can be handled by the technique presented in Section \ref{sec:proof-idea}.  

Regarding the second complication, we use finitely many public announcements to convey discretized recommendations. Discretization changes incentives through the changes in the opponents' actions, and in general these effects can be amplified by strategic interaction. Strict monotonicity allows us to control this amplification; as the discretization error tends to zero, the unique equilibrium under public communication approaches the original BCE outcome. 

For unbounded actions we impose strong monotonicity and allow the gradient to grow at most linearly with the action profile. We call an outcome square-integrable if its action marginal has a finite second moment.

\begin{theorem}[Irrelevance for unbounded actions]\label{thm:strongmono}
Suppose each $A_i$ is closed and convex and each $u_i$ is differentiable in own action. Assume strong monotonicity. For almost every $\xi$, suppose $\Psi(\cdot,\xi)$ is continuous and satisfies
\[
 \|\Psi(a,\xi)\|\leq h(\xi)+K\|a\|\qquad(a\in A)
\]
for some nonnegative $h\in L^2$ and constant $K\geq0$. Then for every square-integrable BCE outcome $\nu$ and every $\varepsilon>0$, there is a finite-valued, privacy-preserving public information structure with a unique square-integrable BNE. This equilibrium is pure and its outcome $\hat\nu$ admits a coupling $(\xi,a,\hat a)$ with $\nu$ satisfying $\|a-\hat a\|_{L^2}<\varepsilon$.
\end{theorem}

\citet{BM13} consider information-sharing arrangements among firms,  and show that private disclosure can be preferable to public disclosure. However, in this comparison, they restrict attention to public disclosure which takes a very specific form and depends only on aggregate information about the fundamental.\footnote{ Their main analysis focuses on a model with a continuum of players, but they argue that a similar result obtains for a finite-player model. } 

Our theorem above shows that this advantage of private communication disappears once we allow more general public communication technologies. Specifically, if the designer's public message can depend on the entire profile $x$ of the firms' private information, she can approximate any outcome attainable by private communication.

\subsection{Exact Irrelevance under Absolute Continuity}\label{sec:exactac}

In Theorem~\ref{thm:compactmono}, we used strict monotonicity to ensure that the change in equilibrium actions induced by discretizing the recommendations is small. We now show that if the private communication policy is absolutely continuous in the sense of Section~\ref{sec:generaladversarial}, we can dispense with discretization altogether. In particular, the designer can communicate a continuum of recommendations through a public signal while preserving the players' incentives exactly.

\begin{theorem}[Exact irrelevance under absolute continuity]\label{thm:exactac}
Maintain Assumption~\ref{ass:records}. Suppose that each $A_i$ is a nonempty compact convex subset of $\R^{d_i}$ and that each $u_i$ is bounded, measurable, concave and differentiable in own action, with a bounded measurable own-action gradient. Then every BNE outcome under a private communication policy satisfying \eqref{eq:adversarialAC} can be attained by a pure-strategy BNE under a privacy-preserving public signal.
\end{theorem}

Recall that \eqref{eq:adversarialAC} requires the joint distribution of the players' information after communication to be absolutely continuous with respect to the product of its marginals. This condition allows the private messages to be continuously distributed.

Can we dispense with absolute continuity in Theorem~\ref{thm:exactac}? The following example shows that even approximate replication can fail. In fact, payoffs in this example are strictly concave in own actions and \emph{weakly monotone}, i.e., the left-hand side of \eqref{eq:strictmono} is nonnegative. Thus the example also shows that weak monotonicity does not suffice in Theorem~\ref{thm:compactmono}.

There are two players. Their types $x_1$ and $x_2$ are independently and uniformly distributed on $[-1,1]$. The state $\omega$ is independent of the types and takes values $-1$ and $1$ with equal probability. Player~1 chooses $a_1\in[-1,1]$ and player~2 chooses $a_2=(b_1,b_2)\in[-2,2]^2$. Let $v=(1,x_1)$. The players' payoffs are
\[
\begin{aligned}
 u_1(a,\xi)&=-\tfrac12\|v\|^2a_1^2+(\omega+x_2)a_1(v\cdot a_2),\\
 u_2(a,\xi)&=-\tfrac12\|a_2\|^2+(\omega-x_2)a_1(v\cdot a_2).
\end{aligned}
\]
The designer's payoff is $a_1^2$. To see that payoffs are weakly monotone, note that for any two action profiles $a$ and $a^{\prime}$, letting $h=a-a^{\prime}$, we have
\[
 (\Psi(a,\xi)-\Psi(a^{\prime},\xi))\cdot h
 =\|h_2-\omega h_1v\|^2.
\]
This expression is zero whenever $h_2=\omega h_1v$, even if $h_1\ne0$.

\begin{proposition}\label{prop:weakmono}
In the above game, the designer can attain a payoff of one in a BNE under private communication. Under any public communication policy, even without the privacy requirement, the unique BNE yields a payoff of zero to the designer.
\end{proposition}

\begin{proof}
Suppose that the designer privately tells player~1 the realization of $\omega$ and player~2 the realization of $x_1$. Then $a_1=\omega$ and $a_2=(1,x_1)$ constitute a BNE, since $\E[x_2\mid x_1,\omega]=0$ and $\E[\omega\mid x_1,x_2]=0$. The designer's payoff is one.

Now consider any communication policy and any BNE. Since each player's payoff is strictly concave in her own action, the equilibrium is pure. For each player, the conditional expected payoff cannot increase to first order as she moves her action toward zero. Taking expectations and adding the two inequalities, we obtain
\[
 0\leq \E\left[a_1\frac{\partial u_1}{\partial a_1}
                 +a_2\cdot\nabla_{a_2}u_2\right]
 =-\E\left[\|a_2-\omega a_1v\|^2\right].
\]
Hence, almost surely,
\begin{equation}\label{eq:weakmonoidentity}
 (b_1,b_2)=\omega a_1(1,x_1).
\end{equation}
In particular, player~2's action is interior. Her first-order condition for $b_1$ and \eqref{eq:weakmonoidentity} imply
\[
 b_1=\E[(\omega-x_2)a_1\mid\mathcal I_2]
     =b_1-x_2\E[a_1\mid\mathcal I_2].
\]
Since $x_2\ne0$ almost surely, we must have $\E[a_1\mid\mathcal I_2]=0$.

Suppose now that the designer sends a public signal $s$. Whenever $b_1\ne0$, player~2 can infer player~1's type $x_1=b_2/b_1$ from her own action by \eqref{eq:weakmonoidentity}. Since she also observes $s$, she knows player~1's action $\sigma_1(b_2/b_1,s)$. When $b_1=0$, she again knows player~1's action, as \eqref{eq:weakmonoidentity} implies $a_1=0$. Thus $a_1=\E[a_1\mid\mathcal I_2]=0$ almost surely, and hence $a_2=(0,0)$. Both players choosing zero is indeed a BNE under any public signal.
\end{proof}

To see where absolute continuity fails, note that under the private policy in the proof, player~2's message equals player~1's type with probability one. Under the product of the marginal distributions of the players' information, this event has probability zero. More generally, under any absolutely continuous private policy, the event that $b_1\ne0$ and $x_1=b_2/b_1$ has probability zero, since player~2's action is a function of her information and $x_1$ is atomless. Thus \eqref{eq:weakmonoidentity} implies that the zero profile is the only BNE under every such policy as well.

Recall that in Section~\ref{sec:proof-idea}, the designer uses player~1's type as an encryption key. In the private equilibrium above, player~2 learns player~1's type and yet remains uncertain about her action. The difficulty with public communication is that whenever player~1 takes a nonzero action, player~2 must learn the very key which allows her to decode player~1's action. Since \eqref{eq:weakmonoidentity} must hold exactly in every BNE, this difficulty persists even if the designer wishes only to approximate the private equilibrium outcome.

\section{Extension: Partial Information about Players' Types}

One of the critical assumptions of our model is that the designer has access to each player's entire private information. It turns out that this assumption can be relaxed as follows.

Suppose that each player's private information consists of two components, \(x_i\) and \(y_i\), and that the designer observes \((\omega,x)\) but not \(y=(y_1,\ldots,y_n)\). For example, a financial regulator may have access to confidential records of financial institutions but not to their private assessments of future economic conditions. As in Section \ref{sec:model}, we can integrate out the economic fundamental \(\theta\), now conditioning on \((\omega,x,y)\). The designer's communication policy can depend only on \((\omega,x)\), while each player's strategy can depend on both \(x_i\) and \(y_i\) as well as the message she receives. Then, as we show in Appendix~\ref{app:partialadversarial}, most of our results extend to this setup. This suggests that the designer need not have access to all the private information held by the players for public communication to be as effective as private communication.

\vspace{1cm}

\renewcommand{\thesection}{\Alph{section}}
\setcounter{section}{0}

\begin{LARGE}
\noindent \textbf{Appendices}
\end{LARGE}

\section{Conditional-Moment Disclosure Theorem}\label{app:input}

\subsection{Result}

In this appendix, we will prove the conditional-moment disclosure theorem, which is used in the proofs of various theorems in the main text.

Fix a Bayesian game and a private communication policy under which each player \(i\) receives a private message \(m_i\). Let \(\ell_i\) denote a countably valued message that the designer wishes to convey to player \(i\) through public communication. In some applications, we take \(\ell_i=m_i\), so that the designer wishes to convey the original private message. In other applications, particularly when the original private message is continuously distributed, we take \(\ell_i\) to encode some of the information contained in \((x_i,m_i)\).

Suppose that under this policy, the designer generates an auxiliary random variable \(\zeta\) conditional on \((\omega,x)\), and that each player's private message is given by \(\ell_i=\lambda_i(x_i,\zeta)\) for some measurable function \(\lambda_i\). We assume that $\zeta$ takes values in a standard Borel space and that for some probability measure $\nu$ on its space,
\begin{equation}\label{eq:markdom}
 P_{x,\zeta}\ll \left(\bigotimes_i F_i\right)\otimes\nu.
\end{equation}
In many applications, \(\zeta\) is simply the profile of private messages \(\ell=(\ell_1,\ldots,\ell_n)\), in which case this condition is automatically satisfied under Assumption 2.1. 

The first part of the following theorem ensures that there is a public communication policy under which (i) each player can recover her intended private message using her own type \(x_i\), (ii) the public signal \(s\) is independent of each \(x_i\) and of \(\zeta\) separately, and (iii) finitely many \textit{moment conditions}, which correspond to players' incentive conditions in various applications, are preserved. The second part of the theorem strengthens the result for the case in which the original private message $\ell_i$ takes finitely many values.

\begin{theorem}[Conditional moments and approximate factorization]\label{thm:moment}
Fix a private communication policy under which $\ell_i$ is countably valued for each $i$. Suppose that Assumption~\ref{ass:records} holds, and that the joint law of $(x,\zeta)$ satisfies the assumption above. For each natural number $k$ and each $i$, pick an auxiliary random variable $H_{ik}$ jointly distributed with \((x,\zeta)\), with \(\mathbb E|H_{ik}|<\infty\). Also for each $i$, $x_i$, and $\ell_i$, pick a finite set $\mathcal K_i(x_i,\ell_i)\subset\mathbb N$ in a measurable manner. Then there is a public communication policy which generates a uniformly distributed public signal $s\in [0,1]$ and a ``decoding function'' $d_i$ for each player $i$ such that 
\[
 s\ind x_i\ \ (\forall i),\qquad s\ind \zeta,\qquad \ell_i=d_i(x_i,s)\quad\text{a.s.}, 
\]
and
\begin{equation}\label{eq:moment}
 \E[H_{ik}\mid x_i,s]=\E[H_{ik}\mid x_i,\ell_i]
\end{equation}
for each $i$, almost every $(x_i,s)$, and every
$k\in\mathcal K_i(x_i,\ell_i)$, where
$\ell_i=d_i(x_i,s)$.

Moreover, if each private message \(\ell_i\) takes at most \(K_i\) distinct values, then for each $0<\delta<1$ and $\eta>0$, the public signal $s$ can be chosen so that (i) its first
\begin{equation}\label{eq:finite-bits}
 T=\sum_{i:K_i>1}\left\lceil\log_2\frac{n(K_i-1)}{\delta}\right\rceil
\end{equation} 
binary digits, denoted by $h_T$, permit decoding functions $d_i^T(x_i,h_T)$ with $\Prb(\exists i:d_i^T(x_i,h_T)\ne \ell_i)\leq\delta$, and (ii) the conditional law $L$ of $h_T$ given $(x,\zeta)$ admits a probability kernel $\widetilde L$ satisfying
\begin{equation}\label{eq:factor}
 \widetilde L(h_T\mid x,\zeta)=\prod_i k_i(h_T,x_i,\ell_i),\qquad
 \E\|L(\cdot\mid x,\zeta)-\widetilde L(\cdot\mid x,\zeta)\|_{\rm TV}\leq\eta,
\end{equation}
where the $k_i$ are measurable functions taking values in $[0,1]$ and total variation is the supremum of absolute probability differences over events.
\end{theorem}

There are a few remarks. First, for the case in which the private message \(\ell_i\) takes finitely many values, since both $\ell_i$ and $h_T$ are measurable
functions of $(x_i,s)$, the law of iterated expectations
and (\ref{eq:moment}) imply that
\[
 \E[H_{ik}\mid x_i,\ell_i,h_T]
 =
 \E[H_{ik}\mid x_i,\ell_i]
\]
for each $i$, almost every $(x_i,\ell_i,h_T)$, and every
$k\in\mathcal K_i(x_i,\ell_i)$. That is, the moment
condition continues to hold when we replace the full
public signal $s$ with its first $T$ binary digits,
provided that we additionally condition on $\ell_i$.

Second, for any finite-valued benchmark variable $U$, we can additionally require $s\ind U$ even if the designer does not observe $U$. Add an auxiliary player with an independent uniform type $x_0$, a constant message, and moments $\1_{\{U=u\}}$ for every $u$. Independence of $x_0$ preserves \eqref{eq:markdom}. By \eqref{eq:moment},
\[
 \Prb(U=u\mid x_0,s)=\Prb(U=u\mid x_0)=\Prb(U=u).
\]
Integrating out $x_0$ gives a kernel conditional only on $(x,\zeta)$ with the same joint law of the benchmark variables and $s$. The same averaging preserves \eqref{eq:factor}. Indeed, it contracts expected total variation, and the integral of the auxiliary player's factor depends only on the history, so we can absorb it into $k_1$. Every finite history inherits independence from $U$. Use $n+1$ in \eqref{eq:finite-bits} for this construction.

\begin{corollary}[Approximation of conditional expectations]\label{cor:conditionalapprox}
Maintain Assumption~\ref{ass:records}. Fix a private communication policy with information $t_i=(x_i,m_i)$ and $\mathcal I_i=\sigma(t_i)$. For $1\leq p<\infty$, let $H_{ik}$ be finitely many auxiliary variables in $L^p$ for each player. Write $g_{ik}=\E[H_{ik}\mid\mathcal I_i]$. For every $\varepsilon>0$, there is a finite-valued privacy-preserving public signal $s$ such that
\begin{equation}\label{eq:conditionalapprox}
 \E[H_{ik}-g_{ik}\mid x_i,s]=0,\qquad
 \|\E[H_{ik}\mid x_i,s]-g_{ik}\|_p<\varepsilon
\end{equation}
for every $i$ and $k$. 
\end{corollary}
\begin{proof}
Let $\ell_i$ encode finite quantizations of the $g_{ik}$ to be approximated. Apply Theorem~\ref{thm:moment} with $\zeta=\ell$ and moments $H_{ik}-g_{ik}$ for all $i,k$. Their means given $(x_i,\ell_i)$ vanish, so the finite-announcement conclusion gives the first equality by the tower property. The signal depends only on $(x,\ell)$. Quantizing in $L^p$ and taking sufficiently small decoding error (the quantizations are bounded) yields $\sigma(x_i,s)$-measurable $\widehat g_{ik}$ with $\|g_{ik}-\widehat g_{ik}\|_p<\varepsilon/2$. By conditional Jensen's inequality,
\[
 \|\E[H_{ik}\mid x_i,s]-g_{ik}\|_p
 =\|\E[g_{ik}\mid x_i,s]-g_{ik}\|_p
 \leq 2\|g_{ik}-\widehat g_{ik}\|_p<\varepsilon.
\]
The number of binary announcements for any given finite quantizations and decoding error is bounded by \eqref{eq:finite-bits}.
\end{proof}

\subsection{Proof of Theorem \ref{thm:moment}}

To prove the first part of Theorem \ref{thm:moment}, we consider a public communication policy under which the designer repeatedly sends binary signals $B \in \{-1,1\}$ (which is effectively represented by a single signal uniformly distributed on $[0,1]$, as stated in the theorem). The proof consists of three steps. First, we consider a situation in which the designer has already made a number of binary public announcements, and identify conditions under which an additional binary announcement preserves privacy and the relevant conditional moments. Second, we show that the designer can construct a binary announcement which satisfies the conditions identified in the first step (so that privacy and the moment conditions are preserved) while conveying useful information about the intended private message to a particular player. This part generalizes the row-column technique illustrated in Section \ref{sec:proof-idea}. Third, by repeating this procedure, we construct a sequence of binary public announcements from which each player can eventually recover her intended private message. We will also prove the second part of the theorem in this last step.

\subsubsection{Step 1: Sufficient condition for keeping privacy and conditional moments}
\label{app:onebit}

Consider a communication policy in which the designer sends a sequence of public binary signals based on $(x,\zeta)$. Let $h_T$ denote a public history after $T$ signals, i.e., it records the realizations of the first $T$ signals. We will show that given a history $h_T$, if the next signal is generated using an \textit{admissible function} defined below, then privacy and the relevant conditional moment conditions are preserved even after observing that binary signal.

For each $i$ and $k$, let 
\[
 m_{ik}(x_i,\ell_i)=\E[H_{ik}\mid x_i,\ell_i],
\]
which is the conditional moment we wish to preserve, and let 
\[
 R_{ik}(x,\zeta)=\E[H_{ik}\mid x,\zeta]-m_{ik}(x_i,\ell_i) 
\]
denote the residual associated with this conditional moment. Each residual is integrable. Suppose that the binary signals generated so far preserve the relevant conditional moments, i.e., 
\begin{equation}\label{eq:loc-maintain}
 \E[R_{ik}\mid h_T,x_i,\ell_i]=0\quad\text{on }\{k\in\mathcal K_i(x_i,\ell_i)\}.
\end{equation}
Given $T$, a bounded measurable function $w(h_T,x,\zeta)$ is \textit{admissible} if $w$ takes values in $[-1,1]$ and 
\begin{align}
 &\E[w\mid h_T,x_i]=0\quad \forall i, \label{eq:loc-fair1}\\ 
 &\E[w\mid h_T,\zeta]=0,\label{eq:loc-fair2}\\
 &\E[w R_{ik}\mid h_T,x_i,\ell_i]=0\quad\text{on }\{k\in\mathcal K_i(x_i,\ell_i)\}\quad \forall i,k\label{eq:loc-resid}
\end{align}
almost surely under the joint distribution of \((h_T,x,\zeta)\).

Pick $T$ and an admissible function $w$ arbitrarily, and suppose that after each history $h_T$, the designer generates the next binary signal $B\in\{-1,1\}$ in such a way that the signal $B=1$ is drawn with probability $\frac{1+w(h_T,x,\zeta)}2$ while $B=-1$ is generated with the remaining probability. 
Then from \eqref{eq:loc-fair1} and (\ref{eq:loc-fair2}),
\[
 \Prb(B=1\mid h_T,x_i)=\Prb(B=1\mid h_T,\zeta)=\frac12
\]
for every $i$. This shows that observing the additional announcement $B$ after $h_T$ provides no information about each player's type $x_i$ or about $\zeta$. Also, by Bayes' rule, for each $b\in\{-1,1\}$,
\[
\E[R_{ik}\mid h_T,x_i,\ell_i,B=b]
 =\frac{\E[R_{ik}(1+bw)\mid h_T,x_i,\ell_i]}
 {\E[1+bw\mid h_T,x_i,\ell_i]}
 =0 
\]
on $\{k\in\mathcal K_i(x_i,\ell_i)\}$, whenever the denominator is positive. Here the last equality follows from \eqref{eq:loc-maintain} and \eqref{eq:loc-resid}. Hence, the additional public announcement  preserves the relevant conditional moments.

To summarize, if privacy and the relevant moment conditions are preserved at each history $h_T$ with length $T$ and the designer sends the next signal using an admissible function, then that signal preserves privacy and moment conditions as well. In the next step, we will construct an admissible function that allows the designer to convey useful information about the intended private message to a particular player.

\subsubsection{Step 2:  Row-Column Correction}
Fix player $i$ to whom the designer wishes to convey information  through the next binary public announcement. Suppose that the information that the designer wants to convey using this binary signal is $v(h_T,x_i,\ell_i)$, where $v$ is a function which takes values in $[-1,1]$ and $\E[v\mid h_T,x_i]=0$. That is, if there were no privacy or conditional moment constraints, the designer would send a binary message $B\in \{-1,1\}$ in such a way that she chooses $B=1$ with probability $\frac{1+v(h_T,x_i,\ell_i)}{2}$ and $B=-1$ with the remaining probability. In Section \ref{sec:proof-idea}, we have considered the case in which $v(h_T,x_i,\ell_i) = \ell_1$. Here we consider more general information $v$, which will be specified in the next step. 

In general, the function $v$ need not satisfy the admissibility conditions discussed in the previous step, so sending the message in the above way need not preserve privacy or conditional moment conditions. The following lemma shows that there is an admissible function $w$ which approximates the encrypted function $e(x_i)v$, so that the designer can  effectively convey the intended information $v$.

\begin{lemma}[Bounded localized correction]\label{lem:localcorrection}
Suppose the joint law of $(h_T,x,\zeta)$ is absolutely continuous relative to $P_{h_T}\otimes(\bigotimes_jF_j)\otimes\nu$. Fix $i$ and a measurable function $v(h_T,x_i,\ell_i)$ with $|v|\leq1$ and $\E[v\mid h_T,x_i]=0$. Under \eqref{eq:loc-maintain}, given any $\epsilon>0$, there is a measurable sign function $e(x_i)\in\{-1,1\}$ and an admissible function $w$ such that
\begin{equation}\label{eq:bounded-correction}
 \mathbb E[ |w(h_T,x,\zeta) - e(x_i)v(h_T,x_i,\ell_i) |^2 ]<\epsilon^2,
\end{equation}
where the expectation is taken over $(h_T,x,\zeta)$. 
\end{lemma}

\subsubsection{Step 3: Construction of a signal sequence}
\label{app:decoding}

Now we will specify how the designer generates a sequence of binary signals. We will first explain what kind of information $v$ should be conveyed by each binary signal. Very roughly, given player $i$'s posterior distribution of the private message $\ell_i$, the designer tells her whether the actual message $\ell_i$ is above or below the posterior median. By repeating this procedure, the designer can eventually tell player $i$ her intended private message $\ell_i$.  

Specifically, fix player $i$ and a finite-valued function $C$ of the private message $\ell_i$, which takes values from $\{1,\ldots,K\}$. Suppose that player $i$'s current information is $(h_T,x_i)$. Given this information, let  $p_j=\Prb(C\leq j\mid h_T,x_i)$ be the posterior probability of $C(\ell_i) \leq j$, with $p_0=0$ and $p_K=1$. Then let 
\[
 v(h_T,x_i,\ell_i)
 =
 \frac{2\big(\min\{p_j,0.5\}
 -\min\{p_{j-1},0.5\}\big)}
 {p_j-p_{j-1}}-1,
\]
where $j=C(\ell_i)$, with value zero when the denominator is zero. Intuitively, if the designer sends a binary signal according to this function $v$ (i.e., sends $B=1$ with probability $\frac{1+v(h_T,x_i,\ell_i)}{2}$ and $B=-1$ with the remaining probability), it tells player $i$ whether the actual message $\ell_i$ is above or below the posterior median. Indeed, she sends $B=1$ if $C(\ell_i)$ is below its posterior median and $B=-1$ if $C(\ell_i)$ is above its posterior median. (When $C(\ell_i)$ is equal to its posterior median, she randomizes between the two announcements so that, conditional on $(h_T,x_i)$, each announcement occurs with probability $1/2$.)  Note that this function $v$ takes values in $[-1,1]$, that $\E[v(h_T,x_i,\ell_i)\mid h_T,x_i]=0$, and that
\[
 \E[\1_{\{C(\ell_i)\leq j\}}v(h_T,x_i,\ell_i)\mid h_T,x_i]=\min\{p_j,1-p_j\}
\]
for each $j = 1,\cdots,K$.\footnote{
Recall that the original private communication policy determines the joint distribution of $(x,\ell)$. Given this distribution and the policy generating the first $T$ binary public announcements, we can compute the posterior distribution of $\ell_i$ conditional on $(h_T,x_i)$.}

Pick a small $\epsilon>0$. Given the initial history $h_0$, Lemma~\ref{lem:localcorrection} ensures that there is an encryption key $e_{0}$ and an admissible function $w_{0}$ such that the expected squared difference between $w_{0}$ and $e_{0}(x_i)v(h_0,x_i,\ell_i)$ is less than $\epsilon^2$. The designer's first binary signal is drawn using this function $w_{0}$, i.e., she sends $B=1$ with probability $\frac{1+w_{0}(h_0,x,\zeta)}{2}$  and $B=-1$ with the remaining probability. Then she iteratively chooses the new signal:  After $T$ signals, Lemma~\ref{lem:localcorrection} ensures that there is an encryption key $e_{T}$ and an admissible function $w_{T}$ such that the expected squared difference between $w_{T}$ and $e_{T}(x_i)v(h_T,x_i,\ell_i)$ is less than $\epsilon^2$. Her next binary signal is drawn using this function $w_T$.

Suppose that the designer has already sent a sequence of binary messages using some admissible functions, and let $h_T$ denote the history so far. Suppose that the designer is going to send $r$ binary messages from now on, using a finite-valued function $C$ of her private message $\ell_i$ and some parameter $\epsilon>0$. The following lemma shows that the designer can convey the realized value of $C$ with an arbitrarily small probability of error by choosing the number $r$ of announcements sufficiently large and then choosing $\epsilon$ sufficiently small. Let $p_j^{\rm end}(h_{T+r},x_i)$ be player $i$'s posterior probability of $C\leq j$ after receiving these $r$ announcements. When we compute this posterior,  we take into account the information obtained during the history $h_T$.

\begin{lemma}[Decoding-error bound]\label{lem:decodingerror}
Suppose that the history so far is $h_T$ and that the designer is going to send $r$ successive binary announcements constructed above for player $i$ and a finite-valued function $C$ with range $\{1,\ldots,K\}$, using a common parameter $\epsilon>0$. Then for each $j=1,\ldots,K$,
\[
 \E\min\{p_j^{\rm end}(h_{T+r},x_i),1-p_j^{\rm end}(h_{T+r},x_i)\}\leq 2^{-r-1}+r\epsilon.
\]
Moreover, letting $\widehat C(h_{T+r},x_i)$ be the posterior median of $C$ (taking the smallest median if necessary), we have
\begin{equation}\label{eq:block-error}
 \Prb(\widehat C\ne C)\leq (K-1)\left(2^{-r-1}+r\epsilon\right).
\end{equation}
\end{lemma}

\begin{proof}
We first show that the amount of information conveyed by each signal generated in this process is approximately the same as the amount of information conveyed by signals generated using the (encrypted) original function \(e_{t-1}(x_i)v\). Given player $i$'s information $(h_t,x_i)$, let $p_j^{\prime}(h_t,x_i)$ denote the posterior probability of $C(\ell_i)\leq j$ under the actual communication policy. On the other hand, let $p_j^{0}(h_t,x_i)$ denote the posterior probability of $C(\ell_i)\leq j$ when the first $t-1$ signals were generated according to the actual communication policy, while the last signal was generated using the function $e_{t-1}(x_i) v(h_{t-1},x_i,\ell_i)$. 

Specifically, we claim that 
for each $j=1,\ldots,K$ and $t=T+1,\ldots,T+r$, we have 
\begin{equation}\label{eq:split-error}
 \E|p_j^{\prime}(h_t,x_i)-p_j^0(h_t,x_i)|<\epsilon,
\end{equation}
where the expectation is taken over $(h_t,x_i)$. 
Also, conditional on $(h_{t-1},x_i)$, the posterior $p_j^0(h_t,x_i)$ takes the values $\min\{2p_j,1\}$ and $\max\{2p_j-1,0\}$ each with probability $1/2$, where $p_j=\Prb(C(\ell_i)\leq j\mid h_{t-1},x_i)$. 

To see this, let $B$ denote the $t$-th binary announcement, so that
$h_t=(h_{t-1},B)$. Define $p_j$ as above.
Since $w_{t-1}$ is admissible, by Bayes' rule we have
\[
 p_j^{\prime}(h_t,x_i)
 =
 p_j+B\E[\1_{\{C(\ell_i)\leq j\}}w_{t-1}
 \mid h_{t-1},x_i].
\]
Similarly, since $\E[v\mid h_{t-1},x_i]=0$, we have
\[
 p_j^0(h_t,x_i)
 =
 p_j+Be_{t-1}(x_i)
 \E[\1_{\{C(\ell_i)\leq j\}}v\mid h_{t-1},x_i].
\]
Subtracting these equations and using $|B|=1$, we obtain
\[
 |p_j^{\prime}(h_t,x_i)-p_j^0(h_t,x_i)|
 \leq
 \E[|w_{t-1}-e_{t-1}(x_i)v|\mid h_{t-1},x_i].
\]
Taking expectations and using the Cauchy--Schwarz
inequality, we obtain
\begin{align*}
 \E|p_j^{\prime}(h_t,x_i)-p_j^0(h_t,x_i)|
 &\leq \E|w_{t-1}-e_{t-1}(x_i)v|\\
 &\leq
 \left(\E|w_{t-1}-e_{t-1}(x_i)v|^2\right)^{1/2} <\epsilon,
\end{align*}
where the last inequality follows from
Lemma~\ref{lem:localcorrection}.

Finally, by the definition of $v$,
\[
 p_j^0(h_t,x_i)
 =p_j+Be_{t-1}(x_i)\min\{p_j,1-p_j\}.
\]
Since $e_{t-1}(x_i)\in\{-1,1\}$ and each realization of $B$
occurs with probability $1/2$ conditional on $(h_{t-1},x_i)$,
the claimed conditional distribution of $p_j^0(h_t,x_i)$ follows.

Now we will prove the lemma. 
Given $p\in[0,1]$, define
\[
 f_s(p)=2^{-s}\operatorname{dist}(2^s p,\mathbb Z),\qquad s=0,1,\ldots.
\]
Each $f_s$ is Lipschitz continuous with constant one, $f_0(p)=\min\{p,1-p\}$ and $f_s\leq2^{-s-1}$. Direct substitution gives
\[
 \frac{f_{s-1}(\min\{2p,1\})+f_{s-1}(\max\{2p-1,0\})}{2}=f_s(p)
\]
for every $s\geq1$.

Fix $j$. For the $q$-th of the $r$ announcements, let $p_j^{\prime}(h_{T+q},x_i)$ and $p_j^0(h_{T+q},x_i)$ be the posteriors defined above. Since $f_{r-q}$ is Lipschitz continuous with constant one, for $q=1,\ldots,r$, by \eqref{eq:split-error},
\begin{align*}
 \E[f_{r-q}(p_j^{\prime}(h_{T+q},x_i))]
 \leq \E[f_{r-q}(p_j^0(h_{T+q},x_i))]+\epsilon
 =\E[f_{r-q+1}(p_j^{\prime}(h_{T+q-1},x_i))]+\epsilon,
\end{align*}
where the last equality follows from the conditional distribution of $p_j^0(h_{T+q},x_i)$ established above. All expectations are taken under the actual communication policy. Applying this inequality successively for $q=1,\ldots,r$, we obtain
\[
 \E[f_0(p_j^{\prime}(h_{T+r},x_i))]
 \leq \E[f_r(p_j^{\prime}(h_T,x_i))]+r\epsilon
 \leq 2^{-r-1}+r\epsilon.
\]
Here $p_j^{\prime}(h_T,x_i)$ denotes the posterior before the $r$ announcements. Since $f_0(p)=\min\{p,1-p\}$ and $p_j^{\prime}(h_{T+r},x_i)=p_j^{\rm end}(h_{T+r},x_i)$, the first assertion follows.

Choosing the posterior median of $C$ as the decoded message minimizes the probability of incorrect classification of each event $\{C\leq j\}$ simultaneously. If the decoded message is incorrect, at least one such event is incorrectly classified. Thus, by the union bound,
\[
 \Prb(\widehat C\ne C)
 \leq\sum_{j=1}^{K-1}\E\min\{p_j^{\rm end}(h_{T+r},x_i),1-p_j^{\rm end}(h_{T+r},x_i)\}
 \leq (K-1)\left(2^{-r-1}+r\epsilon\right).
\]
\end{proof}

\subsubsection{Step 4: Proof of the first part of the theorem.}

Now we will prove the first part of the theorem. For each player $i$, choose finite-valued functions $C_i^s$ of $\ell_i$, $s=1,2,\ldots$, such that each $C_i^j$ is measurable with respect to $C_i^s$ for $s\geq j$, and $\ell_i$ is measurable with respect to $\sigma(C_i^1,C_i^2,\ldots)$. That is, a larger $s$ induces a finer partition of the messages, and the whole sequence $(C_i^1,C_i^2,\ldots)$ allows player $i$ to identify the intended message $\ell_i$. If $\ell_i$ is finitely valued, we can simply set $C_i^s=\ell_i$ for every $s$ (relabeling the messages if necessary).

Consider the following communication policy, which consists of infinitely many stages. In each stage $s=1,2,\cdots$, the designer sends $r_s$ binary signals to convey information about $C_i^s(\ell_i)$ to each player $i$, using the construction in Step 3 with parameter $\epsilon_s>0$. For each $s$, we choose $r_s$ and $\epsilon_s$ carefully so that the error bound in \eqref{eq:block-error} is at most $2^{-s}/n$ for every $i$. Let $\widehat C_i^s$ be player $i$'s decoded value of $C_i^s$ after stage $s$. Since
\[
 \sum_{s=1}^{\infty}\Prb(\widehat C_i^s\ne C_i^s)
 \leq\sum_{s=1}^{\infty}2^{-s}/n<\infty,
\]
the Borel--Cantelli lemma implies that $\widehat C_i^s=C_i^s$ for all sufficiently large $s$ almost surely. For each fixed $j$, player $i$ can therefore recover $C_i^j$ from the entire infinite sequence of binary announcements and her own type $x_i$ by decoding $C_i^s$ for $s\geq j$. Since the sequence of functions $C_i^j$ determines $\ell_i$, player $i$ can recover $\ell_i$ exactly almost surely. Note that the construction in this paragraph can begin after any finite sequence of binary announcements generated using admissible functions, without changing that initial sequence.

At every step the next binary signal takes either value with conditional probability $1/2$ given the previous announcements and each $x_i$, or given the previous announcements and $\zeta$. Hence every sequence of length $T$ has conditional probability $2^{-T}$ given each $x_i$ or $\zeta$ separately. The infinite sequence is therefore independent of each $x_i$ and of $\zeta$ separately, and its unconditional distribution is that of independent binary signals taking $-1$ and $1$ with equal probability. By $L^1$ martingale convergence, \eqref{eq:loc-maintain} holds at $h_\infty$ on each event $\{k\in\mathcal K_i(x_i,\ell_i)\}$. Since $\ell_i$ is decoded and $\E[H_{ik}\mid x,\zeta,h_\infty]=\E[H_{ik}\mid x,\zeta]$, the tower property gives \eqref{eq:moment}.

Finally, the signal $s=\sum_{t\geq1}2^{-t}(1+B_t)/2$ is uniform on $[0,1]$ and determines the sequence except at dyadic rationals, a null set. All conclusions so far transfer to $s$. The conditional probability rules for the successive announcements define a single communication policy conditional only on $(x,\zeta)$. This proves the first part of Theorem~\ref{thm:moment}.

\subsubsection{Step 5: Proof of the second part of the theorem.}
Suppose now that each private message $\ell_i$ takes
at most $K_i$ distinct values. For each $i$ with $K_i>1$, set $C=\ell_i$ (after relabeling the messages if necessary) and let $r_i=\lceil\log_2(n(K_i-1)/\delta)\rceil$. No announcements are needed for a player with $K_i=1$; set $r_i=0$ for such players. Fix the order in which the designer conveys information to the players, and choose a common $\epsilon>0$ such that $(K_i-1)r_i\epsilon\leq\delta/(2n)$ for every $i$ and $T\epsilon/2\leq\eta$, where $T=\sum_i r_i$. Construct the $r_i$ successive binary announcements for each player according to Step 3, using this same $\epsilon$ throughout. By \eqref{eq:block-error}, retaining each player's decoder and taking the union bound gives joint error at most $\delta$ after $T$ binary signals. By admissibility and the law of iterated expectations, the sequence of these binary signals is independent of each $x_i$ and of $\zeta$ separately, and preserves the relevant conditional moments given $(x_i,\ell_i)$.

We now show that the conditional distribution of these $T$ binary signals satisfies the approximate factorization condition \eqref{eq:factor}. For the $t$-th announcement, when the designer conveys information to player $i=i_t$, replace $w_{t-1}$ by
$b_{t-1}=e_{t-1}(x_i)v_{t-1}(h_{t-1},x_i,\ell_i)$, keeping the posterior functions computed under the actual law and choosing bounded versions in $[-1,1]$ everywhere. Here $v_{t-1}$ denotes the function $v$ used for the $t$-th announcement. For a history $h_T=(B_1,\ldots,B_T)$ the resulting kernel is
\[
 \widetilde L(h_T\mid x,\zeta)=\prod_{t=1}^T\frac{1+B_t b_{t-1}}{2}.
\]
Grouping terms by $i_t$ gives the factors in \eqref{eq:factor}. Replace the conditional probability rules for generating the binary signals one at a time, starting with the last signal and working backwards. When replacing the rule for the $t$-th announcement, the preceding history still has its actual law, and the two conditional distributions of the binary signal differ in total variation by $|w_{t-1}-b_{t-1}|/2$. Applying the same subsequent conditional probability rules in both constructions cannot increase this distance. Thus
\[
 \E\|L(\cdot\mid x,\zeta)-\widetilde L(\cdot\mid x,\zeta)\|_{\rm TV}
 \leq\tfrac12\sum_{t=1}^T\E|w_{t-1}-b_{t-1}|\leq\tfrac12 T\epsilon\leq\eta.
\]
The last inequality follows from our choice of $\epsilon$.

Starting with these $T$ binary announcements, apply the construction in the proof of the first part of the theorem to generate the remaining binary announcements. This yields a public signal $s$ satisfying all the conclusions of the first part. Its first $T$ binary digits retain the decoding-error bound and the approximate factorization condition established above, since the additional announcements do not change the joint distribution of $(h_T,x,\zeta)$. This proves the second part of Theorem~\ref{thm:moment}.

\subsubsection{Step 6: Proof of Lemma~\ref{lem:localcorrection}}
\emph{Preliminary argument.} In the proof, we repeatedly encounter the following problem. Given a function $f$ taking values in $[-1,1]$ which approximately satisfies a finite number of moment conditions, we wish to modify $f$ so that these conditions are satisfied exactly, while keeping its values in $[-1,1]$. We first provide a formula for making such a correction, which will be used in both the row and column corrections.

\begin{lemma}[Correction of finitely many moments]\label{lem:scalar-correction}
For a probability measure $\varrho$, an integrable finite-dimensional vector $g$ and a measurable scalar function $|f|\leq1$, define
\[
 G=\int\frac{gg^\top}{1+\|g\|}\,d\varrho,
 \qquad a=G^\dagger\int gf\,d\varrho,
\]
where $G^\dagger$ is the Moore--Penrose inverse. Then
\begin{equation}\label{eq:scalar-correction}
 f^*=\frac{f-a^\top g/(1+\|g\|)}{1+\|a\|}
\end{equation}
satisfies
\[
 \int gf^*\,d\varrho=0,\qquad |f^*|\leq1,\qquad
 |f^*-f|\leq\frac{2\|a\|}{1+\|a\|},
\]
where the inequalities hold almost surely.
\end{lemma}

\begin{proof}
Integrability of $g$ ensures $G$ is finite, and every vector in the null space $\ker G$ is orthogonal to $g$ almost surely, so $\int gf\,d\varrho$ lies in the range of $G$. Hence $Ga=\int gf\,d\varrho$, and
\[
 \int gf^*\,d\varrho
 =\frac{\int gf\,d\varrho-Ga}{1+\|a\|}=0.
\]
Since $|a^\top g|/(1+\|g\|)\leq\|a\|$ and $|f|\leq1$, we have $|f^*|\leq1$. Also,
\[
 |f^*-f|
 =\frac{|a^\top g/(1+\|g\|)+\|a\|f|}{1+\|a\|}
 \leq\frac{2\|a\|}{1+\|a\|}.
\]
\end{proof}

These operations depend measurably on the parameters, including when we compute the pseudoinverse in each finite dimension. We can also apply them to empirical probability measures.

\begin{proof}[Proof of Lemma~\ref{lem:localcorrection}]
Fix $T$ throughout the proof. First consider the case in which there is a finite set $D$ of private messages such that $v(h_T,x_i,\ell_i)=0$ whenever $\ell_i\notin D$. Let $E=\{\ell_i\in D\}$. Write $z^{\prime}=(x_{-i},\zeta)$ and $\nu^{\prime}=(\bigotimes_{j\ne i}F_j)\otimes\nu$. Let $p(h_T,x_i,z^{\prime})$ be the density of $P_{h_T,x_i,z^{\prime}}$ relative to $P_{h_T}\otimes F_i\otimes\nu^{\prime}$, multiplied by $\1_E$. Thus $p$ is a nonnegative density whose integral is at most one.

As in Section~\ref{sec:proof-idea}, we construct a table in which each row corresponds to a realization of player $i$'s type $x_i$ and each column corresponds to a sampled realization of $z^{\prime}=(x_{-i},\zeta)$. We first correct the entries in each row to preserve player $i$'s privacy and conditional moment conditions. We then correct the encryption key to preserve the other players' privacy and conditional moment conditions, as well as independence of the public signal from $\zeta$. As we will show below, the latter correction preserves the conditions already satisfied in each row.

For row $x_i$, let $r(x_i,z^{\prime})$ consist of $1$ and $\1_{\{\ell_i=b\}}R_{ik}(x,\zeta)$ for $b\in D$ and $k\in\mathcal K_i(x_i,b)$. For column $z^{\prime}$, let $c(x_i,z^{\prime})$ consist of $1$ and $R_{jk}(x,\zeta)$ for $j\ne i$ and $k\in\mathcal K_j(x_j,\ell_j)$. Use fixed measurable enumerations of the coordinates. The dimension of $r$ is finite and fixed within each row, and the dimension of $c$ is finite and fixed within each column. Since $\int p|R_{jk}|\,d(P_{h_T}\otimes F_i\otimes\nu^{\prime})\leq\E|R_{jk}|<\infty$, Fubini's theorem, countability of the moment indices, and finiteness of the sets of indices to be preserved imply that $pr$ is integrable over $z^{\prime}$ for almost every $(h_T,x_i)$ and $pc$ is integrable over $x_i$ for almost every $(h_T,z^{\prime})$. The other players' messages and the indices of their moments to be preserved are determined by the column coordinate $z^{\prime}$. The condition $\E[v\mid h_T,x_i]=0$ and \eqref{eq:loc-maintain} imply, for $P_{h_T}\otimes F_i$-almost every $(h_T,x_i)$,
\begin{equation}\label{eq:row-mean}
 \int p(h_T,x_i,z^{\prime})r(x_i,z^{\prime})v(h_T,x_i,\ell_i)\,d\nu^{\prime}(z^{\prime})=0.
\end{equation}
For the first coordinate of $r$ this follows from $\E[v\mid h_T,x_i]=0$; for the coordinates corresponding to the residuals it follows because $v$ is measurable given $(h_T,x_i,\ell_i)$. No constraints for messages outside $D$ are needed on $E$.

\emph{Row correction.} Draw $h_T\sim P_{h_T}$ and independently sample $N$ columns $z^{\prime}_1,\ldots,z^{\prime}_N$ from $\nu^{\prime}$, without sampling the row coordinate $x_i$. Write
\[
 p_k(x_i)=p(h_T,x_i,z^{\prime}_k),\quad r_k(x_i)=r(x_i,z^{\prime}_k),\quad
 v_k(x_i)=v(h_T,x_i,\lambda_i(x_i,\zeta_k)),
\]
where $\zeta_k$ is the auxiliary-variable coordinate of $z^{\prime}_k$. For each $(h_T,x_i)$ and sampled column vector, apply \eqref{eq:scalar-correction} with the uniform empirical measure on $\{1,\ldots,N\}$, $g_k=p_k(x_i)r_k(x_i)$ and $f_k=v_k(x_i)$. This gives entries $q_k(x_i)$ satisfying
\begin{equation}\label{eq:row-correction}
 |q_k(x_i)|\leq1,\qquad \sum_{k=1}^N p_k(x_i)r_k(x_i)q_k(x_i)=0.
\end{equation}
The second equation in \eqref{eq:row-correction} corresponds to the stronger version of player $1$'s incentive condition \eqref{equation:row} in Section~\ref{sec:proof-idea}. As in that example, this condition continues to hold even if we multiply all the entries in the same row by a common number. This property allows us to choose the encryption key in the next step without violating the row conditions.

For almost every $(h_T,x_i)$, the strong law and \eqref{eq:row-mean} give $G_N\to G$ and $N^{-1}\sum_k g_kv_k\to0$ almost surely on a common infinite sample, where $g=pr$ and $G$ is the population matrix. Every $G_N$ maps the null space $\ker G$ to zero since a finite basis of this kernel is orthogonal to every sampled $g_k$ almost surely. On the orthogonal complement of $\ker G$, the restriction of $G_N$ is invertible for all sufficiently large $N$, and the norms of these inverses are bounded. If $G=0$, every sampled $g_k$ vanishes a.s. Hence $a_N=G_N^\dagger N^{-1}\sum_k g_kv_k\to0$ and \eqref{eq:scalar-correction} gives $\max_{k\leq N}|q_k(x_i)-v_k(x_i)|\to0$ a.s.

Write $\E_{\rm ref}$ for expectation over the sampled history and fictitious columns. By exchangeability the expected weighted error equals that of the first column, dominated by the integrable $4p(h_T,x_i,z^{\prime}_1)$. Dominated convergence yields
\begin{equation}\label{eq:row-error}
 \E_{\rm ref}\int \frac1N\sum_{k=1}^N p_k(x_i)|q_k(x_i)-v_k(x_i)|^2\,dF_i(x_i)\longrightarrow0
 \quad(N\to\infty).
\end{equation}
That is, for sufficiently large $N$, we can satisfy all the row conditions exactly while keeping the expected squared difference between the original entries $v_k(x_i)$ and the corrected entries $q_k(x_i)$ arbitrarily small, where the entries are weighted according to their density under the original distribution.

\emph{Column correction.} Atomlessness of $F_i$ gives a sequence of measurable signs $e_m(x_i)\in\{-1,1\}$ with
\begin{equation}\label{eq:weak-signs}
 \int e_m(x_i)g(x_i)\,dF_i(x_i)\longrightarrow0\qquad(g\in L^1(F_i)).
\end{equation}
Recursively bisect cells into equal-measure halves and assign opposite signs at each level. The signs are orthonormal in $L^2(F_i)$; truncation and $|e_m|=1$ extend weak convergence to all $L^1$ tests. These sign functions are fixed independently of the sampled history and columns.

Fix $N$ and condition on the sampled history and columns. All column constraints can be collected in the single finite-dimensional vector function
\[
 g(x_i)=\big(p_k(x_i)c(x_i,z^{\prime}_k)q_k(x_i)\big)_{k=1}^N.
\]
This vector is integrable for almost every draw. Apply \eqref{eq:scalar-correction} on $(X_i,F_i)$ with $f=e_m$. By \eqref{eq:weak-signs}, $\int ge_m\,dF_i\to0$ with $G$ fixed. Hence the corrected multiplier satisfies $|e_m^*|\leq1$, $\int ge_m^*\,dF_i=0$ and $\|e_m^*-e_m\|_\infty\to0$. Set $\widehat q_k=e_m^*q_k$ (see Figure~\ref{fig:correction-table}). Since $e_m^*(x_i)$ is common to all entries in the same row, multiplying each entry by this number preserves the row condition \eqref{eq:row-correction}. Thus, the row and column conditions are simultaneously satisfied:
\begin{align}
 \sum_k p_k(x_i)r_k(x_i)\widehat q_k(x_i)&=0,\label{eq:loc-table}\\
 \int p_k(x_i)c(x_i,z^{\prime}_k)\widehat q_k(x_i)\,dF_i(x_i)&=0\qquad(k=1,\ldots,N).\label{eq:column-correction}
\end{align}
Condition \eqref{eq:column-correction} corresponds to the stronger version of player $2$'s incentive compatibility \eqref{equation:column} in Section~\ref{sec:proof-idea}. As in that example, we impose the relevant conditions separately for each sampled column, rather than after averaging over the sampled columns.

Also $|\widehat q_k|\leq1$. For fixed $N$, dominated convergence, with dominating function $4N^{-1}\sum_k p_k(x_i)$, implies
\begin{equation}\label{eq:column-error}
 \E_{\rm ref}\int \frac1N\sum_{k=1}^N p_k(x_i)|\widehat q_k(x_i)-e_m(x_i)q_k(x_i)|^2\,dF_i(x_i)\longrightarrow0
 \quad(m\to\infty).
\end{equation}
The corrections are jointly measurable since the finite coordinate lists, their integrals and the pseudoinverses are measurable. For exceptional realizations of the sampled history and columns (a set of probability zero), we may set the corrected entries to zero.

\begin{figure}[!htbp]
\centering
\begin{tikzpicture}[x=1.08cm,y=.66cm,font=\small]
 \node at (2.5,1.65) {Sampled values of $z^{\prime}=(x_{-i},\zeta)$};
 \foreach \k/\lab in {0/$z^{\prime}_1$,1/$z^{\prime}_2$,2/$\cdots$,3/$z^{\prime}_k$,4/$z^{\prime}_N$}
  {\node at (\k+.5,.75) {\lab};}
 \fill[gray!7] (0,0) rectangle (5,-3.2);
 \fill[orange!16] (3,0) rectangle (4,-3.2);
 \fill[blue!13] (0,-1.05) rectangle (5,-2.05);
 \draw[gray!65] (0,0) rectangle (5,-3.2);
 \foreach \k in {1,...,4}{\draw[gray!65] (\k,0)--(\k,-3.2);}
 \draw[orange!80!black,line width=.75pt] (3,0) rectangle (4,-3.2);
 \draw[blue!65!black,line width=.85pt] (0,-1.05) rectangle (5,-2.05);
 \foreach \k/\lab in {0/$q_1(x_i)$,1/$q_2(x_i)$,2/$\cdots$,3/$q_k(x_i)$,4/$q_N(x_i)$}
  {\node at (\k+.5,-1.55) {\lab};}
 \node[anchor=east] at (-.16,-1.55) {$x_i$};
 \draw[->,blue!65!black] (5.12,-1.55)--(5.62,-1.55);
 \node[anchor=west,align=left,text=blue!65!black] at (5.74,-1.55)
  {Common row\\multiplier $e_m^*(x_i)$};
 \draw[->,orange!80!black] (3.5,-3.31)--(3.5,-3.87);
 \node[anchor=north,text=orange!80!black] at (3.5,-4.02)
  {Column equations};
\end{tikzpicture}
\caption{After the row correction, multiplying all entries $q_k(x_i)$ in row $x_i$ by the same $e_m^*(x_i)$ preserves the row equations. The multiplier is chosen to satisfy the column equations. The row coordinate $x_i$ is not sampled when forming the table.}
\label{fig:correction-table}
\end{figure}
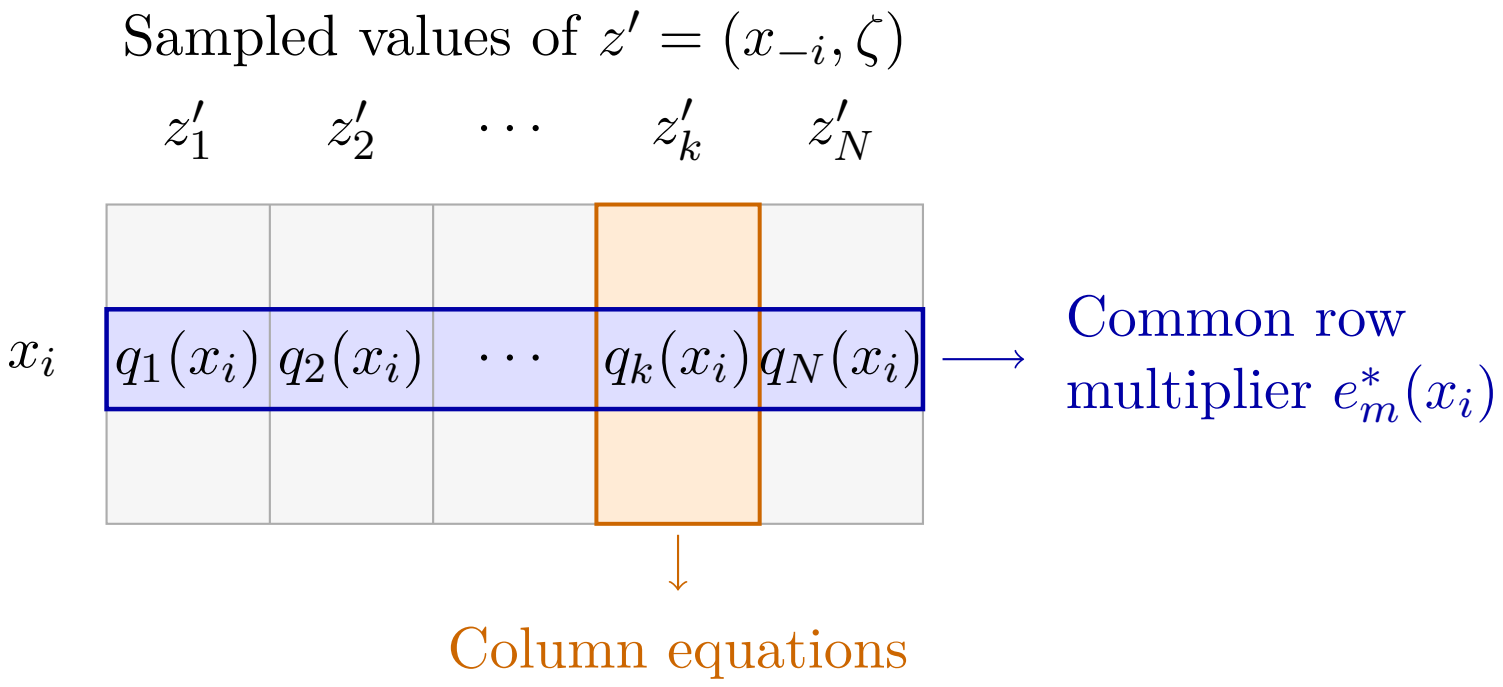

\emph{Averaging over fictitious draws.} We now explain how the designer generates the next public announcement using the corrected entries $\widehat q_k(x_i)$. Given the actual realizations of $(h_T,x_i,z^{\prime})$, on $E$ the designer proceeds as follows:
\begin{enumerate}[label=(\roman*)]
\item Randomly choose an index $J$ from $\{1,\ldots,N\}$, assigning equal probability to each index.
\item Set $z_J^{\prime}=z^{\prime}$ and independently sample the remaining $N-1$ columns from $\nu^{\prime}$.
\item Given the list $Z=(z_1^{\prime},\ldots,z_N^{\prime})$, construct the table and perform the row and column corrections described above.
\item Send $B=1$ with probability $(1+\widehat q_J(x_i))/2$ and $B=-1$ with the remaining probability.
\end{enumerate}
Outside $E$, the designer sends each of the two announcements with probability $1/2$.

To represent this communication procedure mathematically, consider the reference distribution under which $h_T$ and all $N$ columns are sampled as above, and $x_i\sim F_i$ and a uniform index $J\in\{1,\ldots,N\}$ are drawn independently. We extend the notation $\E_{\rm ref}$ to include these additional draws. Conditional on $(h_T,x_i,z_J^{\prime}=z^{\prime})$, the distribution of the index $J$ and the remaining columns is exactly the distribution used in the procedure above. Hence the probability that the designer sends $B=1$ given $(h_T,x_i,z^{\prime})$ is $(1+w(h_T,x_i,z^{\prime}))/2$, where
\[
 w(h_T,x_i,z^{\prime})=\1_E\E_{\rm ref}[\widehat q_J(x_i)\mid h_T,x_i,z^{\prime}_J=z^{\prime}].
\]
Clearly, $|w|\leq1$. We now show that $w$ satisfies the row and column conditions after averaging over the fictitious draws. Recall that the selected coordinates $(h_T,x_i,z^{\prime}_J)$ have law $P_{h_T}\otimes F_i\otimes\nu^{\prime}$. The following vector moment identities are understood on each event on which the corresponding finite list of coordinates is fixed.

Since $J$ is uniformly distributed, the row condition \eqref{eq:loc-table} implies
\[
 \E_{\rm ref}[p_J(x_i)r_J(x_i)\widehat q_J(x_i)\mid h_T,x_i,Z]
 =\frac1N\sum_{k=1}^N p_k(x_i)r_k(x_i)\widehat q_k(x_i)=0.
\]
Taking the expectation conditional on $(h_T,x_i)$ and using the definition of $w$, we obtain
\[
 \int p(h_T,x_i,z^{\prime})r(x_i,z^{\prime})w(h_T,x_i,z^{\prime})\,d\nu^{\prime}(z^{\prime})=0.
\]
Here the weight $p_J(x_i)r_J(x_i)$ is determined by $(h_T,x_i,z^{\prime}_J)$, so we can replace $\widehat q_J(x_i)$ by its conditional expectation given these variables. The factor $\1_E$ causes no change in the integral because $p$ is zero outside $E$. By the definition of $p$ and $r$, the first coordinate of this identity gives $\E[w\mid h_T,x_i]=0$, and the remaining coordinates give the conditional moment conditions \eqref{eq:loc-resid} for player $i$ under the original distribution. No moment conditions need to be checked outside $E$, where $w=0$.

Similarly, by the column condition \eqref{eq:column-correction}, for each sampled table and selected index $J$,
\[
 \E_{\rm ref}[p_J(x_i)c(x_i,z_J^{\prime})\widehat q_J(x_i)\mid h_T,Z,J]
 =\int p_J(x_i)c(x_i,z_J^{\prime})\widehat q_J(x_i)\,dF_i(x_i)=0.
\]
Taking the expectation conditional on $(h_T,z^{\prime}_J=z^{\prime})$ and using the definition of $w$ as above, we obtain
\[
 \int p(h_T,x_i,z^{\prime})c(x_i,z^{\prime})w(h_T,x_i,z^{\prime})\,dF_i(x_i)=0.
\]
Since the other players' types, messages and moment indices, as well as $\zeta$, are determined by $z^{\prime}$, the definition of $p$ and $c$ and the tower property imply $\E[w\mid h_T,x_j]=0$ and the required moment identities \eqref{eq:loc-resid} for each $j\ne i$, as well as $\E[w\mid h_T,\zeta]=0$. Thus all the admissibility conditions \eqref{eq:loc-fair1}--\eqref{eq:loc-resid} hold under the original distribution.

Conditional Jensen's inequality and the same density identity yield
\[
 \E[|w-e_mv|^2]\leq \E_{\rm ref}\int\frac1N\sum_{k=1}^N p_k(x_i)|\widehat q_k(x_i)-e_m(x_i)v_k(x_i)|^2\,dF_i(x_i).
\]
By the weighted $L^2$ triangle inequality and \eqref{eq:row-error}--\eqref{eq:column-error}, take first $N$ and then $m$ large enough to make the bound smaller than $\epsilon^2$.

\emph{Extension to countably many messages.} For general countable $\ell_i$, let $D_s$ increase through finite sets to the range of $\ell_i$ and $E_s=\{\ell_i\in D_s\}$. Define
\[
 b_s=\frac{\E[v\1_{E_s}\mid h_T,x_i]}{\Prb(E_s\mid h_T,x_i)},\qquad
 v_s=\1_{E_s}\frac{v-b_s}{1+|b_s|},
\]
with $b_s=0$ whenever the denominator is zero. Then $\E[v_s\mid h_T,x_i]=0$, $|v_s|\leq1$, and $v_s\to v$ in $L^2$ by bounded convergence since $b_s\to0$ almost surely. Apply the finite-message case to $v_s$ and use the triangle inequality and $|e|=1$. This retains the bound $|w|\leq1$ and proves \eqref{eq:bounded-correction}.
\end{proof}

\section{Proofs of the results in Section \ref{sec:finite}}
\label{app:finiteproofs}
\begin{proof}[Proof of Theorem~\ref{base:thm:main}]
Fix the joint distribution of $(\xi,a)$ under a BCE. Apply Theorem~\ref{thm:moment} with $\zeta=a$, $\ell_i=a_i$ and $H_{ib}=u_i(a,\xi)-u_i(b,a_{-i},\xi)$ for every $b\in A_i$. Each player follows the decoded recommendation, so that $\sigma_i(x_i,s)=a_i$. This is optimal because BCE obedience ensures that the conditional expected payoff difference $H_{ib}$ is nonnegative given $(x_i,a_i)$, and \eqref{eq:moment} preserves this conditional expectation when player $i$ observes $(x_i,s)$. These strategies induce the original BCE distribution of $(\xi,a)$, and $s$ is independent of $a$ and of each $x_i$ separately. The designer first draws the recommendations according to their conditional distribution under the BCE given $\xi$, and then draws $s$ conditional on $(x,a)$. The conditional distribution of $s$ given $\xi$, obtained by averaging over the recommendations $a$, defines the public communication policy. Conversely, as explained in Section~\ref{sec:model}, an equilibrium outcome under public communication is also a BCE outcome.
\end{proof}

\begin{proof}[Proof of Corollary~\ref{base:cor:generalstate}]
Set $\zeta=(\omega,a)$ and $\ell_i=a_i$ in Theorem~\ref{thm:moment}, with the same payoff differences as in the preceding proof. The additional absolute continuity assumption, together with the finiteness of the action sets, implies that the joint distribution of $(x,\zeta)$ satisfies \eqref{eq:markdom}. The theorem yields $s\ind (\omega,a)$ in addition to the other properties.
\end{proof}

\section{Proofs for Adverse Equilibrium Selection}\label{app:adversarialproofs}
\subsection{Interim Correlated Rationalizability}\label{app:icr}

We first establish a result for interim correlated rationalizability (ICR) in the sense of \citet{DFM}. It will give both the exact result for finite ordered actions and the approximation results for compact ordered actions.

Work in the reduced game of Section~\ref{sec:model}. Let $A_i$ be nonempty compact metric spaces and take jointly measurable payoffs continuous in actions almost surely. We assume that the absolute values of all unilateral payoff differences are bounded by an integrable random variable. This is automatic for bounded payoffs and follows from integrability of the finitely many payoff differences when actions are finite. On product spaces, define the distance between two profiles as the maximum of the distances between their components. Write $R_i^0(t_i)=A_i$ and $R_{-i}^r=\prod_{j\ne i}R_j^r(t_j)$. An action belongs to $R_i^{r+1}(t_i)$ if it is a best response to some conjecture with the given posterior over $(\xi,t_{-i})$ and opponents' actions in $R_{-i}^r$ almost surely. Opponents' actions may be correlated with one another and with $(\xi,t_{-i})$. Write $R_i^\infty=\bigcap_r R_i^r$. Statements about information realizations hold almost surely.

For nonempty compact sets define $e(C,D)=\max_{a\in C}\min_{b\in D}d(a,b)$. This measures how far actions in $C$ can lie outside $D$.

\begin{proposition}[Preservation of ICR]\label{prop:icr}
Maintain Assumption~\ref{ass:records}. Fix any unrestricted private communication policy.
\begin{enumerate}[label=(\roman*)]
\item For finite actions there is a privacy-preserving public signal $s$ and a coupling preserving the state such that $\widehat R_i^r(x_i,s)=R_i^r(t_i)$ simultaneously for all players and rounds, including the limit.
\item For compact actions there are finite-valued privacy-preserving public signals $s_k$ coupled to the benchmark with the same state such that
\begin{equation}\label{eq:icrexcess}
 \sup_{r\in\{0,1,\ldots,\infty\}}\max_i
 e\big(\widehat R_i^{r,k}(x_i,s_k),R_i^r(t_i)\big)
 \longrightarrow0\quad\text{in probability}.
\end{equation}
\end{enumerate}
For finite actions, (ii) gives simultaneous inclusion of all public sets in the corresponding private sets with probability tending to one. If every private limiting set is a singleton, the exact construction in (i) reproduces the unique equilibrium outcome, and in (ii) all public equilibrium actions converge in probability to the private profile uniformly over equilibria.
\end{proposition}

\begin{proof}
\emph{A condition for an action to survive elimination.} Fix $i$. For a measurable nonempty compact set $D=D(\xi,t)\subseteq A_{-i}$ and $\alpha\in\Delta(A_i)$ define
\[
 G(a,\alpha,D,\xi)=\min_{b\in D}
 \{u_i(\alpha,b,\xi)-u_i(a,b,\xi)\},\qquad
 F_D(a,\alpha)=\E[G(a,\alpha,D,\xi)\mid t_i].
\]
Equip the set of mixed actions with the weak topology, and define the payoff to a mixed action as the expected payoff under that action. By the measurable maximum theorem and continuity on compact sets, $G$ is measurable and continuous in $(a,\alpha)$ almost surely. Treating $G$ as a random continuous function of $(a,\alpha)$, take its conditional expectation in $C(A_i\times\Delta(A_i))$. This gives versions of the conditional expectations that are continuous in $(a,\alpha)$. An action $a$ is supported by a conjecture on $D$ exactly when
\begin{equation}\label{eq:icrtest}
 \max_{\alpha\in\Delta(A_i)} F_D(a,\alpha)=0.
\end{equation}
The maximum is nonnegative by the deviation to $a$ itself. If there is a conjecture under which $a$ is a best response, the expected payoff gain from any mixed deviation is nonpositive. Since $F_D$ takes the minimum over the possible opponents' actions, $F_D(a,\alpha)$ must be nonpositive for every $\alpha$.

For the converse we give one argument covering both a fixed posterior and the measurable choice of conjectures across types. In the latter case let $a=a(t_i)$ satisfy \eqref{eq:icrtest} on a $t_i$-measurable event $E$. Consider all probability kernels $q(db\mid\xi,t)$ supported on $D$. They form a nonempty convex weak-* compact set by the kernel compactness argument in Appendix~\ref{app:generaladversarial}, applied to the single input $(\xi,t)$. Nonemptiness follows by measurable selection, and the restriction that the conjecture assign probability one to $D$ is equivalent to the closed constraint that the integral of $d(b,D)$ be zero. This compactness argument does not require absolute continuity with respect to a product measure.

For every pure deviation $c$ in a countable dense subset of $A_i$ and bounded nonnegative measurable weight $w(t_i)$ impose
\[
 \E\left[\1_E w(t_i)\int
 \{u_i(c,b,\xi)-u_i(a,b,\xi)\}\,q(db\mid\xi,t)\right]\leq0.
\]
These are closed linear inequalities. If no conjecture satisfies all these inequalities, compactness implies that some finite subset of the inequalities has no common solution. Separating the compact convex set of attainable left-side vectors from the set of vectors with all coordinates nonpositive gives a nonnegative combination with strictly positive minimum. Normalize the combined weights at each $t_i$ where their sum is positive to obtain a mixture $\alpha(t_i)$. The minimum over the conjectures $q$ can be obtained by choosing a minimizing opponents' action for each realization of $(\xi,t)$, using measurable selection. Writing $W_0(t_i)$ for the sum of the weights, the minimum is $\E[\1_E W_0 F_D(a,\alpha)]$, which is nonpositive by \eqref{eq:icrtest}. This contradiction gives a kernel satisfying all the inequalities. Taking the weights $w(t_i)$ to be indicators of events and using continuity in actions then gives interim optimality on $E$. The same proof for a single posterior takes $E$ to be the whole space and the weights constant.

Thus each round has measurable compact surviving sets, which are nonempty by taking a best response to any selection of opponents' surviving actions. The sets of surviving actions decrease as the elimination procedure proceeds. For decreasing compact $D_r$ the minima in $G$ increase to the minimum on their intersection. By Dini's theorem this convergence is uniform in $(a,\alpha)$ at each state where payoffs are continuous. Applying conditional dominated convergence to the sup-norm errors shows that the limiting sets satisfy the same test against one another. Every BNE is supported on the surviving sets by induction. If the limiting sets are singletons, the limiting test makes their unique profile a BNE.

\emph{Exact disclosure for finite actions.} For each action $a$ let $\tau$ be its first deletion round, or $\infty$ if it survives forever. At a finite deletion the test is strictly positive for some rational mixture. On $\{\tau>1\}$ use the preceding argument to select a single supporting kernel with $D=R_{-i}^{\tau-2}$ for finite $\tau$ and $D=R_{-i}^\infty$ otherwise (take $D=A_{-i}$ off this event). This is the condition that the action survives the last round before its deletion, or the limiting condition if it is never deleted. Because earlier sets of surviving opponents' actions contain the later sets, the same conjecture supports the action in every earlier round. Write $q_b$ for its weights.

For each player let $\ell_i$ list the deletion times of all actions and, for each finite deletion time, the first rational mixture in a fixed enumeration for which the condition for deletion holds. These records are countably valued. Apply Theorem~\ref{thm:moment} with $\zeta=\ell$ and the following moments for each $i,a$:
\begin{itemize}
\item On $\{\tau<\infty\}$ preserve $G(a,\alpha,R_{-i}^{\tau-1},\xi)$ for the recorded mixture.
\item On $\{\tau>1\}$ preserve $\sum_b q_b(u_i(c,b,\xi)-u_i(a,b,\xi))$ for each $c\in A_i$.
\end{itemize}
Set the moments to zero outside the indicated events. The conjecture weights enter only as auxiliary variables. The designer draws $m$ under the private policy and generates $s$ given $(x,\ell)$. Because the relevant events and mixed deviations are recorded in $\ell_i$, the strict inequalities that justify deletion and the weak inequalities that justify survival continue to hold when we condition first on $(x_i,\ell_i)$ and then, using Theorem~\ref{thm:moment}, on $(x_i,s)$.

We now show by induction that the surviving sets under private and public communication coincide, starting from the same sets of available actions. If the preceding sets agree, the recorded strict inequality deletes each action due to disappear in this round. For a surviving action the supporting weights are concentrated on a subset of the preceding opponents' sets. To obtain a public conjecture, average these weights conditional on $(\xi,x,s)$. This preserves their support by the induction hypothesis and their interim payoff comparisons by the tower property. Thus every surviving action remains a best response to an admissible conjecture. Previously deleted actions stay deleted because the surviving sets decrease across rounds. This proves equality at every round and hence at the limit.

\emph{Approximation for compact actions.} We prove \eqref{eq:icrexcess} for any sequence of information fields $\mathcal J_i^k$ coupled to the benchmark with the same state and satisfying, for each bounded benchmark variable $H$,
\begin{equation}\label{eq:icrprojection}
 \E[H\mid\mathcal J_i^k]-\E[H\mid t_i]\longrightarrow0\quad\text{in }L^1.
\end{equation}
Here variables under the original private communication policy are functions of $(\xi,m)$. Corollary~\ref{cor:conditionalapprox} gives such finite public signals with $\mathcal J_i^k=\sigma(x_i,s_k)$: apply it to growing finite lists from a countable dense family of bounded functions in $L^1(P_{\xi,m})$, with errors tending to zero. Draw these signals conditionally independently given the benchmark. Since conditional expectation does not increase the $L^1$ norm, convergence extends from this dense family to all integrable variables, and approximation by simple functions gives the same result for integrable variables in any separable $C(K)$ with the sup norm, for compact metric $K$.

Suppose the maximum distance of public surviving actions from the corresponding private surviving sets tends to zero in probability at round $r$, as it does initially. Put $D=R_{-i}^r$, $D_k=\widehat R_{-i}^{r,k}$, so $e(D_k,D)\to0$ in probability. Define $\widehat F_k$ using $D_k$ and $\mathcal J_i^k$ in place of $D$ and $t_i$. By statewise uniform continuity in opponents' actions,
\[
 \Delta_k=\sup_{a,\alpha}\big[G(a,\alpha,D,\xi)-G(a,\alpha,D_k,\xi)\big]_+
 \longrightarrow0\quad\text{in }L^1.
\]
Indeed, a minimizer in $D_k$ is within $e(D_k,D)$ of a point in $D$. The resulting bound from uniform continuity tends to zero in probability and is bounded by twice the integrable bound on payoff differences. Conditioning and applying \eqref{eq:icrprojection} to the random function $G(\cdot,\cdot,D,\xi)$ gives
\[
 \E\sup_{a,\alpha}[F_D(a,\alpha)-\widehat F_k(a,\alpha)]_+
 \leq \E\Delta_k+
 \E\|\E[G(\cdot,\cdot,D,\xi)\mid\mathcal J_i^k]-F_D\|_\infty\to0.
\]
By \eqref{eq:icrtest}, $\max_\alpha F_D(a,\alpha)$ therefore tends to zero in probability uniformly over the new surviving actions. By compactness and continuity, the minimum of this function over actions at distance at least $\delta>0$ from its zero set (the private surviving set for the next round) is strictly positive whenever such actions exist. Excluding realizations where this minimum is arbitrarily small proves the induction step.

Finally, $e(R_i^r,R_i^\infty)\downarrow0$ almost surely because the sets are nested, nonempty and compact. For every $q\geq r$, including infinity,
\[
 e(\widehat R_i^{q,k},R_i^q)
 \leq e(\widehat R_i^{r,k},R_i^r)+e(R_i^r,R_i^\infty).
\]
Choose $r$ large so that the private surviving sets are close to their limits, and then use convergence for the finitely many rounds up to $r$. This proves \eqref{eq:icrexcess}. Finite public policies admit BNE by Appendix~\ref{app:generaladversarial} under its bounded payoff assumptions (or normalize by subtracting the payoff at a fixed own action and use the integrable envelope in its continuity argument).
\end{proof}

\subsection{The Smallest and Largest Equilibria}\label{app:extremal}
Suppose actions are compact subsets of $\R$ and payoffs have increasing differences. At every round, the smallest and largest surviving actions equal the lower and upper best-response iterates. Indeed, suppose the lower iterates are the minima at round $r$. The conjecture assigning probability one to these opponents' actions conditional on $(\xi,t)$ supports the next lower iterate. Against this conjecture the iterate is strictly preferred to every smaller action. Increasing differences preserve each strict comparison against any conjecture supported on $R_{-i}^r$. Thus no smaller action survives. Start the lower iteration at the smallest feasible actions. The corresponding argument for the upper iteration starts at the largest feasible actions and reverses the order comparisons.

At the limit the same argument applies because the limiting sets satisfy the survival test against one another. Their minima and maxima are therefore equilibrium profiles, and every equilibrium, including mixed equilibria, lies between them almost surely. This also proves the extremal equilibrium claims of Section~\ref{sec:adversarial}.

\begin{proof}[Proof of Theorem~\ref{thm:strongfull}]
Apply Proposition~\ref{prop:icr}(i) and take the minimum and maximum of each surviving set. On the common probability space, the same public signal reproduces both iterations under the original private communication policy and their limits. The records $\ell_i$ determine the two paths because they specify the surviving sets at every round.
\end{proof}

\begin{proof}[Proof of Lemma~\ref{lem:monotonefiniteprivate}]
Send a finite-valued function of each original private message, using progressively finer partitions that together determine that message. Martingale convergence gives \eqref{eq:icrprojection}. For the smallest equilibrium actions $a$ under $\pi$ and $a^k$ under the quantized policies $\pi_k$, \eqref{eq:icrexcess} at the limit gives $(a-a^k)_+\to0$ in probability. For nondecreasing $W$,
\[
 V(\pi_k)=\E[W(a^k,\xi)]\geq\E[W(\min\{a^k,a\},\xi)].
\]
The componentwise minimum converges to $a$ in probability. Lower semicontinuity and Fatou's lemma along an almost surely convergent subsequence attaining the lower limit give $\liminf_k V(\pi_k)\geq V(\pi)$. Reverse the action order for nonincreasing $W$.
\end{proof}

\begin{proof}[Proof of Corollary~\ref{cor:finiteunique}]
Under increasing differences the two iterations converge to the unique equilibrium profile $a^*$. In particular the limiting ICR sets are singletons. The two-sided iteration bound from \eqref{eq:icrexcess} gives, componentwise, for any public equilibrium actions $\widehat a^k$,
\[
 |\widehat a^k-a^*|\leq
 \max\{(a^*-\min\widehat R^{\infty,k})_+,
          (\max\widehat R^{\infty,k}-a^*)_+\}.
\]
The right side converges to zero in probability independently of equilibrium selection. Compactness gives convergence in expected distance for any compatible metric. The same argument applies to refining quantizations of an exact public report generating its sigma-field, by \eqref{eq:icrprojection}.

Under \eqref{eq:adversarialAC}, enlarge the state to $(\xi,m)$ by drawing $m$ under $\pi$. Sending $m_i$ to player $i$ guarantees zero for the auxiliary objective $-d_A(a,a^*(x,m))$. Apply Theorem~\ref{thm:generaladversarial} with error $\varepsilon/2$ and use the resulting conditional distribution of the public signal after drawing $m$. This preserves the public players' information and incentives on the desired coupling. In both cases, for finite actions we can choose the discrete metric (zero for identical profiles and one otherwise), so the bound on expected distance gives the total variation conclusion.
\end{proof}

\subsection{General Adversarial Irrelevance}\label{app:generaladversarial}

We prove Theorem~\ref{thm:generaladversarial} allowing each player to have additional initial information $y_i$ that the designer does not observe. Write $z_i=(x_i,y_i)$, $\xi=(\omega,x,y)$ and $t_i=(z_i,m_i)$. Policies depend only on $(\omega,x)$ and privacy requires $s\ind x_i$. Maintain Assumption~\ref{ass:records} and assume $P_z\ll\bigotimes_i P_{z_i}$. Throughout this proof \eqref{eq:adversarialAC} applies to the full information $t_i$ just defined. We prove the same guarantee and value equalities for this environment. Taking each $y_i$ constant gives the stated theorem. We first take $W$ continuous in actions almost surely.

Write $U_i(\sigma)$ for player $i$'s ex ante payoff under a fixed policy, and $U_0(\sigma)$ for the designer's payoff. Define player $i$'s ex ante regret by
\[
 r_i(\sigma)=\sup_{\beta_i}\{U_i(\beta_i,\sigma_{-i})-U_i(\sigma)\},
\]
where the supremum is over all measurable strategies given her information. Thus $r_i(\sigma)$ is the largest ex ante payoff improvement player $i$ can obtain by deviating alone. A profile is a BNE if and only if every player's regret is zero. Indeed, a profitable interim deviation on a set of positive probability gives a profitable ex ante deviation, using a countable dense subset of $A_i$ and continuity in actions.

\paragraph{Equilibrium existence and stability.} Fix a policy $\rho$ satisfying the information domination condition \eqref{eq:adversarialAC}, with $t_i$ denoting player $i$'s information. Endow the space of player $i$'s strategies with the weak-* topology induced by $L^1(P_{t_i};C(A_i))$: convergence means convergence of all integrals of the form
\[
 \int g(t_i)\int \varphi(a_i)\,\sigma_i(da_i\mid t_i)\,P_{t_i}(dt_i),
 \qquad g\in L^1(P_{t_i}),\ \varphi\in C(A_i).
\]
This space is convex and compact: probability kernels identify with positive linear functionals on $L^1(P_{t_i};C(A_i))$ whose restrictions to functions constant in $a_i$ are integration against $P_{t_i}$. By the Riesz representation theorem (using separability of $C(A_i)$), such functionals are represented by probability kernels. The normalization and positivity conditions are weak-* closed and the functionals lie in the unit ball. Banach--Alaoglu gives compactness, and the topology is metrizable on this set by separability of $L^1(P_{t_i};C(A_i))$.

For a bounded measurable payoff $v(a,\xi)$ continuous in $a$ almost surely, take its conditional mean given $t$ as a $C(A)$-valued function and let
\[
 f(t)(a)=\frac{dP_t}{d\mu_t}(t)\E[v(a,\xi)\mid t],\qquad
 \mu_t=\bigotimes_i P_{t_i}.
\]
Then $f\in L^1(\mu_t;C(A))$. The ex ante payoff is the integral of $f(t)(a)$ against $\mu_t(dt)\prod_i\sigma_i(da_i\mid t_i)$. In $L^1(\mu_t;C(A))$, $f$ can be approximated by finite sums of products $\prod_i g_i(t_i)\varphi_i(a_i)$, where $g_i$ are bounded measurable and $\varphi_i\in C(A_i)$. This follows by approximating by simple functions, approximating their measurable sets by finite unions of rectangles, and using Stone--Weierstrass for their values in $C(A)$. Each product gives a continuous functional of the strategy profile, and the error for any profile is bounded by the approximation error in $L^1(\mu_t;C(A))$. Thus the expected payoffs are jointly continuous.

Kakutani--Fan--Glicksberg now gives existence of BNE, since each player's best-response correspondence has nonempty compact convex values and a closed graph. The BNE set is compact, and the continuous objective attains its minimum on it. Moreover, for every $\gamma>0$ there is an $\alpha>0$ such that
\begin{equation}\label{eq:adversarialstability}
 \max_i r_i(\sigma)\leq\alpha\quad\Longrightarrow\quad U_0(\sigma)\geq V(\rho)-\gamma.
\end{equation}
Otherwise a sequence of profiles with regrets tending to zero and designer payoffs below $V(\rho)-\gamma$ has a convergent subsequence. Each fixed deviation's payoff gain is continuous, so its limit is a BNE, contradicting continuity of $U_0$.

For finite or countable messages, the law of $(z,m)$ is dominated by $(\bigotimes_i P_{z_i})\otimes(\bigotimes_i\nu_i)$, where $\nu_i$ is a full-support discrete probability on the message space of $i$. Grouping coordinates by $t_i$, this gives domination by a product measure. Domination by a product of reference measures implies domination by the product of the actual marginals: the joint law is supported on the product of the sets where the respective marginal densities are positive. Hence \eqref{eq:adversarialAC} holds, including when a common finite public signal is sent to every player.

\paragraph{Construction of the public communication policy.} Fix a private policy $\pi$ satisfying \eqref{eq:adversarialAC}. Write $P^b$ for the benchmark law of $t=(z,m)$ and $v_j(t,a)=\E[u_j(a,\xi)\mid t]$ for $j=0,\ldots,n$, with $u_0=W$. Choose versions continuous in $a$ and let $B\geq1$ bound all payoffs in absolute value. The public signal below is drawn conditional only on $t$. Hence, even when we condition additionally on the public signal, the expected payoffs given $t$ are still $v_j(t,a)$, and we can use these functions in both games.

For each player let $C_i=(c_i(z_i),\ell_i)$, where $c_i(z_i)$ and $\ell_i=\lambda_i(m_i)$ index finite partitions of her initial information and message, respectively. We encode only $\ell_i$ but evaluate deviations using the full private information $t_i$. Write $C=(C_i)_i$. To approximate the original joint law of $t$, construct a distribution $R$ that has the original law of $C$ but makes the players' information independent conditional on $C$:
\[
 R=P^b(C)\prod_i P_{t_i}(dt_i\mid C_i).
\]
By \eqref{eq:adversarialAC}, $f=dP^b/d\mu$ exists for $\mu=\bigotimes_i P_{t_i}$. Because each $C_i$ depends only on $t_i$ and $\mu$ is a product measure, the density of $R$ relative to $\mu$ is $dR/d\mu=\E_\mu[f\mid C]$. As the partitions refine and generate the information sigma-fields, $L^1$ martingale convergence gives
\[
 d_R:=\|P^b-R\|_{\rm TV}=\tfrac12\|f-\E_\mu[f\mid C]\|_{L^1(\mu)}\longrightarrow0.
\]
Similarly, putting $v_j^C(C,a)=\E_{P^b}[v_j(t,a)\mid C]$, we have
\begin{equation}\label{eq:genadpayerror}
 e:=\max_{0\leq j\leq n}\E_{P^b}\big[\sup_{a\in A}|v_j(t,a)-v_j^C(C,a)|\big]\longrightarrow0.
\end{equation}
Indeed, conditional expectations converge in $L^1(P^b;C(A))$, as is seen by first approximating the payoff functions by simple $C(A)$-valued functions and applying scalar martingale convergence. The bound is uniform over strategy profiles and deviations.

Apply Theorem~\ref{thm:moment} with $\zeta=\ell=(\ell_i)_i$ and the auxiliary player for $U=C$. The designer need not observe $C$. For any $\eta,\delta\in(0,1)$ we obtain a finite-valued public signal $s$ with conditional distribution $L$ given $(x,\ell)$ satisfying \eqref{eq:factor} and
\begin{equation}\label{eq:genaddec}
 s\ind x_i\quad(\forall i),\qquad s\ind C,\qquad
 \Prb(\exists i:d_i(x_i,s)\ne \ell_i)\leq\delta.
\end{equation}
The designer draws $m$ from $\pi(dm\mid\omega,x)$ and then $s$ from $L(\cdot\mid x,\ell)$. Averaging this conditional distribution of $s$ over the private messages $m$ gives the privacy-preserving public policy $K$.

Write $P^{b,s}=P^b L$ and $\widetilde Q=R\widetilde L$. Replacing $L$ by $\widetilde L$ while keeping the original distribution $P^b$ changes the joint distribution by at most $\eta$ in total variation, by \eqref{eq:factor}. Replacing $P^b$ by $R$ then costs at most $d_R$. Under $\widetilde Q$, the conditional law of $t$ given $(C,s)$ is a product because the likelihood factors by player. Its $i$-th factor $Q_i(dt_i\mid C_i,s)$ is obtained by normalizing
\[
 k_i(s,x_i,\ell_i)P_{t_i}(dt_i\mid C_i).
\]
If the normalizing integral is zero, use $P_{t_i}(dt_i\mid C_i)$ instead. In particular, this conditional distribution depends only on player $i$'s own partition indices $C_i$ and on $s$.

We next construct a distribution $Q$ that has the actual joint distribution of $(C,s)$ while retaining the product conditional distributions just obtained. Set
\[
 Q=P_s\,P^b(C)\prod_i Q_i(dt_i\mid C_i,s).
\]
By \eqref{eq:genaddec}, $Q$ and $P^{b,s}$ agree on $(C,s)$. Hence the distance from $Q$ to $\widetilde Q$ equals the distance between the corresponding marginals of $P^{b,s}$ and $\widetilde Q$. Thus
\[
 d_Q:=\|P^{b,s}-Q\|_{\rm TV}\leq 2\|P^{b,s}-\widetilde Q\|_{\rm TV}
 \leq 2(d_R+\eta).
\]
We can therefore make $e,d_R,d_Q,\delta$ arbitrarily small by first refining the partitions and then choosing $\eta$ and $\delta$ small.

\paragraph{Constructing a private strategy profile from a public equilibrium.} Let $\widehat\sigma$ be any BNE under $K$. For each $s$ define a profile in the original private game by
\[
 \sigma_i^s(\cdot\mid t_i)=\int\widehat\sigma_i(\cdot\mid z_i^{\prime},s)\,Q_i(dt_i^{\prime}\mid C_i,s),
 \qquad t_i^{\prime}=(z_i^{\prime},m_i^{\prime}),
\]
where $C_i$ is evaluated at $t_i$. Under $Q$ the public profile conditional on $(C,s)$ induces the same action distribution as $\sigma^s$ under $R$ conditional on $C$, by conditional independence. Thus the two profiles give identical expected payoffs for $v_j^C$ after averaging over $s$.

The same comparison holds for deviations. For each $s$ take any private deviation $\beta_i^s(\cdot\mid t_i)$ and average it under $P_{t_i}(dt_i\mid C_i)$ to obtain $\bar\beta_i^s(\cdot\mid C_i)$. Under $R$ this preserves its payoff against $\sigma_{-i}^s$ for $v_i^C$, since the conditional law of $t_i$ given $C$ depends only on $C_i$. Under $Q$ the same payoff is obtained against $\widehat\sigma_{-i}$ using $\bar\beta_i^s$ evaluated at the actual partition indices $C_i$. The public player can use $(c_i(z_i),d_i(x_i,s))$ in place of $C_i$, at a cost under $P^{b,s}$ of at most $2B\delta$ by \eqref{eq:genaddec}. Define the deviation arbitrarily when the corresponding partition cell has probability zero.

For any profile or deviation, replacing $(P^{b,s},v_j)$ by $(Q,v_j^C)$ costs at most $e+2Bd_Q$, and replacing $(P^b,v_j)$ by $(R,v_j^C)$ costs at most $e+2Bd_R$. Applying both comparisons to the equilibrium and the deviation, public optimality bounds the average private gain by $4e+4B(d_Q+d_R)+2B\delta$. Since $s$ is finite, we may take the supremum over private deviations separately for each $s$, giving
\begin{equation}\label{eq:genadregret}
 \E_s[r_i(\sigma^s)]\leq4e+4B(d_Q+d_R)+2B\delta.
\end{equation}
The same payoff comparisons for the designer give
\begin{equation}\label{eq:genadW}
 \E_{K,\widehat\sigma}[W]-\E_s[U_0(\sigma^s)]\geq-2e-2B(d_Q+d_R).
\end{equation}

Fix $\gamma>0$ and choose $\alpha>0$ as in \eqref{eq:adversarialstability} for the original private policy $\pi$. By Markov's inequality and \eqref{eq:genadregret}, the probability of $\max_i r_i(\sigma^s)>\alpha$ is at most $q=n(4e+4B(d_Q+d_R)+2B\delta)/\alpha$. Outside this event, $U_0(\sigma^s)\geq V(\pi)-\gamma$ by \eqref{eq:adversarialstability}; on the event the payoff is at least $-B$. Hence \eqref{eq:genadW} gives
\[
 \E_{K,\widehat\sigma}[W]\geq V(\pi)-\gamma-2Bq-2e-2B(d_Q+d_R).
\]
All bounds are independent of the choice of public equilibrium, and a public equilibrium exists by the information domination condition for finite signals. Choosing $\gamma$ small and then the approximation errors small proves $V(K)\geq V(\pi)-\varepsilon$.

\paragraph{Lower semicontinuous designer payoffs.} Suppose now that $W$ is only lower semicontinuous in $a$ almost surely. Modify it on a set of states of probability zero and, for a metric $d_A$ inducing the topology of $A$, define
\[
 W_m(a,\xi)=\min_{b\in A}\{W(b,\xi)+m d_A(a,b)\}.
\]
These functions are bounded, jointly measurable, and Lipschitz continuous in $a$, and $W_m\uparrow W$ pointwise. Measurability follows from the measurable projection theorem for Borel sets with sigma-compact sections: for each real $c$, the strict sublevel set of $W(b,\xi)+m d_A(a,b)$ has sigma-compact sections in $b$ by lower semicontinuity and compactness. The pointwise limit follows since a minimizing $b$ lies within distance $2B/m$ of $a$. For any policy $\rho$ satisfying the information domination condition, the designer's expected payoff with objective $W$ is the increasing limit of the continuous payoffs with objectives $W_m$ and hence is lower semicontinuous on the compact strategy space. It attains its minimum on the nonempty compact BNE set. Denote the minimum with objective $W_m$ by $V_m(\rho)$. Then $V_m(\rho)\uparrow V(\rho)$: choose minimizing equilibria for $W_m$ and pass to a convergent subsequence with limit $\sigma^*$. For every fixed $j$, monotonicity and continuity imply $\lim_m V_m(\rho)\geq\E_{\rho,\sigma^*}[W_j]$. Taking $j\to\infty$ gives the claim, since $V_m(\rho)\leq V(\rho)$. For a given $\pi$ satisfying \eqref{eq:adversarialAC}, choose $m$ so that $V_m(\pi)\geq V(\pi)-\varepsilon/2$, and apply the continuous-objective result to obtain $K$ with $V_m(K)\geq V_m(\pi)-\varepsilon/2$. Since $W\geq W_m$, we have $V(K)\geq V(\pi)-\varepsilon$. Finally, any finite-valued public policy can be sent privately as a common finite message, satisfying \eqref{eq:adversarialAC}. This proves both value equalities, including \eqref{eq:generaladversarialvalues} in the fully informed case.

\begin{proof}[Proof of Proposition~\ref{prop:generaladversarialgap}]
Take a finite game of payoff uncertainty with an information structure under which no measurable mixed-strategy BNE exists, as in Section~3 of \citet{Hellman}. Denote the finite action sets by $A_i^0$, $i=1,\ldots,m$, the finite payoff-relevant state by $\omega$, the payoffs by $u_i^0(a^0,\omega)$, and the joint law of the fundamental and the players' information by $P^0_{\omega,m^0}$. In our model take the same marginal distribution of $\omega$, and let the initial types of all players be independent uniform random variables on $[0,1]$, independent of $\omega$. Let $\pi^*$ draw $m^0$ according to its conditional distribution under $P^0_{\omega,m^0}$, ignoring $x$. The auxiliary game still has no BNE under $\pi^*$ after the addition of the initial types: averaging any hypothetical equilibrium strategies over the independent $x_i$ would give a measurable mixed-strategy equilibrium in the original auxiliary game. To see optimality of the averaged strategies, one may test every deviation that depends only on $m_i^0$; independence ensures the same expected payoffs before and after averaging.

Add an extra player, indexed by $m+1$, and an extra action $E$ to each original player's action set. Fix $\bar a_i\in A_i^0$, and let $\phi_i$ be the map that sends $E$ to $\bar a_i$ and leaves all original actions unchanged. The extra player chooses $z\in\{B,G\}$. The payoffs of the original players are
\[
 u_i(a,z,\omega)=
 \begin{cases}
 u_i^0(\phi_1(a_1),\ldots,\phi_m(a_m),\omega),&z=B,\\
 \1_{\{a_i=E\}},&z=G.
 \end{cases}
\]
Let the extra player's payoff be $\1_{\{z=G\}}\1_{\{\exists i\leq m:a_i=E\}}$, and let the designer's payoff be $W(a,z)=\1_{\{z=G\}}$. The constant profile in which all original players choose $E$ and the extra player chooses $G$ is a strict BNE under every information structure. In particular, $V(\pi)$ is well defined for every private policy.

Consider any policy satisfying \eqref{eq:adversarialAC}. The marginal law of the original players' information is also absolutely continuous with respect to the product of their information marginals. When the extra player chooses $B$ for sure, the Bayesian game among the original players restricted to $A_i^0$ therefore admits a BNE by the existence argument above. Extend this profile by letting the extra player choose $B$ for sure. None of the original players gains by choosing $E$, since it duplicates $\bar a_i$. The extra player does not gain by choosing $G$, since no original player chooses $E$. Thus this is a BNE of the enlarged game, and the designer's payoff is zero. It follows that $V(\pi)=0$ for every absolutely continuous private policy.

Next consider the policy $\widehat\pi$ that sends the original players the messages of $\pi^*$ and sends no information to the extra player. In any BNE under this policy, let $p=\Prb(\exists i\leq m:a_i=E)$ and $q=\Prb(z=G)$. The extra player's information is independent of the original players' information and of $\omega$. If $p>0$, the extra player strictly prefers $G$ at almost every type, so $q=1$ and every original player chooses $E$. If $p=0$ and $q<1$, the interim payoff differences between any two original actions are exactly $1-q$ times their interim payoff differences in the auxiliary game under $\pi^*$. Since the equilibrium uses only original actions, the original players' strategies would give a BNE of the auxiliary game under $\pi^*$, a contradiction. Finally, $p=0$ and $q=1$ is impossible because $E$ is then strictly dominant for the original players. Therefore every BNE under $\widehat\pi$ has $q=1$, so every original player strictly prefers $E$. Thus $\widehat\pi$ induces a unique strict BNE and $V(\widehat\pi)=1$. Since the designer's payoff takes values in $\{0,1\}$, the claimed strict separation follows.
\end{proof}

\section{Proofs for the Regulatory Disclosure Application}\label{app:gaussianstress}
\begin{proof}[Proof of Proposition~\ref{prop:marketneutral}]
The record distribution is a finite mixture of products of nondegenerate Gaussian laws, so its marginals are atomless and its joint law is absolutely continuous with respect to the product of its marginals. Repeat the exact ICR construction in Proposition~\ref{prop:icr} and take minima as in Theorem~\ref{thm:strongfull}, with the same countably valued intended private messages $\ell_i$ and payoff moments, but with $\zeta=(\theta,\ell_1,\ldots,\ell_n)$. Since $\zeta$ is countably valued, Theorem~\ref{thm:moment} applies. The public smallest equilibrium induces the same funding decisions as the private smallest equilibrium on the benchmark coupling. These decisions are determined by the intended private messages, so independence of $R$ from $\zeta$ implies $R\ind(\theta,a)$. Independence of $R$ from each $x_i$ gives privacy. Since the survival objective is nondecreasing in funding actions, the smallest equilibrium is the worst equilibrium. The reverse value inequality follows because public communication can be sent privately to all institutions.
\end{proof}

\paragraph{The Gaussian model.} Assume $\pi_M,\pi_H>0$ unless stated otherwise. Write $Z=(Z_1,\ldots,Z_n)$ for the normalized records (realization $z$), with product normal laws $\mu_M=N(0,1)^{\otimes n}$ and $\mu_H=N(d,1)^{\otimes n}$. Put $\alpha=c/(1-c)$.

\subsection{Incentive Constraints Conditional on Records}
Let $\mathcal J_{m-1}$ be the collection of subsets of $\{1,\ldots,n\}$ of size $m-1$. For each $J\in\mathcal J_{m-1}$, let $\lambda_J:\R^n\to[0,1]$ be measurable, with $\lambda(z)=\sum_J\lambda_J(z)\leq1$ a.e. For a vulnerable system with record profile $z$, $\lambda_J(z)$ is the probability that the rule selects the system for protection and chooses $J$ as its initial funding set. Write $\E_M$ for expectation conditional on state $M$, and define
\[
 P_i(z_i)=\E_M[\lambda(Z)\mid Z_i=z_i],\qquad
 E_i(z_i)=\E_M\!\left[\sum_{J\ni i}\lambda_J(Z)\,\middle|\,Z_i=z_i\right].
\]
\begin{proposition}[Optimal partial stabilization]\label{prop:stresslp}
For $\pi_M,\pi_H>0$ and any $c\in(0,1)$, the optimal guaranteed survival is
\begin{equation}\label{eq:stresslp}
 V^*=\pi_H+\pi_M\max_{(\lambda_J)_{J\in\mathcal J_{m-1}}}\int\lambda(z)\,d\mu_M(z),
\end{equation}
where the maximum is over the rules above satisfying the following inequality for each $i$ and for almost every $z_i$ under the standard normal law:
\begin{equation}\label{eq:stresslpcons}
 E_i(z_i)\leq c[P_i(z_i)+\rho\ell(z_i)].
\end{equation}
The maximum of the linear program exists, and symmetric rules suffice. The value in \eqref{eq:stresslp} is a supremum over guidance policies with exact equilibria; the optimal rule of the linear program need not itself be attainable. The no-leakage condition is imposed at the worst equilibrium.
\end{proposition}

\begin{proof}[Necessity in Proposition~\ref{prop:stresslp}]
Fix a communication policy and apply the lower iteration of Section~\ref{sec:strongfull}, with universal withdrawal initially and indifference resolved in favor of withdrawal. The induced actions $a_i^r=\sigma_i^r(t_i)$ increase to $\underline{\sigma}_i(t_i)$, where $\underline{\sigma}$ is the smallest funding equilibrium and minimizes survival even among mixed equilibria. Each institution switches at most once, when its conditional probability of collapse if she maintains funding against the preceding-round actions is strictly less than $c$.

Let $N_i$ indicate an eventual switch and $K_i$ indicate a switch for which maintaining funding against the preceding-round actions would not prevent collapse. Multiply the strict conditional inequality by the indicator that institution $i$ switches in that round (an event determined by its information), and by $\1_{\{Z_i\in A\}}$. Sum over the rounds, in which the switch events are disjoint, obtaining for every measurable set $A$
\begin{equation}\label{eq:stresscount}
 \E[K_i\1_{\{Z_i\in A\}}]\leq c\E[N_i\1_{\{Z_i\in A\}}],
\end{equation}
strictly if $\Prb(N_i=1,Z_i\in A)>0$. (The events of switching at distinct rounds are disjoint.)

In a protected vulnerable system select the first $m-1$ funding institutions (break ties by index). Each has $K_i=1$, since fewer than $m-1$ other institutions funded in preceding rounds. Let $D_i$ indicate a switch at $B$ or in an unprotected system at $M$. Such switches also have $K_i=1$: in an unprotected system at most $m-1$ institutions ever fund, including the switching institution, so at most $m-2$ others funded in preceding rounds. Write $Q=\{\theta=\theta_M,\sum_i N_i\geq m\}$ for the event that a vulnerable system survives and $C_i$ for selection of $i$ on $Q$. Then
\[
 K_i\geq\1_{C_i}+D_i,\qquad N_i\leq\1_Q+\1_{\{\theta=\theta_H\}}+D_i.
\]
Taking expectations in \eqref{eq:stresscount} yields
\[
 \Prb(C_i,Z_i\in A)\leq c\big[\Prb(Q,Z_i\in A)+\Prb(\theta=\theta_H,Z_i\in A)\big]
 -(1-c)\E[D_i\1_{\{Z_i\in A\}}].
\]
Define $\lambda_J(z)$ as the conditional probability at $M$ that the system is protected and its selected set is $J$, given $Z=z$. Dropping the last nonpositive term and using the densities at $M$ and $H$ gives \eqref{eq:stresslpcons}, because $A$ was arbitrary. The resulting ex ante probability of survival is $\pi_H+\pi_M\int\lambda\,d\mu_M$.

Evaluating \eqref{eq:stresslpcons} at $z_i=Z_i$, taking $\E_M$, and summing over $i$ yields
\[
 (m-1-cn)\int\lambda\,d\mu_M\leq cn\rho.
\]
Since $\int\lambda\,d\mu_M\leq1$, it follows that, when $c<(m-1)/n$, 
\begin{equation}\label{eq:stressagg}
 V^*\leq\pi_H+\min\left\{\pi_M,\frac{cn}{m-1-cn}\pi_H\right\}.
\end{equation}
The set of feasible rules is weak-star compact in the finite product of the unit balls of $L^\infty(\mu_M)$: the nonnegativity and sum constraints, and \eqref{eq:stresslpcons} tested against all bounded nonnegative measurable functions of $Z_i$, are weak-star closed. The objective is weak-star continuous, proving existence of a maximizer. Permuting institutions preserves the constraints and objective, so averaging over permutations yields a symmetric maximizing rule.
\end{proof}

\subsection{Construction with Finitely Many Private Messages}
\begin{lemma}[Implementation with strict slack in the incentive bounds]\label{lem:stresscascade}
Suppose a rule $(\lambda_J)_{J\in\mathcal J_{m-1}}$ satisfies, for some $\eta>0$ and some finite $C$,
\begin{equation}\label{eq:stressslack}
 \left[\frac{E_i(z_i)}{c}-P_i(z_i)\right]_+\leq(1-\eta)\rho\ell(z_i),\qquad
 E_i(z_i)\leq C\ell(z_i)
\end{equation}
for each $i$ and almost every $z_i$ under the standard normal law. There is a finite private communication policy with guaranteed survival $\pi_H+\pi_M\int\lambda\,d\mu_M$. In its smallest funding equilibrium, every institution maintains funding at $H$ and at realizations of $M$ selected for protection, and withdraws at $B$ and at the other realizations of $M$. If $\lambda=1$ a.e., these actions occur in every equilibrium. A privacy-preserving public communication policy without information leakage attains the same guaranteed survival and, when $\lambda=1$, the same all-equilibrium conclusion.
\end{lemma}
\begin{proof}
At $B$ send message $D$ to all institutions. At $M$, use this rule to select realizations for protection and choose the initial funding set $J$ in each selected realization. Send message $U$ to all institutions in realizations not selected. In each selected realization, draw a group index $t$ uniformly from $\{1,\ldots,T\}$, independently of the records and $J$. Send message $t$ to the members of $J$ and message $t+1$ to the remaining institutions. At $H$, assign each institution one of messages $1,\ldots,T$ with conditional probabilities $q_{it}(z_i)$ specified below. These marginal assignments can be made independently at $H$ given the record profile; their joint dependence does not matter, because $H$ is safe regardless of actions.

Fix an institution $i$ with normalized record $z=z_i$. To simplify the notation, write $E$, $P$ and $q_t$ for $E_i$, $P_i$ and $q_{it}$, respectively. Relative to $\pi_M\phi(z)$, the density of potentially unsafe recipients of message $t\leq T$ at $M$ is $E(z)/T$: these recipients belong to the initial funding set $J$ in group $t$. For $t\geq2$, recipients outside $J$ in group $t-1$ receive the same message, with density $(P(z)-E(z))/T$. Their systems survive if they maintain funding once the initial $m-1$ funding institutions in group $t-1$ have switched. At $H$ the corresponding density is $\rho\ell(z)q_t(z)$. To make funding strictly optimal for a recipient of message $t$ at record $z$, it suffices that the conditional probability weight on realizations in which funding would not prevent collapse is less than $\alpha$ times the weight on realizations in which funding ensures survival. Define
\[
 \Delta(z)=[E(z)/\alpha-(P(z)-E(z))]_+=[E(z)/c-P(z)]_+.
\]
To make the former probability weight at most $\alpha$ times the latter, impose the following lower bounds on the assignment probabilities at $H$:
\[
 q_1^0(z)=\frac{E(z)}{\alpha T\rho\ell(z)},\qquad
 q_t^0(z)=\frac{\Delta(z)}{T\rho\ell(z)}\quad (2\leq t\leq T).
\]
Their sum is at most $1-\eta+C/(\alpha T\rho)$ by \eqref{eq:stressslack}. Choose a finite $T$ making the latter quantity strictly below one. Allocate the remaining positive probability equally across messages $t=1,\ldots,T$, setting
\[
 q_t(z)=q_t^0(z)+\frac{1-\sum_{s=1}^Tq_s^0(z)}{T}.
\]
This defines measurable probabilities and makes all the required comparisons strict at every relevant record, up to null sets. In particular, conditional on the record and state $H$, each message $t\leq T$ is assigned with positive probability.

Start from universal withdrawal. Message $1$ strictly induces funding even against universal withdrawal. Every realization assigned to group 1 now has at least $m-1$ funding institutions, so the remaining institutions in that group can ensure survival by funding. Inductively, once the members of $J$ fund in each realization assigned to groups $1,\ldots,t-1$, recipients of message $t$ face a collapse probability less than $c$ if they fund, so the initial institutions in group $t$ and the remaining institutions in group $t-1$ also fund. Finally message $T+1$ occurs only among institutions outside $J$ in group $T$; they also strictly prefer funding. Message $D$ reveals fundamental insolvency and strictly induces withdrawal. Message $U$ reveals that the state is $M$ and that all others received $U$; starting from universal withdrawal, all such recipients continue withdrawing since $c<1$. This proves the stated smallest-equilibrium outcome. If the rule selects almost every vulnerable realization for protection, the strict comparisons along this iteration force funding in every equilibrium at $M,H$ and withdrawal at $B$.

For public implementation use Theorem~\ref{thm:moment}, with a finite-valued auxiliary variable $\zeta$ consisting of the fundamental and the profile of private messages, and include $\1_{\{\zeta=z\}}$ as a moment for each possible realization $z$. The theorem preserves the conditional probabilities of the realizations of $\zeta$ given each institution's record and private message, and allows each institution to decode its own private message. The same best-response comparisons, including the behavior of $U$ and $D$ recipients at every round, then hold. The public announcement is independent of the fundamental and of the auxiliary variable, and independent of every individual record. The funding profile in the smallest equilibrium is a function of the auxiliary variable, so the announcement satisfies the no-leakage condition at that equilibrium. In the full-stabilization case the outcome is common to all equilibria. This proves the public conclusion.
\end{proof}

\begin{proof}[Sufficiency in Proposition~\ref{prop:stresslp}]
Take any feasible rule and any scalar $s\in(0,1)$. For $K>0$ set
\[
 \widetilde\lambda_J(z)=s\lambda_J(z)\1_{\{z\in[-K,K]^n\}}.
\]
For $|z_i|\leq K$, its conditional probabilities satisfy $\widetilde E_i\leq s E_i$ and $\widetilde P_i\geq s P_i-2s(n-1)\Phi(-K)$, using independence at $M$. Consequently
\[
 \frac{\widetilde E_i(z_i)}{c}-\widetilde P_i(z_i)
 \leq s\rho\ell(z_i)+2s(n-1)\Phi(-K).
\]
For $|z_i|>K$, both conditional probabilities are zero. Since $\ell(z_i)$ is increasing and $\Phi(-K)/\ell(-K)\to0$, choose $K$ large so that the right side for $|z_i|\leq K$ is at most $(1+s)\rho\ell(z_i)/2$. Also $\widetilde E_i(z_i)/\ell(z_i)\leq1/\ell(-K)$ everywhere. Thus \eqref{eq:stressslack} holds with $\eta=(1-s)/2$. Lemma~\ref{lem:stresscascade} attains the protected mass of the modified rule. Letting $s\uparrow1$ and $K\to\infty$ (choosing $K$ sufficiently large for each $s$) yields the original rule's value by bounded convergence. This proves equality of the suprema in \eqref{eq:stresslp}, with exact equilibrium, exact privacy and no information leakage at the worst equilibrium for every approximating communication policy.
\end{proof}

\subsection{Selecting the Initial Funding Institutions}
We next give a characterization of the existence of a full-protection rule satisfying a prescribed upper bound on conditional selection probabilities.
\begin{lemma}[Selection with conditional capacity constraints]\label{lem:stressselection}
Let $Z_1,\ldots,Z_n$ be iid with a common law $\mu$, and let $q\geq0$ belong to $L^2(\mu)$. There exists a symmetric randomized rule selecting exactly $m-1$ individuals, with conditional selection probability $p(z)\leq q(z)$ a.e., if and only if for every measurable set $A$,
\begin{equation}\label{eq:stresscuts}
 G_{n,m-1}(\mu(A))\leq n\int_A q(z)\,d\mu(z).
\end{equation}
\end{lemma}
\begin{proof}
For necessity, if $N$ individuals have records in $A$, at least $(N-(n-m+1))_+$ of them are selected. Taking expectations gives the inequality.

For sufficiency, let $\mathcal P$ be the set of conditional selection probabilities of symmetric randomized rules. The rules are given by finitely many nonnegative measurable functions on the product space summing to one. They form a convex weak-star compact set in a finite product of $L^\infty(\mu^{\otimes n})$ unit balls, and symmetry is a weak-star closed restriction. The map to the common conditional probability $p$ is continuous from this weak-star topology to the weak topology of $L^2(\mu)$ (test functions in $L^2(\mu)$ also belong to $L^1(\mu)$). Thus $\mathcal P$ is weakly compact and convex. The set $\mathcal P+L^2_+(\mu)$ is weakly closed and convex, since the first summand is weakly compact and the second weakly closed.

If $q$ is not in this set, separation gives $v\in L^2(\mu)$, necessarily nonnegative a.e. because of the positive cone, such that $\inf_{p\in\mathcal P}\int vp\,d\mu>\int vq\,d\mu$. But the minimum on the left is attained by selecting the $m-1$ individuals with the smallest values of $v(Z_j)$, randomizing uniformly among ties. By symmetry, and by expressing each nonnegative value as the integral of indicators that it exceeds a threshold, it equals
\[
 \frac1n\E\left[\sum_{j=1}^{m-1} v_{(j)}(Z)\right]
 =\frac1n\int_0^\infty G_{n,m-1}(\mu\{v>h\})\,dh,
\]
where $v_{(1)}\leq\cdots\leq v_{(n)}$ are the ordered values. Indeed the number of selected individuals above a threshold $h$ is exactly the positive part of the number above $h$ minus $n-m+1$. Applying \eqref{eq:stresscuts} to each set $\{z:v(z)>h\}$ and interchanging the nonnegative integrals by Tonelli's theorem gives an upper bound of $\int vq\,d\mu$, a contradiction. Hence $q\in\mathcal P+L^2_+(\mu)$, yielding the desired selection rule.
\end{proof}

For Gaussian records take $\mu=N(0,1)$ and $q(z)=c[1+\rho\ell(z)]$, which is in $L^2(\mu)$. For a given $\mu(A)=t$, the integral of this increasing $q$ over $A$ is minimized by $A=(-\infty,\Phi^{-1}(t)]$ (because replacing any records above the cutoff by an equal probability of records below it weakly reduces the integral). Therefore \eqref{eq:stresscuts} is equivalent to
\begin{equation}\label{eq:stresstail}
 G_{n,m-1}(t)\leq cn[t+\rho\Phi(\Phi^{-1}(t)-d)]\qquad(0<t<1).
\end{equation}
When $c<(m-1)/n$, this is precisely $\rho\geq\rho^*(d,c,n,m)$.

\subsection{Fundamental-Only Private Guidance and the Four-Way Comparison}\label{app:fourway}

\begin{lemma}[A cascade with fundamental-only private messages]\label{lem:fundamentalcascade}
If $c\geq (m-1)/n$ and $\pi_M,\pi_H>0$, a finite fundamental-only private communication policy induces funding at $M,H$ and withdrawal at $B$ in every equilibrium. For fixed $n,m,d$ and $\pi_B<1$, the ratio of the protected vulnerable mass to $\pi_H$ attainable by fundamental-only private communication policies can be made arbitrarily large by taking $c$ sufficiently close to $(m-1)/n$ from below and then $\pi_H$ sufficiently small.
\end{lemma}
\begin{proof}
Let $r_c=c(n-m+1)/((1-c)(m-1))$. At $B$ send all institutions an insolvency message and at $H$ send all message 1. At $M$, assign realizations to groups with probability masses $w_1,\ldots,w_T>0$ under the prior law, with $\sum_t w_t\leq\pi_M$. In group $t$ choose $m-1$ initial funding institutions uniformly at random, give them message $t$, and give the remaining institutions message $t+1$. In the residual vulnerable mass, if any, send all institutions a distinct message revealing that they are in this residual group. All assignments depend only on the state and randomization.

Against universal withdrawal, message 1 strictly induces funding when $\ell(z)>(1-c)(m-1)w_1/(cn\pi_H)$. Let $p$ be the probability of this event under $M$. By choosing $w_1/\pi_H$ sufficiently small, we can make $p$ arbitrarily close to one. For a recipient of message 2, the state is $M$; the probability of belonging to group 1 conditional on her information equals $(n-m+1)w_1/((n-m+1)w_1+(m-1)w_2)$ (take $w_2=0$ if $T=1$). By conditional independence of records, the probability that all $m-1$ initial institutions of group 1 already fund is $p^{m-1}$. In that event a remaining institution can ensure survival by funding. Hence every recipient of message 2 strictly prefers funding if
\begin{equation}\label{eq:fundseed}
 \frac{(n-m+1)w_1p^{m-1}}{(n-m+1)w_1+(m-1)w_2}>1-c.
\end{equation}
If $c\geq (m-1)/n$, this holds when $w_2\leq w_1/2$ and $p$ is sufficiently close to one. The same choices, with a fixed sufficiently small $w_1/\pi_H$, work uniformly for $c$ in a sufficiently small neighborhood of $(m-1)/n$.

After message 2 recipients fund, every recipient of message $t\geq3$ is strictly persuaded once message $t-1$ recipients fund, provided $w_t/w_{t-1}<r_c$. This follows because the probability of belonging to the preceding group in which her funding ensures survival is $(n-m+1)w_{t-1}/((n-m+1)w_{t-1}+(m-1)w_t)$. Recipients of message $T+1$ occur only in the last protected group (when $T=1$ use \eqref{eq:fundseed}). Return now to the recipients of message 1 in the first group. All $n-m+1$ recipients of message 2 in the first group fund, and the other $m-2$ initial institutions fund with probability at least $p^{m-2}>1-c$, by \eqref{eq:fundseed}. If all these others fund, maintaining funding ensures survival because $m\leq n$. In state $H$ collapse is impossible. Thus every message 1 recipient now strictly prefers funding regardless of her record. Starting from universal withdrawal, the lower iteration therefore funds every protected system and $H$, whereas the insolvency and residual messages do not fund in the smallest equilibrium. When there is no residual group the resulting outcome is common to all equilibria.

For $c\geq (m-1)/n$, take $w_1<\pi_M$, choose $w_2\leq w_1/2$ (or the entire residual mass if it is smaller), and thereafter take successive group masses at a ratio $r<1$ sufficiently close to one. Since $r_c\geq1$, the strict propagation condition holds; choosing $r$ close enough to one makes the sum of the geometric series exceed the residual mass. Truncate the last group to obtain $\sum_t w_t=\pi_M$ with finitely many groups. This works also at equality $c=(m-1)/n$.

For $c<(m-1)/n$ sufficiently close to $(m-1)/n$, choose $w_1=s\pi_H$, $w_2=w_1/2$, with fixed $s>0$ small enough for \eqref{eq:fundseed} uniformly in these $c$. For $t\geq3$ use ratio $r_c^2<r_c$. Choose a finite number of groups so that the total from the second group onwards is at least $w_2/[2(1-r_c^2)]$. At fixed $c<(m-1)/n$, these masses fit within $\pi_M$ for all sufficiently small $\pi_H$. Their sum divided by $\pi_H$ tends to infinity as $c\uparrow (m-1)/n$. This proves the lemma.
\end{proof}

\begin{proof}[Proof of Proposition~\ref{prop:stressrare}]
\emph{Record-dependent benchmarks.} Equality of the record-dependent public and private values follows from Proposition~\ref{prop:marketneutral}. The full-stabilization conclusion for $c\geq (m-1)/n$ follows from Lemma~\ref{lem:fundamentalcascade}. By Theorem~\ref{thm:strongfull}, a single privacy-preserving public policy reproduces both extremal outcomes and hence the unique equilibrium. Including $\theta$ in the auxiliary variable as in Proposition~\ref{prop:marketneutral} ensures independence of the report from $(\theta,a)$ at that equilibrium. For $c<(m-1)/n$, put $A_0=cn/(m-1-cn)$. The existing aggregate bound \eqref{eq:stressagg} implies $V^*\leq(1+A_0)\pi_H$. For a lower bound fix a compact cube $C_K=[-K,K]^n$. The ratio of joint record densities at $H$ and $M$ is $L(z)=\prod_i\ell(z_i)$, bounded on $C_K$. For sufficiently small $\rho$ the rule
\[
 \lambda(z)=A_0\rho L(z)\1_{C_K}(z),\qquad
 \lambda_J(z)=\lambda(z)/\binom{n}{m-1}\quad(J\in\mathcal J_{m-1})
\]
is feasible in Proposition~\ref{prop:stresslp}: $\lambda\leq1$, $E_i=((m-1)/n)P_i$, and $P_i(z_i)\leq A_0\rho\ell(z_i)$ by independence. Its protected mass is $A_0\pi_H\mu_H(C_K)$. First let $\pi_H\downarrow0$ for fixed $K$, then $K\to\infty$, to obtain $V^*=(1+A_0)\pi_H+o(\pi_H)$.

\emph{Fundamental-only public communication.} We establish a bound $V_{\mathrm{pub}}^\theta\leq(1+C)\pi_H$, uniform in disclosure policies. The constant $C$ can be chosen uniformly for $c\leq (m-1)/n$ with $n,m,d$ fixed (and for any other fixed $c<1$). Let $\bar c<1$ be an upper bound on the costs under consideration. Choose $h_0$ such that
\[
 \tau_0:=\Prb\{\operatorname{Bin}(n-1,\Phi(h_0))\geq k\}>\bar c,
 \qquad a_0=\frac{\tau_0-\bar c}{2\bar c}>0.
\]
Fix a public realization, and let $\rho_s$ be the odds of $H$ relative to $M$ conditional on that signal. Consider a realization with positive conditional mass of $M$ and $0<\rho_s\leq a_0/\ell(h_0)$. Choose $h\geq h_0$ so that $\rho_s\ell(h)=a_0$. Against the withdrawal profile $b_i=\1_{\{z_i\leq h\}}$, conditional on viability a type $z_i\leq h$ faces a probability of collapse if she maintains funding of at least $\tau_0/(1+a_0)>\bar c$. Allowing insolvency only increases this probability. Thus these types withdraw in the largest withdrawal equilibrium. Survival at $M$ then requires at least one record above $h$, with probability at most $n(1-\Phi(h))$. The constant $K_d=\sup_z(1-\Phi(z))\ell(z)$ is finite by the Gaussian tail bound. The survival probability conditional on $M$ is consequently at most $nK_d\rho_s/a_0$. For $\rho_s>a_0/\ell(h_0)$ the trivial bound one is at most $\rho_s\ell(h_0)/a_0$. For $\rho_s=0$, universal withdrawal is an equilibrium because $H$ is ruled out. Set $C=\max\{nK_d,\ell(h_0)\}/a_0$. At every public realization with positive mass of $M$ the survival probability at $M$ is at most $C\rho_s$. Average this bound across public signals in state $M$ and multiply by $\pi_M$; Bayes plausibility gives $V_{\mathrm{pub}}^\theta\leq(1+C)\pi_H$. This also proves the required limit in part (i).

\emph{The strict gap below the threshold.} Fix $c<(m-1)/n$ and any fundamental-only private communication policy. Let $N_i,K_i$ be as in the necessity proof of Proposition~\ref{prop:stresslp}, let $N=\sum_iN_i$, and let $Q=\{\theta=\theta_M,N\geq m\}$ be the event of protection at the smallest equilibrium. Write $w=\Prb(Q)$ and
\[
 \Gamma=cn\pi_H-(m-1-cn)w\geq0,\qquad b=\min\{c,1-c\}>0.
\]
Summing \eqref{eq:stresscount} and using $\sum_iK_i\geq (m-1)\1_Q+N\1_{\{\theta\in\{\theta_B,\theta_M\}\}\setminus Q}$ gives
\[
 \Gamma\geq c\E[(n-N)\1_Q]+(1-c)\E[N\1_{\{\theta=\theta_M\}\setminus Q}].
\]
In particular, $\pi_M\Prb_M(0<N<n)\leq\Gamma/b$. Here $\Prb_M$ and $\Prb_H$ denote probability conditional on states $M$ and $H$, respectively.

Conditional on the entire message profile at $M$, funding decisions at the smallest equilibrium are independent Bernoulli variables with parameters $p_i(m_i)=\Prb_M(N_i=1\mid m_i)$, because the message kernel is independent of all records conditional on the state. Let $G$ be the event that all these parameters are at least $1/2$. For each profile in $G$ the probability of $N=0$ is no greater than that of $0<N<n$ (compare with the event that just one fixed institution funds). For each profile outside $G$, the probability of $N=n$ is no greater than that of $0<N<n$ (compare with the event that all but a player with $p_i<1/2$ fund). As $2\leq m\leq n$,
\[
 \pi_M\Prb_M(Q\mathbin\triangle G)\leq 2\pi_M\Prb_M(0<N<n)\leq2\Gamma/b.
\]
In this expression $Q$ is identified with $\{N\geq m\}$ conditional on $M$. For any measurable record set $A\subset\R$, define $a_M=\Prb_M(Z_i\in A)$ and $a_H=\Prb_H(Z_i\in A)$. Independence of $G$ and $Z_i$ at $M$ gives
\begin{align*}
 \Prb(Q,Z_i\in A)-wa_M
 &=\pi_M\E_M[(\1_Q-\1_G)(\1_{\{Z_i\in A\}}-a_M)]\\
 &\leq 2\Gamma/b.
\end{align*}

Let $C_i$ be the event that institution $i$ belongs to the first $m-1$ funding institutions in a protected realization. The inequalities conditional on record events in the necessity proof of Proposition~\ref{prop:stresslp} imply that the nonnegative measures
\[
 \gamma_i(A)=c[\Prb(Q,Z_i\in A)+\pi_H a_H]-\Prb(C_i,Z_i\in A)
\]
have total mass $\sum_i\gamma_i(\R)=\Gamma$. Since $C_i\subset Q$, it follows that
\begin{align*}
 \Gamma&\geq cn\pi_H a_H-(1-c)\sum_i\Prb(Q,Z_i\in A)\\
 &\geq n\pi_H[c a_H-(1-c)A_0a_M]-2n(1-c)\Gamma/b,
\end{align*}
where we used $w\leq A_0\pi_H$. Choose $A=[h,\infty)$ with $h$ sufficiently large that $c a_H>(1-c)A_0a_M$. Such an $h$ exists because $\ell(h)\to\infty$ and $a_H\geq\ell(h)a_M$. Therefore $\Gamma\geq\delta\pi_H$ for a strictly positive constant $\delta$ depending only on $c,n,m,d$. Rearranging yields $w\leq[A_0-\delta/(m-1-cn)]\pi_H$. This is uniform over private communication policies, with any message alphabet. Together with the asymptotic sharpness of the record-dependent bound, it implies $V_{\mathrm{priv}}^\theta<V^*$ for sufficiently small positive $\pi_H$, with a gap bounded below by a positive constant times $\pi_H$.

Finally, take $\bar c=(m-1)/n$ in the fundamental-only public bound; $C$ is then fixed as $c\uparrow (m-1)/n$. By Lemma~\ref{lem:fundamentalcascade}, for $c$ sufficiently close to $(m-1)/n$ from below the protected vulnerable mass under some fundamental-only private policy exceeds $C\pi_H$ for sufficiently small $\pi_H$. Thus $V_{\mathrm{pub}}^\theta<V_{\mathrm{priv}}^\theta$. The record-dependent strict inequality established above holds for every such fixed $c$. This proves part (ii) and completes the proof.
\end{proof}

\subsection{Sharp Stabilization Thresholds}
\begin{proof}[Proof of Proposition~\ref{prop:stress}]
\emph{Record-dependent communication (part (i)).} For $c\geq(m-1)/n$, $\rho^*=0$, and the full-stabilization conclusion follows from Proposition~\ref{prop:stressrare}(i) and its proof, including the independence properties of the public report. Since $\rho>0$ by assumption, it remains to establish part (i) for $c<(m-1)/n$.

If $\rho>\rho^*$, choose $\rho^*<\rho^{\prime}<\rho$ and use Lemma~\ref{lem:stressselection} to obtain a full-protection rule with $p(z)\leq c[1+\rho^{\prime}\ell(z)]$. We must ensure the bounded-ratio condition in \eqref{eq:stressslack} without sacrificing any protected realizations.

Choose $\rho^{\prime\prime}\in(\rho^{\prime},\rho)$. Modify the selection rule on profiles for which $\min_j Z_j<-K$ by choosing the $m-1$ largest records (ties are null). Write $p_K$ for its new conditional probability. If $z\geq-K$, the change in probability is at most $(n-1)\Phi(-K)$, because a change requires at least one other record below $-K$. For $z<-K$, selection requires at least $n-m+1\geq1$ other records below $z$, so
\[
 p_K(z)\leq\binom{n-1}{n-m+1}\Phi(z)^{n-m+1}.
\]
The latter bound tends to zero faster than $\ell(z)$ as $z\to-\infty$. Choose $K$ so large that this bound is at most $c$ for $z<-K$, and $(n-1)\Phi(-K)\leq c(\rho^{\prime\prime}-\rho^{\prime})\ell(-K)$. Then $p_K(z)\leq c[1+\rho^{\prime\prime}\ell(z)]$ everywhere up to null sets. Moreover $p_K/\ell$ is bounded on the lower tail by the Gaussian bound and elsewhere by $1/\ell(-K)$. With $P_i=1$, $E_i=p_K$, the modified rule satisfies \eqref{eq:stressslack} for $\eta=1-\rho^{\prime\prime}/\rho>0$. Lemma~\ref{lem:stresscascade} gives the full-protection conclusion in every equilibrium, including the no-leakage condition.

\emph{Necessity and the boundary.} For $c<(m-1)/n$, a feasible rule with $\lambda=1$ must satisfy \eqref{eq:stresstail}: symmetrize the selection probabilities if necessary and apply Lemma~\ref{lem:stressselection}. If $\rho<\rho^*$, the compactness and attainment of the linear-program maximum imply that $\max\int\lambda\,d\mu_M<1$, so even a sequence of policies cannot approach full protection. More explicitly, for any feasible rule and any $0<t<1$, set $A=(-\infty,\Phi^{-1}(t)]$ and let $N$ count the institutions whose records lie in $A$. In each protected realization, at least $(N-(n-m+1))_+$ members of the initial funding set $J$ have records in $A$. On unprotected realizations at most $m-1$ can be lost from this lower bound. Consequently, if $w=\pi_M\int\lambda\,d\mu_M$,
\[
 \pi_M-w\geq\frac{\pi_M}{m-1}\sup_{0<t<1}
 [G_{n,m-1}(t)-cn(t+\rho\Phi(\Phi^{-1}(t)-d))]_+.
\]
At equality $\rho=\rho^*$, a rule with $\lambda=1$ a.e. is feasible in the linear program by Lemma~\ref{lem:stressselection}, so Proposition~\ref{prop:stresslp} implies $V^*=1-\pi_B$. We show that this supremum is not attained. As established next, for $d>0$ the supremum in \eqref{eq:stress-critical} is attained at an interior $t_*$ with positive numerator. Thus \eqref{eq:stresstail} binds at $t_*$. If a communication policy attained full stabilization, then on the lower-tail set $A=(-\infty,\Phi^{-1}(t_*)]$, at least $G_{n,m-1}(t_*)>0$ initial funding switches are expected at $M$. Hence for at least one institution the inequality \eqref{eq:stresscount} on $A$ is strict. Summing across institutions in the necessity proof of Proposition~\ref{prop:stresslp} now gives a strict version of \eqref{eq:stresstail} at $t_*$, a contradiction. This uses the worst equilibrium's tie-breaking in favor of withdrawal, not a restriction on permissible equilibrium tie-breaking elsewhere.

\emph{Properties of the record-dependent threshold (part (iii)).} Set $g(t)=G_{n,m-1}(t)/(cn)-t$. As $t\downarrow0$, $G_{n,m-1}(t)=O(t^{n-m+2})$ and $n-m+2=k+1\geq2$, so $g(t)<0$ for sufficiently small positive $t$. At one, $g(1)=(m-1-cn)/(cn)>0$. The polynomial $G_{n,m-1}$ is Lipschitz and $G_{n,m-1}(t)\leq (m-1)t$ by comparison with selecting a uniformly random subset. Hence $g(t)\leq t g(1)$. For $d=0$, the supremum in \eqref{eq:stress-critical} is therefore exactly $g(1)$, using $t\uparrow1$. For $d>0$, write $t=\Phi(h)\uparrow1$. Lipschitz continuity implies $g(t)\geq g(1)-C_0(1-t)$ for a finite constant $C_0$. Since
\[
 \frac{1-\Phi(h-d)}{1-\Phi(h)}\longrightarrow\infty\qquad(h\to\infty),
\]
for sufficiently large finite $h$ we have $g(t)>g(1)\Phi(h-d)$. The ratio in \eqref{eq:stress-critical} therefore exceeds $g(1)$ at some interior point. It has limit $g(1)$ at one, vanishes near zero, and is continuous in between. Its supremum is finite and is attained at an interior point with positive numerator. Evaluating at an interior maximizer for $d_1>0$ shows strict increase for $d_2>d_1$, since the denominator decreases strictly. The limit as $d\downarrow0$ follows from uniform convergence of the denominator to $t$ on a compact interval $[t_0,1]$ containing all positive numerators, where $t_0>0$ and the denominator is extended continuously at one. The limit as $d\to\infty$ follows by fixing any interior $t$ with $g(t)>0$. These arguments give the stated comparative statics.

Finally, the aggregate bound \eqref{eq:stressagg} rules out full stabilization for sufficiently small positive $\pi_H$ when $c<(m-1)/n$. If $\pi_H=0$, the all-withdrawal profile is a strict BNE under every information structure since funding cannot prevent collapse at either remaining regime against universal withdrawal. If $\pi_M=0$, survival is independent of actions; revelation of $B$ versus $H$ to the institutions can be publicly encoded as above to induce withdrawal at $B$ and funding at $H$ without information leakage.

\emph{Fundamental-only public communication (part (ii)).} The continuous function $f(z)=[C(z)/c-1]_+/\ell(z)$ vanishes for sufficiently negative $z$, is positive somewhere since $C(z)\to1$ as $z\to\infty$, and tends to zero as $z\to\infty$. Hence its positive maximum is attained at a finite $z_*$. Consider a fundamental-only public report with posterior odds $r$ of $H$ relative to $M$, conditional on a realization with positive probability of $M$. For $r\leq\rho_{\mathrm{pub}}^*$, consider the strategy profile that withdraws if $z_i\leq z_*$ and funds otherwise. In the absence of $B$, any type $z_i\leq z_*$ faces a collapse probability when funding against this profile of at least $C(z_*)/(1+r\ell(z_*))\geq c$. Allowing positive posterior mass of $B$ can only raise this collapse probability. Thus the profile dominates its smallest best response, and the smallest equilibrium lies below it. At $M$ the system collapses whenever all records are below $z_*$, an event of probability $\Phi(z_*)^n>0$, independent of the report conditional on $M$. This argument includes $r=0$.

If $r>\rho_{\mathrm{pub}}^*$ and $B$ is excluded, start the lower iteration with universal withdrawal. Conditional independence and the increasing likelihood ratio imply that each round uses a common withdrawal cutoff. After the first round the cutoff is finite (or is $-\infty$). At any finite cutoff $z$, $C(z)/(1+r\ell(z))<c$, so the next cutoff is strictly smaller. If the cutoffs converge to a finite limit, continuity implies the opposite weak inequality at that limit. Thus they converge to $-\infty$, and universal funding is the smallest equilibrium. The regulator can reveal $B$ separately and pool $M,H$ when $\rho>\rho_{\mathrm{pub}}^*$, giving the claimed sufficiency.

For arbitrary fundamental-only disclosure, $\E_M[r]\leq\rho$ by Bayes plausibility (the inequality allows reports exclusive to $H$). Full stabilization requires $r>\rho_{\mathrm{pub}}^*$ almost surely at $M$, so $\rho>\rho_{\mathrm{pub}}^*$ is necessary. For $\rho<\rho_{\mathrm{pub}}^*$, Markov's inequality gives $\Prb_M(r\leq\rho_{\mathrm{pub}}^*)\geq1-\rho/\rho_{\mathrm{pub}}^*$; hence the loss of viable mass is uniformly bounded below by $\pi_M\Phi(z_*)^n(1-\rho/\rho_{\mathrm{pub}}^*)>0$. At equality of prior odds, pool all $H$ with a fraction $\rho/r^{\prime}$ of $M$, for $r^{\prime}>\rho_{\mathrm{pub}}^*$, revealing $B$ and the remaining $M$ separately. This stabilizes a fraction $\rho/r^{\prime}$ of $M$, which tends to one as $r^{\prime}\downarrow\rho_{\mathrm{pub}}^*$.

\emph{Comparison of the thresholds (part (iii)).} If $c\geq(m-1)/n$, $\rho^*=0<\rho_{\mathrm{pub}}^*$. Otherwise the derivative identity $G^{\prime}_{n,m-1}(t)=n\Prb\{\operatorname{Bin}(n-1,t)\geq n-m+1\}$ follows by differentiating the binomial expectation. Substitute $t=\Phi(z)$ in \eqref{eq:stress-critical} and use $\ell(y)\phi(y)=\phi(y-d)$. At every finite $z$ the ratio before taking its positive part is a weighted average of $(C(y)/c-1)/\ell(y)$ over $y\leq z$, with weights $\ell(y)\phi(y)$. This average is strictly below $\rho_{\mathrm{pub}}^*$, since the integrand is strictly negative for sufficiently negative $y$. The maximum defining $\rho^*$ is attained at an interior $t$, as shown above. Consequently $\rho^*<\rho_{\mathrm{pub}}^*$.
\end{proof}

\subsection{Market Transparency}
\begin{proof}[Proof of Corollary~\ref{cor:almosttransparency}]
For part (i), draw the classification $Q_q$ conditional only on $\theta$. Given its ambiguous realization, the odds of $H$ relative to $M$ are $q\rho>0$ and the Gaussian conditional record laws are unchanged. Apply Proposition~\ref{prop:stress} in that conditional environment. Its public implementation gives a signal $s$ independent of $\theta$ conditional on $Q_q$. The regulator publishes the single report $R=(Q_q,s)$, using a constant $s$ at the revealing classifications. This report is Blackwell equivalent to $Q_q$ as an experiment about $\theta$: the classification is a projection of the report, and the additional coordinate can be generated from the classification without knowing $\theta$. Exact revelation of $\theta$ makes universal withdrawal an equilibrium at $M$, since $m\geq2$ and $c<1$.

For part (ii), fix any measurable event in the public report space with positive probability conditional on state $M$. Denote by $D$ the event that the public report belongs to this set. The argument counting funding switches that leads to \eqref{eq:stresscount} applies with $\1_D$ in place of $\1_{\{Z_i\in A\}}$, because $D$ is measurable in every institution's information. On $D$ full stabilization requires at least $m-1$ switches to funding at $M$ for which funding would not prevent collapse given the preceding-round actions. Dropping switches at $B$ and bounding the total number at $M,H$ by $n$ gives
\[
 (m-1)\Prb(M,D)<cn[\Prb(M,D)+\Prb(H,D)].
\]
Strictness follows because there are positive-probability funding switches on $D$ at $M$. As this holds for every such event, $\Prb(H\mid R)>A\Prb(M\mid R)$ almost surely where the latter probability is positive. If $R$ is Blackwell equivalent to $Q_q$, the distributions of posterior beliefs coincide (by the conditional-expectation property of garblings and strict convexity of the squared norm of the posterior vector). Thus at the ambiguous posterior, $q\rho>A$.

\end{proof}

\section{Proofs for Games with Continuous Actions}\label{app:continuousproofs}
\begin{proof}[Proof of Theorems~\ref{thm:compactmono} and \ref{thm:strongmono}]
We first establish equilibrium existence, and then approximate the benchmark equilibrium using Corollary~\ref{cor:conditionalapprox}.

\emph{Integrability and first-order conditions.} Both cases satisfy the growth bound in Theorem~\ref{thm:strongmono}, with $K=0$ in the compact case. Thus $\Psi(a,\xi)$ is square-integrable whenever $a$ is. Writing $d_i=c_i-a_i$ and integrating along the own-action segment yields
\[
 |u_i(c_i,a_{-i},\xi)-u_i(a,\xi)|
 \leq (h(\xi)+K\|a\|)\|d_i\|+\tfrac K2\|d_i\|^2.
\]
The right-hand side is integrable for square-integrable profiles and deviations. Fix $a^0\in A$. Subtracting $u_i(a_i^0,a_{-i},\xi)$ gives integrable payoffs without changing unilateral incentives. We leave the designer's objective unchanged.

For a given information structure $\mathcal I=(\mathcal I_i)_i$, let
\[
 \mathcal C=\{a\in L^2:a_i\in A_i\text{ a.s. and }a_i\text{ is }\mathcal I_i\text{-measurable for all }i\}.
\]
This is a nonempty closed convex set consisting of the random action profiles induced by square-integrable pure strategies, identified up to almost-sure equality. Equip the product $L^2$ space with the inner product $\langle a,b\rangle=\E[a\cdot b]$ and define $T(a)_i=\E[\Psi_i(a,\xi)\mid\mathcal I_i]$. Strict monotonicity implies strict own-action concavity, so the first-order conditions characterize optimality. In particular, a square-integrable pure strategy profile is a BNE if and only if its action profile solves
\begin{equation}\label{eq:mono-vi}
 \langle T(a),b-a\rangle\geq0\qquad(b\in\mathcal C).
\end{equation}
To see this, differentiate the payoff comparison along feasible segments. The growth bound and Cauchy--Schwarz justify the interchange of differentiation and expectation for square-integrable directions. Testing deviations to fixed actions on measurable events and then using a countable dense subset of $A_i$ gives the pointwise conditional inequalities, simultaneously for all $c_i\in A_i$,
\[
 T(a)_i\cdot(c_i-a_i)\geq0\qquad\text{a.s.}
\]
Conversely, concavity gives the conditional payoff comparison from these inequalities. In the unbounded case, the displayed payoff-difference bound has finite conditional expectation for each fixed action, and the same comparisons apply to arbitrary actions of finite norm chosen given a player's information, by first restricting attention to events on which their norms are bounded. Thus the first-order conditions also rule out deviations without a finite unconditional second moment, in the conditional payoff-difference sense.

\emph{Equilibrium existence and uniqueness.} For $a,b\in\mathcal C$, measurability gives
\[
 \langle T(a)-T(b),a-b\rangle
 =\E[(\Psi(a,\xi)-\Psi(b,\xi))\cdot(a-b)].
\]
Thus $T$ inherits monotonicity. It is norm continuous along feasible segments by dominated convergence, since $h+K(\|a\|+\|b\|)$ bounds the gradient along the segment from $a$ to $b$.

Let $D=\mathcal C$ in the compact case. In the unbounded case let
\[
 D=\{a\in\mathcal C:\|a-a^0\|_2\leq R\},
 \qquad R>\|\Psi(a^0,\xi)\|_2/m.
\]
In both cases $D$ is convex and weakly compact. The weakly closed sets
$\{a\in D:\langle T(b),b-a\rangle\geq0\}$, indexed by $b\in D$, have the finite intersection property. Otherwise, for some $b^1,\ldots,b^K\in D$, the compact convex image of $D$ under $a\mapsto(\langle T(b^k),b^k-a\rangle)_k$ is disjoint from the set of vectors with all coordinates nonnegative. Strict separation gives weights $\lambda_k\geq0$ summing to one such that $\sum_k\lambda_k\langle T(b^k),b^k-a\rangle<0$ for every $a\in D$. But at $a=\sum_k\lambda_k b^k$, monotonicity gives
\[
 \sum_k\lambda_k\langle T(b^k),b^k-a\rangle
 \geq\left\langle T(a),\sum_k\lambda_k(b^k-a)\right\rangle=0.
\]
Thus some $a$ belongs to all the sets. Taking $b=a+t(c-a)$ and letting $t\downarrow0$ gives \eqref{eq:mono-vi} on $D$.

In the unbounded case test at $a^0$. Strong monotonicity yields
\[
 m\|a-a^0\|_2^2\leq-\langle T(a^0),a-a^0\rangle
 \leq\|\Psi(a^0,\xi)\|_2\|a-a^0\|_2.
\]
Thus $\|a-a^0\|_2<R$, so a short step toward any $c\in\mathcal C$ stays in $D$. Testing at that step gives \eqref{eq:mono-vi} on $\mathcal C$. The bound on $\|a-a^0\|_2$ is uniform over information structures.

In either case, if $a,b$ solve \eqref{eq:mono-vi}, adding their two inequalities gives
\[
 \E[(\Psi(a,\xi)-\Psi(b,\xi))\cdot(a-b)]\leq0.
\]
Strict monotonicity implies $a=b$ almost surely. Also, strict own-action concavity implies strict concavity of interim payoffs (or of normalized interim payoffs in the unbounded case), so every mixed best response is concentrated on a single action whenever the opponents' actions have finite second moments. This follows by comparing a nondegenerate mixed action with its conditional mean, which is feasible by closedness and convexity, and using strict Jensen's inequality. Hence uniqueness extends to mixed equilibria in the stated classes.

\emph{Preserving conditional expectations of payoff gradients.} Fix a BCE outcome $\nu$ and realize it as $(\xi,a^*)$ on a probability space. Regard it as the outcome of a private BNE $\sigma^*$ with information $t_i=(x_i,a_i^*)$ and $\mathcal I_i^*=\sigma(t_i)$, in which $\sigma_i^*(t_i)=a_i^*$. Write $g_i^*=\E[\Psi_i(a^*,\xi)\mid\mathcal I_i^*]$. The benchmark first-order condition is $g_i^*\cdot(c_i-a_i^*)\geq0$ for every $c_i\in A_i$, simultaneously almost surely. Apply Corollary~\ref{cor:conditionalapprox} with $p=2$ to the coordinates of $a_i^*$ and $\Psi_i(a^*,\xi)$. All are square-integrable by the preceding integrability argument. With $\widehat t_i=(x_i,s)$ and $\mathcal J_i=\sigma(\widehat t_i)$ for the resulting finite public signal, we have
\begin{equation}\label{eq:gradient-residual}
 \E[\Psi_i(a^*,\xi)\mid\mathcal J_i]=\E[g_i^*\mid\mathcal J_i].
\end{equation}
Also, $b_i=\E[a_i^*\mid\mathcal J_i]$ belongs to $A_i$ almost surely by convexity and closedness and depends only on player $i$'s information under public communication, and $e=\|b-a^*\|_2$ can be made arbitrarily small.

\emph{Comparing equilibria.} Let $\widehat\sigma$ be the public BNE and $\widehat a_i=\widehat\sigma_i(\widehat t_i)$ its induced actions. By optimality of the public equilibrium, $\langle\Psi(\widehat a,\xi),\widehat a-b\rangle\leq0$. By \eqref{eq:gradient-residual}, $\langle\Psi(a^*,\xi),\widehat a-b\rangle=\langle g^*,\widehat a-b\rangle$. The first-order inequalities at each realization under the original private communication policy give $\langle g^*,\widehat a-a^*\rangle\geq0$, even though $\widehat a$ need not be measurable with respect to the original private information. Combining these gives
\begin{align}
 0&\leq\langle\Psi(\widehat a,\xi)-\Psi(a^*,\xi),\widehat a-a^*\rangle\notag\\
 &\leq\langle\Psi(\widehat a,\xi)-\Psi(a^*,\xi)+g^*,b-a^*\rangle\notag\\
 &\leq\big(\|\Psi(\widehat a,\xi)-\Psi(a^*,\xi)\|_2+\|g^*\|_2\big)e.\label{eq:gradient-comparison}
\end{align}

In the compact case the right-hand side of \eqref{eq:gradient-comparison} tends to zero as $e\to0$. For each $\epsilon>0$, the minimum of $(\Psi(a,\xi)-\Psi(b,\xi))\cdot(a-b)$ over feasible pairs at distance at least $\epsilon$ (if any) is measurable and strictly positive by compactness and strict monotonicity. Excluding states where this minimum is arbitrarily small gives $\widehat a\to a^*$ in probability, hence in $L^2$ by boundedness. In the strongly monotone case, the uniform bound above gives $\|\widehat a\|_2\leq M:=\|a^0\|+\|\Psi(a^0,\xi)\|_2/m$. Hence the growth bound and \eqref{eq:gradient-comparison} give
\[
 m\|\widehat a-a^*\|_2^2\leq \big(\|h\|_2+KM+\|\Psi(a^*,\xi)\|_2+\|g^*\|_2\big)e,
\]
so again $\|\widehat a-a^*\|_2\to0$ as $e\to0$. All the couplings preserve the benchmark state, and the finite public announcements are independent of each $x_i$.

\end{proof}

\subsection{Exact Irrelevance under Absolute Continuity}\label{app:exactac}

We extend the conditional-moment argument in Appendix~\ref{app:input} to continuously distributed private messages under \eqref{eq:adversarialAC}.

\begin{lemma}\label{lem:acdisclosure}
Under Assumption~\ref{ass:records} and \eqref{eq:adversarialAC}, let $H_i$ be an integrable finite-dimensional random vector for each player. There is a public signal $s$ generated conditionally on $t$, retaining the benchmark law, such that for every $i$
\[
 s\ind x_i,\qquad m_i=d_i(x_i,s),\qquad
 \E[H_i\mid x_i,s]=\E[H_i\mid t_i]\quad\text{a.s.}
\]
\end{lemma}

\begin{proof}[Proof of Theorem~\ref{thm:exactac} given Lemma~\ref{lem:acdisclosure}]
Append each realized equilibrium action to its player's private message. This preserves \eqref{eq:adversarialAC}, since conditional on $t$ the actions are drawn from a product of individual strategy kernels, and applying this same kernel to the product reference law yields the product of the augmented marginals. Write $t_i^{\prime}$ for the augmented information. Each realized action is a best response almost surely. With $H_i=\nabla_{a_i}u_i(a,\xi)$, this means
\[
 \E[H_i\mid t_i^{\prime}]\cdot(c_i-a_i)\leq0\qquad(c_i\in A_i).
\]
The bounded gradient justifies differentiation under the conditional expectation. Taking a countable dense set of alternatives and using continuity in $c_i$ gives the inequalities simultaneously. Apply the lemma to the augmented information. Each player recovers her action and faces the same conditional expected gradient when the others follow theirs. Concavity gives optimality against every deviation. The designer can simulate the private messages, actions and public signal and release just the signal. The state and actions retain their original joint law.
\end{proof}

\begin{proof}[Proof of Lemma~\ref{lem:acdisclosure}]
\emph{Representing the original messages using uniform random variables.}
Represent the messages as $m_i=M_i(x_i,U_i)$, where under the marginal law $U_i$ is uniform on $[0,1]$ and independent of $x_i$. To retain the given joint distribution, choose a measurable function $M_i$ such that for a uniform random variable $U_i$ independent of $x_i$, the conditional distribution of $M_i(x_i,U_i)$ given $x_i$ is the original conditional distribution of $m_i$. Given the original $t$, sample the $U_i$ independently from their conditional laws given $t_i$ under these representations. Then $m_i=M_i(x_i,U_i)$ almost surely. Applying these same kernels to both sides of \eqref{eq:adversarialAC} gives
\[
 P_T\ll\bigotimes_i (F_i\otimes du_i),\qquad T_i=(x_i,U_i),\quad T=(T_i)_i .
\]
Since $U_i$ adds no information about $H_i$ given $t_i$, the vector
\[
 R_i(T)=\E[H_i\mid T]-\E[H_i\mid t_i]
\]
satisfies $\E[R_i\mid T_i]=0$. All subsequent randomizations depend only on $T$ and independent random draws.

\paragraph{An additional binary public signal.}
Condition on any sequence of binary public announcements already made that has positive probability. The conditional law of $T$ is still absolutely continuous with respect to the product reference measure. Suppose $\E[R_j\mid T_j]=0$ for all $j$ under this conditional law. Fix a player $i$ to whom the designer wishes to convey information, and any $|v(T_i)|\leq1$ with $\E[v\mid x_i]=0$. We claim that for every $\eta>0$ there are a sign $e(x_i)$ and a measurable $|w(T)|\leq1$ such that
\begin{equation}\label{eq:acbit}
 \E[w\mid x_j]=0,\quad \E[R_jw\mid T_j]=0\quad(\text{all }j),
 \qquad \|w-e(x_i)v\|_2<\eta .
\end{equation}
Sending $D\in\{-1,1\}$ with conditional probability $\Prb(D=d\mid T)=(1+dw)/2$ for $d\in\{-1,1\}$ therefore preserves privacy and the zero conditional means of the residuals after either realization.

\paragraph{The bounded correction.}
We use \eqref{eq:scalar-correction} repeatedly below. In particular, if $g$ is an integrable finite-dimensional vector, $|f|\leq1$ and $\E[gf]=0$, the correction of $f$ on an iid sample converges uniformly over the sample to the original values almost surely. Indeed, as in the proof of Lemma~\ref{lem:localcorrection}, the empirical matrix maps the null space of the corresponding population matrix to zero almost surely, and the inverse on the orthogonal complement is eventually bounded. The strong law then gives the claim.

\paragraph{Step 1. Preserve incentives within each message.}
Write $r=x_i$, $u=U_i$, $z=T_{-i}$, and let $p(r,u,z)$ be the current density relative to $F_i(dr)\,du\,Q(dz)$, where $Q=\bigotimes_{j\ne i}(F_j\otimes du_j)$. In particular,
\[
 \int p R_i\,dQ=0\quad\text{for a.e. }(r,u),\qquad
 \int p v\,du\,dQ=0\quad\text{for a.e. }r.
\]
Independently of $r$, draw $B$ iid uniforms $u_b$. For each $b$ draw $N$ iid columns $z_{bk}$ from $Q$, all draws independent. Subscripts $bk$ denote evaluation at $(r,u_b,z_{bk})$. Within each group $b$, correct the constant $1$ using $g_{bk}=p_{bk}R_{i,bk}$ with the uniform empirical measure over $k$. The resulting $l_{bk}$ satisfy
\[
 |l_{bk}|\leq1,\qquad \sum_k p_{bk} R_{i,bk}l_{bk}=0 .
\]
For fixed $B$, almost surely for almost every row, $\max_{b,k}|l_{bk}-1|\to0$ as $N\to\infty$. In particular,
\[
 d_b^N=\frac1N\sum_k p_{bk}l_{bk}\ \longrightarrow\
 d(r,u_b)=\int p(r,u_b,z)\,Q(dz).
\]

\paragraph{Step 2. Impose privacy across messages.}
Correct $v_b=v(r,u_b)$ on the $B$ groups with the scalar constraint $g_b=d_b^N$, obtaining $v_b^*$. Put $q_{bk}=l_{bk}v_b^*$. Then
\begin{equation}\label{eq:acrows}
 |q_{bk}|\leq1,\quad
 \sum_k p_{bk}R_{i,bk}q_{bk}=0\quad(\text{each }b),\qquad
 \sum_{b,k}p_{bk}q_{bk}=0.
\end{equation}
For fixed $B$ the second correction converges to the one computed with $d(r,u_b)$ as $N\to\infty$. If all limiting weights vanish, the sampled densities are themselves all zero almost surely, so this also holds in that case. As $B\to\infty$, the limiting correction vanishes uniformly over $b$ by the empirical correction argument and $\int d(r,u)v(r,u)\,du=0$. Consequently,
\[
 \lim_{B\to\infty}\lim_{N\to\infty}
 \E_{\rm ref}\int\frac1{BN}\sum_{b,k}p_{bk}|q_{bk}-v_b|^2\,dF_i=0 .
\]
Indeed, exchangeability reduces the expectation to entry $(1,1)$, dominated by $4p_{11}$ in both limits. Choose $B$ large and then $N$ large.

\paragraph{Step 3. Correct the columns.}
Choose sign functions $e_m(r)$ such that $\int e_m(r)g(r)\,dF_i(r)\to0$ for every $g\in L^1(F_i)$. Such signs can be constructed by repeatedly dividing each cell into equal-probability halves, as in the proof of \eqref{eq:weak-signs}. For the fixed finite array apply the bounded correction to $e_m$ under $F_i$ with vector
\[
 g(r)=\big(p_{bk}q_{bk}(1,(R_{j,bk})_{j\ne i})\big)_{b,k}.
\]
This vector is integrable for almost every draw. The corrected sign $e_m^*$ satisfies $\|e_m^*-e_m\|_\infty\to0$ for each such array. Put $w_{bk}=e_m^*q_{bk}$. The two identities in \eqref{eq:acrows} survive multiplication by the common row factor. For every column we also have
\[
 \int p_{bk}w_{bk}(1,(R_{j,bk})_{j\ne i})\,dF_i=0 .
\]
Dominated convergence makes the additional weighted squared error arbitrarily small for large $m$.

\paragraph{Step 4. Average the fictitious draws.}
Define $w(r,u,z)$ by setting $u_1=u$, $z_{11}=z$ in the array and integrating $w_{11}$ over all remaining reference draws. In particular, the other $N-1$ columns of group 1 use that same $u$. All corrections are equivariant under group permutations and within-group permutations, since permuting the coordinates of $g$ does not change the corrected sign. For any bounded test $\phi(r,u)$,
\[
 \E[\phi R_i w]=
 \E_{\rm ref}\int\frac1{BN}\sum_{b,k}
 \phi(r,u_b)p_{bk}R_{i,bk}w_{bk}\,dF_i=0 .
\]
Testing the second row identity with a function of $r$ gives $\E[w\mid r]=0$. The column identities give $\E[w\mid u,z]=0$ and $\E[R_jw\mid u,z]=0$ for $j\ne i$. Since $T_j$ is a component of $z$, these imply all remaining constraints in \eqref{eq:acbit}. Jensen's inequality and the two weighted error estimates give the desired approximation. This proves the claim for an additional binary public signal.

\paragraph{Decoding.}
Repeatedly consider the countably many events $A=\{U_i\leq q\}$ for all players and rational $q\in(0,1)$, targeting each infinitely often. At stage $k$, with $\mathcal G=\sigma(x_i,D_1,\ldots,D_{k-1})$, set $p_A=\Pr(A\mid\mathcal G)$ and $v=\1_A-p_A$. Apply \eqref{eq:acbit} separately at each history with $\eta=2^{-k}$. Since $\Prb(D_k=1\mid\mathcal G)=\Prb(D_k=-1\mid\mathcal G)=1/2$, the new posterior is
\[
 p_A^{\prime}=p_A+D_k\E[\1_A w\mid\mathcal G].
\]
The $L^2$ norm of the posterior increment is at least
$\|p_A(1-p_A)\|_2-2^{-k}$, by conditional Jensen and the fact that the chosen sign is $\mathcal G$-measurable. For each event its posterior along the full sequence is a bounded martingale. Its increments converge to zero in $L^2$, so along the targeted subsequence the limiting posterior is zero or one almost surely. Hence the event itself is measurable modulo null sets given $x_i$ and the whole sequence. This recovers $U_i$ and thus $m_i$.

Finally, at each step the two realizations of the next binary public signal have equal conditional probability given the preceding announcements and $x_j$. Therefore every finite sequence of public announcements is independent of each $x_j$. The full sequence $s$ inherits this property. Martingale convergence gives $\E[R_i\mid T_i,s]=0$ from the finite-history equalities. Since $T_i$ is recoverable from $(x_i,s)$ and the binary signals are generated using only $T$ and new independent randomizations, this gives the asserted moment identity. As in Appendix~\ref{app:decoding}, encoding the sequence of independent equally probable binary signals as a uniform random variable on $[0,1]$ completes the proof. \end{proof}

\section{Application: First-Price Auction}\label{base:sec:bbm}\label{base:sec:bbmproof}

In the main text, we have seen that the equivalence result holds under monotonicity or strategic complementarities. Here we illustrate that our tools are powerful enough to obtain a related result in a game with discontinuous payoffs.

Specifically, we consider the two-bidder first-price auction with known values studied in \citet*[Section~5.4; hereafter BBM]{BBM}. Suppose that the valuations $v_1,v_2$ are independently and uniformly distributed on $[0,1]$, and bidder $i$ observes $v_i$. Bidders submit arbitrary nonnegative bids for one object, and the winner pays her own bid. Ties are broken uniformly. We restrict attention to equilibria in which no one bids higher than her own value.

BBM study how auction revenue varies with the structure of bidders' information. When each bidder observes only her own valuation, in the symmetric BNE each bidder $i$ bids $v_i/2$, yielding expected revenue $1/3$ to the seller. BBM show that the maximum expected revenue across all information structures and non-overbidding equilibria with known values is $1/2$, which can be attained while maintaining an efficient allocation. The information structure attaining this upper bound informs bidders of whether they win and selectively informs the high-value bidder about the lower valuation.

In light of their result, we ask whether this upper bound can be approached when additional information about $(v_1,v_2)$ is conveyed to bidders through privacy-preserving public communication. The earlier irrelevance results do not apply to this game, because one's payoff is discontinuous in her own bid. Nonetheless, the following proposition provides an affirmative answer.

\begin{proposition}[Revenue irrelevance]\label{base:prop:bbm}
For every $\varepsilon>0$, there is a privacy-preserving public communication policy and a pure non-overbidding BNE in the first-price auction above, with an efficient allocation and expected revenue at least $1/2-\varepsilon$. 
\end{proposition}

\subsection*{Proof of Proposition~\ref{base:prop:bbm}}
We show that the public announcement can be countably valued with Shannon entropy $O(\log(1/\varepsilon))$ bits as $\varepsilon\downarrow0$. The key is to approximate the probabilities assigned to the lower valuation intervals of the rival by rounding them down. This preserves optimal bidding and bounds the number of labels needed to encode the recommendations.
\paragraph{Revenue upper bound.} Ignoring additional information and bidding $v/2$ gives a bidder with value $v$ at least $v^2/4$ in expected surplus conditional on $v$, since her opponent never overbids. Integrating gives at least $1/12$ per bidder. Total surplus is at most $2/3$, so revenue is at most $1/2$.

Fix $N$ and $h=1/N$. Partition $[0,1]$ into cells $C_k=[(k-1)h,kh)$ (include $1$ in the last cell). Let $K_i$ be the cell containing $v_i$ and $T_i=(v_i-(K_i-1)h)/h$. The cell indices are independent and uniformly distributed on $\{1,\ldots,N\}$. The normalized positions $T_1,T_2$ within the cells are independent and uniformly distributed on $[0,1]$, and are independent of the cell indices. Endpoint conventions concern null events only.

Choose an integer $1\le m<N$, let $\gamma=mh$, and take $0<\kappa<1/2$, $\eta=\kappa/4$. Take $h,\gamma,\kappa\to0$ along a sequence with $h/(\gamma\kappa)\to0$. For the construction impose $\gamma<1/4$, $h\le (1-\eta)\gamma\kappa$, and $(1-\kappa)\gamma/(2h)\ge 2$. First announce
\[
 D=\one_{\{\min(|K_1-K_2|,N-|K_1-K_2|)\le m\}}.
\]
Because $2m<N$, for either bidder and every own valuation, the event $D=1$ has conditional probability $p=(2m+1)h$. Thus $D$ is independent of each valuation. On $D=0$, the cell order determines the value order, with a gap of at least $\gamma$ between the valuations. The complete public announcement is $(D,s)$, where the additional message $s$ is specified separately for the cases $D=0$ and $D=1$. We refer to $D=0$ as the separated branch, because the two valuations differ by at least $\gamma$.

\paragraph{Step 1: finite recommendations on the separated branch.}
Condition on $D=0$ and on a bidder being the high-value bidder with cell $k$. The rival's cell is uniform on the consecutive cells $q+1,\ldots,k-m-1$, where $q=\max\{0,k-N+m\}$. Let $\lambda=qh$, $L=k-m-1-q$ and $v_0=(k-1)h-\lambda$. Necessarily $L\ge1$ and $v_0\ge\gamma$. Subtracting $\lambda$ from both valuations and bids leaves the surplus from winning unchanged. In these translated coordinates the rival's cell index is uniform on $\{1,\ldots,L\}$, and the rival's value is at most $Lh=v_0-\gamma$. The low-value bidder receives the message $\mathrm{lose}$ and is instructed to bid her actual valuation. The high-value bidder receives a message $l\in\{l_0,\ldots,L\}$ and is instructed to bid $\lambda+b_l$, where $b_l=lh$ and
\[
 l_0=\min\left\{L,\left\lfloor\frac{(1-\kappa)v_0}{2h}\right\rfloor\right\},\qquad b_0=l_0h.
\]
The restrictions ensure $l_0\geq1$. Put $Q=N^2$. For each rival cell, introduce $Q$ equally probable labels, which we call tickets, and assign them to recommendations in descending order of the recommendation index. At step $l>l_0$, let $P_l$ be the remaining number in each cell $1,\ldots,l$, starting with $P_L=Q$. Set
\[
 d_l=\frac{4(1-\kappa)(v_0-b_l)}{v_0^2},\qquad
 \alpha_l=1-(l-1)d_lh,\qquad
 u_l=\left\lfloor\frac{P_l d_lh}{\alpha_l}\right\rfloor .
\]
Since $d_lb_l\leq1-\kappa$, we have $\alpha_l\geq\kappa+d_lh$. Assign to recommendation $l$ all $P_l$ tickets in cell $l$ and $u_l$ tickets in each lower cell, leaving $P_{l-1}=P_l-u_l>0$ in each. With $w_l=P_l+(l-1)u_l$ tickets assigned, rounding gives
\begin{equation}\label{eq:ticketerror}
 0\leq d_lh w_l-u_l=P_ld_lh-\alpha_l u_l<\alpha_l\leq1.
\end{equation}
Thus each lower cell has posterior probability $u_l/w_l\leq d_lh$ and cell $l$ has probability at least $\alpha_l\geq\kappa$. Assign the remaining tickets to $l_0$, whose posterior is uniform on the first $l_0$ cells. This also covers $l_0=L$.

The designer draws a uniform ticket in the realized rival cell. The resulting recommendations $\ell_i^{\rm rec}$ depend only on cells and randomization. Each high bid covers every possible low valuation and leaves surplus at least $\gamma$.

\paragraph{Step 2: finite public encoding on the separated branch.}
We work under the conditional prior on $D=0$. Choose a countable partition $\{[s_j,t_j)\}_j$ of $(0,1)$, modulo endpoints, with
\begin{equation}\label{base:eq:bbm-smallintervals}
 t_j-s_j\le\eta\min\{s_j,1-t_j\}.
\end{equation}
For example, partition $(0,1/2)$ into intervals with successive endpoints in geometric progression of ratio $1+\eta$, starting from $1/2$ and going toward zero, and reflect the partition on $(1/2,1)$. Let $J_i$ be the index of the subinterval containing $T_i$, and let $U_i$ denote the position of $T_i$ within that subinterval, normalized to lie in $[0,1]$:
\[
 U_i=\frac{T_i-s_{J_i}}{t_{J_i}-s_{J_i}}.
\]
Then the $U_i$ are uniformly distributed on $[0,1]$; $J_1,J_2$ are mutually independent, with $\Prob(J_i=j)=t_j-s_j$, and independent of the cell indices, ranks, and recommendations. This decomposition uses the original valuations, not an added randomization observed privately by a bidder.

Given $K_i=k$ and $D=0$, the rival's cell is uniform over $N-2m-1$ cells. Each cell pair uses $Q$ equally likely tickets. Thus $M=(N-2m-1)Q\leq N^3$ is a common denominator for
\[
 p_{ik}(b)=\Prb(\ell_i^{\rm rec}=b\mid K_i=k,D=0).
\]
For each $i,k$, partition $\{0,\ldots,M-1\}$ into sets $B_{ik}(b)$ of sizes $Mp_{ik}(b)$. Given the cells and recommendations, draw $L_i$ uniformly from $B_{iK_i}(\ell_i^{\rm rec})$, independently across bidders and independently of the within-cell coordinates. Only nonempty sets are used. Announce the pair $s=(S_1,S_2)$, where
\[
 S_i=(L_i+\lfloor M U_i\rfloor)\bmod M.
\]
Bidder $i$ subtracts her own key modulo $M$ and recovers her recommendation from the set containing $L_i$.

Conditional on $v_i$ and $D=0$, $L_i$ is uniform because each recommendation's probability equals its set's relative size. Hence $S_i$ is uniform. Even given both cells, both recommendations, both labels and $v_i$, the rival's key is uniform, so $S_{-i}$ is uniform independently of this information. Thus the pair is independent of $v_i$ on this branch. Moreover, the label within a recommendation set carries no further information about the rival's cell. The high bidder therefore retains exactly the cell posterior in Step 1.

Conditioning additionally on any rival cell with positive posterior probability leaves the distribution of $J_{-i}$ unchanged because neither the labels nor the keys use it. Hence the rival's coordinate $T_{-i}$ assigns mass $t_j-s_j$ to each interval $[s_j,t_j)$. The conditional cumulative distribution function $H$ of $T_{-i}$ satisfies
\begin{equation}\label{base:eq:bbm-tail}
 |H(t)-t|\le\eta\min\{t,1-t\},\quad
 H(t)\le(1+\eta)t,\quad
 1-H(t)\ge(1-\eta)(1-t).
\end{equation}
At interval boundaries $H(t)=t$; within interval $j$ both $H(t)$ and $t$ lie between $s_j$ and $t_j$, giving \eqref{base:eq:bbm-tail} by \eqref{base:eq:bbm-smallintervals}. The conditional distribution may have atoms inside these intervals, but the endpoints of the original valuation cells have conditional probability zero almost surely since they have prior probability zero.

\paragraph{Step 3: exact incentives on the separated branch.}
Define pure bidding strategies $\sigma_i(t_i)$ following the decoded messages, with $t_i$ consisting of valuation and public announcement. The low bidder optimally bids her value and loses: the high bid covers her valuation, so winning with positive surplus is impossible. The high bidder wins a.s. at the prescribed bid, since the endpoints of the original valuation cells have probability zero. In translated coordinates write $v=v_i-\lambda\geq v_0$ and bid $\lambda+b$. Her payoff is $v-b_l$. Bids below $\lambda$ cannot win; for $0\leq b<b_l$ the deviation payoff is at most $(v-b)F(b)$, where $F(b)=\Prob(v_{-i}-\lambda\leq b\mid v_i,s,D=0)$. This is an upper bound because even if a tie occurs at that bid, its probability of winning is at most one.

For $l>l_0$ and $0\le b\le b_l-h$, the prescribed lower-cell masses and \eqref{base:eq:bbm-tail} imply $F(b)\le (1+\eta)d_lb$. Thus
\[
 (v_0-b)F(b)\le (1+\eta)d_l\frac{v_0^2}{4}
 =(1+\eta)(1-\kappa)(v_0-b_l)\le v_0-b_l.
\]
For $b_l-h<b<b_l$, the top cell has probability at least $\kappa$, and \eqref{base:eq:bbm-tail} implies
\[
 1-F(b)\ge\frac{(1-\eta)\kappa}{h}(b_l-b).
\]
Hence
\begin{align*}
 (v_0-b_l)-(v_0-b)F(b)
 &=(v_0-b)(1-F(b))-(b_l-b)\\
 &\ge(b_l-b)\left[\frac{(v_0-b)(1-\eta)\kappa}{h}-1\right]\ge0,
\end{align*}
where the last inequality uses $v_0-b\ge\gamma$ and $h\le(1-\eta)\gamma\kappa$.
For the base recommendation $l_0$ the uniform lower-cell probabilities and \eqref{base:eq:bbm-tail} yield $1-F(b)\ge(1-\eta)(b_0-b)/b_0$ for $0\le b<b_0$. Consequently,
\[
 (v_0-b_0)-(v_0-b)F(b)
 \ge (b_0-b)\left[\frac{(v_0-b)(1-\eta)}{b_0}-1\right]\ge0,
\]
using $b_0\le(1-\kappa)v_0/2$ and $(1-\eta)(1+\kappa)\ge1-\kappa$.
The comparisons extend to $v\geq v_0$ because the sure-winning payoff advantage is increasing in $v$ with slope $1-F(b)\geq0$. Higher bids cannot improve on a sure win; overbids give nonpositive surplus. Hence obedience is exact for all bids, even with atoms and uniform tie-breaking.

\paragraph{Step 4: exact equilibrium on the remaining branch.}
On $D=1$, announce the difference $d=(K_2-K_1)\bmod N$. Conditional on $D=1$, this is independent of each valuation, and each bidder can recover the other's cell from her own cell and $d$. When $d=0$, the two valuations are independent uniforms within their common cell, say $[a,a+h]$. Bidding $(v_i+a)/2$ is the usual symmetric equilibrium for this conditional auction; it is efficient and does not involve overbidding.

For every $d\ne0$, write each $T_i$ in binary and announce the first position $R$ at which the two binary digits agree (choose arbitrary conventions on null events). Conditional on either bidder's valuation and $d$, the rival's within-cell coordinate is uniform, so $\Prob(R=r\mid v_i,d)=2^{-r}$ for $r\ge1$. In particular, $R$ is finite almost surely and this additional announcement is independent of either valuation conditional on $d$. It is important that we make this announcement for every nonzero $d$, not only when the original cells are adjacent on the line.

Given $R$ and own digits, each bidder knows the rival's first $R$ digits (opposite before $R$, equal at $R$); the rival is uniform in that dyadic subinterval. The subintervals have length $s=h2^{-R}$ and a gap at least $s$: adjacency across original cell boundaries would require all ones in the lower subinterval and all zeros in the upper, contradicting agreement at $R$.

Let the lower subinterval be $[a,b]$, where $b-a=s$. Let the low-value bidder bid her own valuation and the high-value bidder bid $b$; both can identify their roles and the relevant endpoints. The high-value bidder's valuation $v$ satisfies $v\ge b+s$. Against a bid $t\in[a,b]$ her payoff is $(v-t)(t-a)/s$, which is nondecreasing in $t$ because $v+a-2t\ge v-b-s\ge0$. Bids below $a$ cannot win, and higher bids reduce the surplus from a sure win. Thus bidding $b$ is optimal; the low-value bidder cannot obtain positive surplus by deviating. The allocation is efficient and neither bidder overbids.

The conditional law of $(d,R)$ (only $d$ if $d=0$) given either valuation and $D=1$ is independent of that valuation. Together with Step 2 and the privacy of $D$, this proves exact privacy. The strategies form a pure non-overbidding BNE with efficient allocation on both branches. The only component of the announcement that can take arbitrarily large values is the digit position $R$. Its conditional entropy given $D=1$ and any nonzero $d$ is $\sum_{r\geq1}2^{-r}r=2$ bits. Since the separated branch has at most $M^2$ messages and $d$ has at most $N$ values, the entropy in bits satisfies
\[
 H(D,s)\leq 1+(1-p)\,2\log_2 M+p(\log_2 N+2)\leq 3+6\log_2 N.
\]

\paragraph{Step 5: revenue approximation.}
Fix bidder $i$'s valuation $v$ and condition on the event $G_i$ that she is the high bidder on $D=0$, whenever it has positive probability. The $LQ$ tickets are equiprobable. Write $w_{l_0}=l_0P_{l_0}$ and put
\[
 c=(1-\kappa)\left[1-\left(\kappa+\frac{2h}{\gamma}\right)^2\right]>0
\]
for sufficiently small parameters. If $l>l_0$ occurs, $b_0$ is the grid floor of $(1-\kappa)v_0/2$. Since $v_0\geq\gamma$,
\[
 (v_0-b_0)d_l b_0
 =(1-\kappa)\frac{4b_0(v_0-b_0)}{v_0^2}(v_0-b_l)
 \geq c(v_0-b_l).
\]
By \eqref{eq:ticketerror}, $d_lb_0w_l\leq l_0(u_l+1)$. Summing over higher recommendations and adding the base recommendation gives
\[
 c\sum_{l=l_0}^L w_l(v_0-b_l)
 \leq(v_0-b_0)\left[w_{l_0}+l_0\sum_{l>l_0}u_l+l_0(L-l_0)\right].
\]
The first two terms in brackets count exactly the $l_0Q$ tickets in the first $l_0$ cells. The last term divided by $LQ$ is at most $N/Q=h$. Since $v-\lambda<v_0+h$, the conditional expected surplus is at most
\[
 h+\frac{v_0-b_0}{c}\left(\frac{l_0}{L}+h\right).
\]
Now $\Prob(G_i\mid v_i=v)=Lh$ by independence of valuations. Multiplying by this probability, and using $v_0\leq v$, gives
\[
 \E[\one_{G_i}(v_i-b_i)\mid v_i=v]
 \leq h+\frac{h}{c}+\frac{(v_0-b_0)b_0}{c}
 \leq h+\frac{h}{c}+\frac{v^2}{4c}.
\]
The final bound also holds when $G_i$ is impossible. The low bidder earns zero, and total bidder surplus on $D=1$ is at most one. Integrating and using efficiency gives expected revenue at least
\[
 \frac12-\left[\frac{1/c-1}{6}+2h(1+1/c)+p\right].
\]
Take $N=r^4$, $m=r^3$ and $\kappa=1/r$ for integers $r$ sufficiently large. Then $\gamma=1/r$, $h/(\gamma\kappa)=r^{-2}$ and all restrictions hold. The bracket is $O(1/r)$. Taking $r=\lceil C/\varepsilon\rceil$ for a sufficiently large constant $C$ gives the desired revenue with at most $3+24\log_2 r$ bits of Shannon entropy. This proves Proposition~\ref{base:prop:bbm}. \hfill$\square$

\section{Irrelevance with a Partially Informed Designer}
\label{app:partialadversarial}

We consider the partially informed designer introduced in the last section of the main text. Write $z_i=(x_i,y_i)$, $z=(z_i)_i$, and $\xi=(\omega,x,y)$. The designer observes $(\omega,x)$ but not $y$. Thus, unrestricted private communication allows any kernel $\pi(dm\mid\omega,x)$, and public communication uses a kernel $K(ds\mid\omega,x)$. Player $i$'s information is $t_i=(z_i,m_i)$ under private communication and $t_i=(z_i,s)$ under public communication. As in \eqref{base:eq:privacy}, privacy means $s\ind x_i$ for every $i$; we do not require $s$ to be independent of $(x_i,y_i)$. Define $V(\rho)$ as in Section~\ref{sec:generaladversarial}, taking the infimum over all BNE, including mixed equilibria.

\subsection{Approximating conditional expectations}\label{app:partialprojections}

Suppose no player can predict another player's observed type exactly with positive probability. Equivalently, suppose
\begin{equation}\label{eq:singlehidden}
 P_{x_j\mid z_i}\ \text{is atomless almost surely for every }i\ne j.
\end{equation}
This permits a common continuous signal independent of $x$. A player may even know a function of several other types. For example, let $x_1,x_2,x_3$ be independent uniforms on $[0,1]$, let $y_1=(x_2+x_3)\bmod 1$, and take the other $y_i$ constant. Given $z_1$, each of $x_2,x_3$ remains uniform although their joint distribution is singular.

\begin{lemma}[Conditional atomlessness and approximation]\label{lem:partialprojections}
Maintain Assumption~\ref{ass:records}. Under \eqref{eq:singlehidden}, every unrestricted private communication policy $\pi$ admits a sequence of finite-valued privacy-preserving public signals $s_k$ generated given $(\omega,x,m)$ on a common extension of the benchmark law. For every player $i$ and every $H\in L^2(P_{\xi,m})$ the same sequence satisfies
\begin{equation}\label{eq:partialprojections}
 \big\|\E[H\mid z_i,s_k]-\E[H\mid z_i,m_i]\big\|_2\longrightarrow0.
\end{equation}
Conversely, \eqref{eq:singlehidden} is necessary for this property to hold for every $\pi$ if, for each $j$,
\begin{equation}\label{eq:passivedomination}
 P_{y_j\mid\omega,x}\ll P_{y_j\mid x_j}\quad\text{almost surely}.
\end{equation}
This additional condition holds, for example, when the unobserved signals are countably valued or have conditional densities relative to a fixed sigma-finite measure.
\end{lemma}

\begin{proof}
\emph{Sufficiency.} Fix finitely many bounded random variables $H$ whose conditional expectations we wish to approximate, and fix an error tolerance. For each $i,H$ write $g_i=\E[H\mid z_i,m_i]$ and $R_i=H-g_i$. By martingale convergence, if $\ell_i$ records the cell of a sufficiently fine finite partition containing $m_i$, each $g_i$ can be approximated in $L^2$ by a bounded function of $(z_i,\ell_i)$. Draw $m$ under $\pi$ and use the finite sequences of binary announcements constructed in Appendix~\ref{app:decoding}, taking $\zeta=\ell$ and imposing no moment constraints. We choose the encryption keys so as to make the probability of decoding error small and keep the conditional expectation of each residual $R_i$ close to zero.

\emph{Choice of signs.} When generating a binary signal intended to convey information to player $j$, let $h$ denote the sequence of previous binary public announcements and $v=v(h,x_j,\ell_j)$ the signal bias prior to encryption and correction. There exist signs $e_d(x_j)$ satisfying \eqref{eq:weak-signs} for $F_j$ and
\[
 \|\E[e_d(x_j)R_i v\mid z_i,\ell_i,h]\|_1\longrightarrow0
 \qquad(i\ne j)
\]
for all the random variables under consideration. Indeed, $x_j$ remains conditionally atomless given $D=(z_i,\ell_i,h)$ because the additional variables are finite. For each cell of a refining finite partition $\mathcal P$ of $X_j$, independently draw a sign taking the values $-1$ and $1$ with equal probability. For bounded $U$, expectation over the signs gives
\[
 \E_e\|\E[e(x_j)U\mid D]\|_2^2
 =\sum_{C\in\mathcal P}\|\E[\1_{\{x_j\in C\}}U\mid D]\|_2^2
 \leq\|U\|_\infty^2\,\E\sum_{C\in\mathcal P}\Prb(x_j\in C\mid D)^2.
\]
For partitions generating the Borel sigma-field, the sum is the conditional probability that two independent conditional draws fall in the same cell. It decreases to zero almost surely. Use $U=R_i v$ and also take $D$ constant for a countable dense family of bounded tests in $L^1(F_j)$. Choose signs for which the sum of the squared errors tends to zero for progressively larger finite lists of these random variables. By density, the resulting sequence satisfies both convergence requirements.

The proof of Lemma~\ref{lem:localcorrection} uses only the convergence property in \eqref{eq:weak-signs} when choosing the signs in the column correction (ii). Hence for any $\eta>0$ we may simultaneously make the displayed conditional $L^1$ norms less than $\eta$ and choose an admissible bias $w$ with $\|w-e_d v\|_2<\eta$. The signs are selected for the distribution of the current history before generating the next binary signal. The conditional probability rule for the next announcement uses only $(x,\ell,h)$. Since $w$ is admissible, it preserves privacy exactly.

\emph{Accumulated error.} Set $\mathcal D_i=\sigma(z_i,\ell_i,h)$ and $L_i(h)=\|\E[R_i\mid\mathcal D_i]\|_1$. Initially $L_i=0$. For the next binary signal $B$, summing over its two values gives
\[
 L_i(h,B)=\tfrac12\sum_{b=\pm1}
 \|\E[R_i(1+bw)\mid\mathcal D_i]\|_1.
\]
Replacing $w$ by $e_dv$ changes this expression by at most $\eta\|R_i\|_2$. For $i=j$ the replacement yields exactly $L_i(h)$ because $e_dv$ is $\mathcal D_j$-measurable and $1\pm e_dv\geq0$. For $i\ne j$ it yields at most $L_i(h)+\eta$ by the choice of signs. Thus each additional binary signal increases the error by at most $\eta(1+\|R_i\|_2)$.

Fix the number of binary announcements for the desired decoding accuracy using \eqref{eq:block-error}, and then choose the correction errors sufficiently small. Let $s$ denote the resulting sequence of binary public announcements. Then $\|\E[R_i\mid z_i,s]\|_1\leq L_i(s)$ is arbitrarily small, and boundedness gives the same conclusion in $L^2$. Substituting decoded labels in the bounded approximations to $g_i$ adds arbitrarily little $L^2$ error. Since conditional expectation given $(z_i,s)$ minimizes squared approximation error among functions of this information, $\|\E[g_i\mid z_i,s]-g_i\|_2$ is also small. Adding the two bounds establishes the result for the chosen finite list of random variables.
The benchmark space is standard Borel, so bounded functions contain a countable dense subset of $L^2(P_{\xi,m})$. At step $k$ apply the construction to the first $k$ tests with tolerance $1/k$, drawing the signals independently conditional on $(\xi,m)$ on a common extension. Neither of the two conditional expectation operators increases the $L^2$ norm, so convergence extends to every $H$ along this same sequence.

\emph{Necessity under \eqref{eq:passivedomination}.} If \eqref{eq:singlehidden} fails, some measurable $f$ satisfies $\Prb(A)>0$ for $A=\{x_j=f(z_i)\}$ and $i\ne j$. To see this, embed $X_j$ as a Borel subset of $[0,1]$. Every atom spans a nonempty interval of quantile levels, so one of the conditional quantiles at rational levels predicts $x_j$ with positive probability. Use a fixed default outside the embedded space.

Work first under $P^A=P(\cdot\mid A)$. By \eqref{eq:passivedomination},
\[
 P^A_{\omega,x,y_j}\ll P^A_{\omega,x}P_{y_j\mid x_j}.
\]
Indeed, conditioning on $A$ reweights the conditional law of $y_j$ given $(\omega,x)$ wherever $\Prb(A\mid\omega,x)>0$. Let $r$ be this density relative to the displayed reference law and choose $C\geq1$ with $P^A(r\leq C)>1/2$.

Under the original law send only player $j$ an independent uniform message $M$ on $\{1,\ldots,N\}$, where $N>2C/\Prb(A)$. If \eqref{eq:partialprojections} held, applying it to the indicators $\1_{\{M=b\}}$ for player $j$ would yield decoders $d_k(x_j,y_j,s_k)$ with error tending to zero, by choosing a most likely message. Their error also vanishes under $P^A$.

Given $(z_i,s_k)$, player $i$ can guess $x_j$ by $f(z_i)$, draw a substitute signal from $P_{y_j\mid x_j=f(z_i)}$, and use $d_k$. Let $q_k(b\mid z_i,s_k)$ be the resulting guess probabilities. On $A$ the guessed type is correct. Extending both laws in the display by the same uniform message and kernel for $s_k$ given $(\omega,x,M)$ leaves the density $r$ unchanged. Thus
\[
 \E[q_k(M\mid z_i,s_k)]\geq
 \frac{\Prb(A)}{C}P^A(r\leq C,\ d_k(x_j,y_j,s_k)=M).
\]
The lower limit exceeds $1/N$. Yet \eqref{eq:partialprojections} applied to the same indicators for player $i$ implies that each posterior probability converges in $L^1$ to $1/N$. Every such guessing rule must therefore have success probability converging to $1/N$, a contradiction.
\end{proof}

\paragraph{Why the converse needs a qualification.}
Let $x_1,x_2,\omega$ be independent uniforms, $y_1=x_2$ and $y_2=\omega$. Player 1 knows $x_2$ exactly, but the designer and player 2 share another continuous variable, $\omega$. For any private policy repeat the sufficiency proof with observed types $(x_1,\omega)$ and additional information $x_2$ for both players. Their full information is unchanged and \eqref{eq:singlehidden} holds in these coordinates. To retain privacy for the original $x_2$, take $\zeta=(x_2,\ell)$ in the construction of the binary signals. Condition \eqref{eq:markdom} follows from independence and finiteness of $\ell$, and \eqref{eq:loc-fair1} ensures $s_k\ind x_2$. The designer observes all three variables. Thus \eqref{eq:partialprojections} holds for every policy even though the original \eqref{eq:singlehidden} fails.

\subsection{Adverse Equilibrium Selection}

For general games the argument in Appendix~\ref{app:generaladversarial} uses the stronger joint restriction
\begin{equation}\label{eq:partialadversarialtypes}
 P_z\ll\bigotimes_i P_{z_i}.
\end{equation}
Marginalizing and using atomlessness of $F_j$ gives \eqref{eq:singlehidden}. The converse fails for the common continuous signal above when there are at least two players. Under Assumption~\ref{ass:records}, \eqref{eq:partialadversarialtypes} holds automatically for countably valued $y_i$, since the joint law is dominated by the product of the $F_i$ and full-support discrete measures on the $Y_i$. Call a private communication policy absolutely continuous if
\begin{equation}\label{eq:partialadversarialAC}
 P_t\ll\bigotimes_i P_{t_i},\qquad t_i=(z_i,m_i).
\end{equation}
By the same domination argument, \eqref{eq:partialadversarialtypes} implies \eqref{eq:partialadversarialAC} for any finite or countable private message spaces. Conversely, \eqref{eq:partialadversarialAC} implies \eqref{eq:partialadversarialtypes} by marginalization.

\begin{theorem}[Adversarial irrelevance with a partially informed designer]\label{thm:partialadversarial}
Maintain Assumption~\ref{ass:records} and \eqref{eq:partialadversarialtypes}. Suppose that each $A_i$ is a nonempty compact metric space, the players' payoffs are bounded, jointly measurable, and continuous in $a$ for almost every $\xi$, and the designer's payoff is bounded, jointly measurable, and lower semicontinuous in $a$ for almost every $\xi$. For every private communication policy $\pi$ satisfying \eqref{eq:partialadversarialAC} and every $\varepsilon>0$, there is a finite-valued privacy-preserving public communication policy $K$, depending only on $(\omega,x)$, such that
\[
 V(K)\geq V(\pi)-\varepsilon.
\]
Consequently, the suprema of $V$ over absolutely continuous private communication policies, finite-valued private communication policies, and finite-valued privacy-preserving public communication policies coincide. The BNE sets of all these policies are nonempty and the infima defining their values are attained.
\end{theorem}

\begin{proof}
Appendix~\ref{app:generaladversarial} proves the guarantee and the value equalities allowing additional information $y_i$ under \eqref{eq:partialadversarialtypes} and \eqref{eq:partialadversarialAC}. The auxiliary player's moment restrictions give exact independence from the finite information used in the proof even when it includes unobserved types. The designer draws the private messages given $(\omega,x)$ and then draws the public signal given $(x,m)$.
\end{proof}

\paragraph{Finite public signals and ICR.}
Under Assumption~\ref{ass:records} and \eqref{eq:singlehidden}, Proposition~\ref{prop:icr}(ii) extends to the partially informed designer. Indeed, Lemma~\ref{lem:partialprojections} gives \eqref{eq:icrprojection} for the private benchmark with $t_i=(z_i,m_i)$ and $\mathcal J_i^k=\sigma(z_i,s_k)$. The proof of \eqref{eq:icrexcess} thus applies without any equilibrium existence assumption.

\begin{corollary}[Strategic complementarities]\label{cor:partialadversarialmonotone}
Maintain Assumption~\ref{ass:records}, \eqref{eq:singlehidden}, and the payoff assumptions of Theorem~\ref{thm:partialadversarial}. Suppose in addition that each $A_i$ is a nonempty compact subset of $\R$, the players' payoffs have increasing differences, and the designer's payoff is nondecreasing in $a$. For every unrestricted private communication policy $\pi$, not necessarily satisfying \eqref{eq:partialadversarialAC}, and every $\varepsilon>0$, there is a finite-valued privacy-preserving public communication policy $K$, depending only on $(\omega,x)$, such that $V(K)\geq V(\pi)-\varepsilon$. Consequently, the supremum of the designer's guaranteed payoff under unrestricted private communication equals its supremum over finite-valued privacy-preserving public communication policies. The same conclusion holds for a nonincreasing designer payoff.
\end{corollary}
\begin{proof}
Use the public policies just constructed. The proof of Lemma~\ref{lem:monotonefiniteprivate} applies directly by \eqref{eq:icrexcess}. The reverse value inequality follows by sending the same public signal privately to all players.
\end{proof}

\begin{corollary}[Irrelevance with a unique equilibrium]\label{cor:partialadversarialunique}
Maintain Assumption~\ref{ass:records}, \eqref{eq:singlehidden}, and the action and player payoff assumptions of Theorem~\ref{thm:partialadversarial}. Suppose $\pi$ induces a unique BNE, which is pure. The conclusions of Corollary~\ref{cor:finiteunique} hold if either $\pi$ satisfies \eqref{eq:partialadversarialAC} or each $A_i$ is a compact subset of $\R$ and payoffs have increasing differences.
\end{corollary}
\begin{proof}
Under \eqref{eq:partialadversarialAC}, marginalization gives \eqref{eq:partialadversarialtypes}. Apply the proof of Corollary~\ref{cor:finiteunique} with $z_i$ in place of $x_i$ and Theorem~\ref{thm:partialadversarial} in place of Theorem~\ref{thm:generaladversarial}. In the enlarged state $(\xi,m)$ the designer observes $(\omega,x,m)$. The objective $-d_A(a,a^*(z,m))$ may depend on unobserved $y$. The designer implements the construction by drawing $m$ given $(\omega,x)$ and then the public signal given $(\omega,x,m)$.

Under increasing differences use \eqref{eq:icrexcess} as in Corollary~\ref{cor:partialadversarialmonotone}. Uniqueness makes the limiting sets singletons, so the two-sided bound in the proof of Corollary~\ref{cor:finiteunique} applies.
\end{proof}

\subsection{Exact Irrelevance with Finite Unobserved Types}\label{app:partialfinite}

We now establish the exact irrelevance result described in the last section of the main text. Unlike Theorem~\ref{thm:partialadversarial}, this result concerns the implementation of a particular equilibrium outcome, and does not restrict the private communication policy to satisfy \eqref{eq:partialadversarialAC}.

\begin{theorem}[Exact irrelevance with finite unobserved types]\label{thm:partialfinite}
Maintain Assumption~\ref{ass:records}. Suppose that each $Y_i$ and each $A_i$ is finite, and that players' payoffs are bounded and measurable. Then every BNE outcome under an unrestricted private communication policy can be attained by a pure-strategy BNE under a privacy-preserving public communication policy. Hence the sets of BNE outcomes attainable under unrestricted private communication and privacy-preserving public communication coincide.

If the action sets are ordered and payoffs have increasing differences, every unrestricted private policy admits a single privacy-preserving public policy reproducing the joint law of the state and the smallest and largest equilibrium action profiles.
\end{theorem}

\begin{proof}
Consider an auxiliary Bayesian game with state $(\omega,x)$, in which player $i$ observes $x_i$ and chooses a contingent plan $\ell_i\in A_i^{Y_i}$, that is, a mapping assigning an action to each possible value of $y_i$. The designer observes $(\omega,x)$ as in the original game. Write $\ell(y)=(\ell_j(y_j))_j$. Player $i$'s payoff in the auxiliary game is
\[
 v_i(\ell,\omega,x)=\E[u_i(\ell(y),\xi)\mid\omega,x],\qquad \xi=(\omega,x,y).
\]
The action sets $A_i^{Y_i}$ are finite. Since any communication policy depends only on $(\omega,x)$, the conditional distribution of $y$ given $(\omega,x)$ is unchanged by the messages and by the random draws of contingent plans based on these messages and $x$.

Fix an unrestricted private communication policy $\pi$ and a BNE $\sigma$ of the original game, allowing mixed strategies. Under the same policy in the auxiliary game, let each player independently draw a contingent plan according to
\[
 \widetilde\sigma_i(\ell_i\mid x_i,m_i)
 =\prod_{q\in Y_i}\sigma_i(\ell_i(q)\mid x_i,q,m_i),
\]
where $\sigma_i(b\mid x_i,q,m_i)$ denotes the probability of action $b$ under the original BNE. The randomizations are independent across players. Conditional on $(\omega,x,y,m)$, the evaluated actions $\ell_i(y_i)$ have precisely the same joint distribution as the original equilibrium actions. Moreover, $\widetilde\sigma$ is a BNE of the auxiliary game. Indeed, any deviation to a contingent plan conditional on $(x_i,m_i)$ induces a feasible action deviation conditional on $(x_i,y_i,m_i)$ in the original game. Such a deviation cannot improve the player's conditional expected payoff given $(x_i,m_i)$, by the original BNE inequalities and the tower property. This argument also covers randomized deviations.

Apply Theorem~\ref{base:thm:main} to this auxiliary game and the BNE outcome induced by $(\pi,\widetilde\sigma)$. We obtain a privacy-preserving public communication policy $K(ds\mid\omega,x)$ and a pure BNE prescribing contingent plans $\widehat\ell_i(x_i,s)$, such that the joint law of $(\omega,x,\widehat\ell)$ coincides with the benchmark law of $(\omega,x,\ell)$. Since the public kernel depends only on $(\omega,x)$ and the plans depend only on $(x_i,s)$, the conditional law of $y$ given $(\omega,x,\widehat\ell)$ is the original conditional law given $(\omega,x)$. The same holds for the benchmark plans. Consequently the joint law of $(\omega,x,y,\widehat\ell(y))$ coincides with the original private BNE outcome.

It remains to show that the pure strategies $\widehat a_i(x_i,y_i,s)=\widehat\ell_i(x_i,s)(y_i)$ constitute a BNE in the original game under $K$. Fix $i$, $q\in Y_i$, and $b\in A_i$. In the auxiliary game player $i$ can deviate by changing only the action prescribed for $q$ to $b$. The BNE condition against this deviation implies
\[
 \E\big[\1_{\{y_i=q\}}\{u_i(\widehat a,\xi)-u_i(b,\widehat a_{-i},\xi)\}\mid x_i,s\big]\geq0
 \quad\text{a.s.}
\]
On the set where $\Prb(y_i=q\mid x_i,s)>0$, dividing by this conditional probability gives the original BNE inequality conditional on $(x_i,s,y_i=q)$. Since there are only finitely many $q$ and $b$, the inequalities hold for every feasible action deviation almost surely. Thus $\widehat a$ is a pure BNE in the original game. Its outcome is the desired one, and the reverse inclusion follows by sending the same public signal privately to every player.
\end{proof}

\begin{proof}[Proof of the assertion on extremal equilibria]
Order the contingent plans coordinatewise. Against any opponents' plans, the interim objective given $(x_i,m_i)$ is a sum over $q\in Y_i$. Its $q$-th term depends only on player $i$'s choice at $q$ and equals
\[
 \Prb(y_i=q\mid x_i,m_i)
 \E[u_i(\ell_i(q),\ell_{-i}(y_{-i}),\xi)\mid x_i,m_i,y_i=q],
\]
with a zero term if the probability vanishes. Thus the smallest and largest best responses select the corresponding maximizers coordinate by coordinate. A zero-probability coordinate takes the minimum or maximum, respectively, and does not affect realized play. Increasing differences make these two response maps nondecreasing in opponents' plans. Starting from the two extreme plans and evaluating at the realized $y_i$ therefore gives the original lower and upper iterations at every round. The same argument applies to public signals.

Apply Proposition~\ref{prop:icr}(i) to the finite plan game. The argument in Appendix~\ref{app:extremal} applies coordinatewise because of separability. Against the minimum surviving opponents' plans, the vector of smallest coordinate maximizers is a best response. Increasing differences exclude any smaller choice in any coordinate under every admissible conjecture, and the reverse argument gives the maximum. Thus the public kernel preserves both terminal plan profiles jointly with $(\omega,x)$. The conditional law of $y$ given $(\omega,x)$ is unchanged by these plans under either policy. Evaluating both profiles at the same $y$ proves the claim.
\end{proof}

In both assertions one may also require independence of the public signal from the realized action profile (jointly from both extremal profiles in the second assertion). Use the auxiliary player in Appendix~\ref{app:input} with the corresponding finite action vector as $U$ when applying Theorem~\ref{thm:moment} to the plans or their ICR records. The kernel still uses only observed information and the designer's own randomization.

\subsection{Monotone games with continuous unobserved information}\label{app:partialmono}

We now apply the same approximation lemma to the equilibrium first-order conditions when $y_i$ may be continuously distributed.

\begin{theorem}[Monotone games with a partially informed designer]\label{thm:partialmono}
Maintain Assumption~\ref{ass:records} and \eqref{eq:singlehidden}. Suppose the action sets and payoffs satisfy Theorem~\ref{thm:compactmono} or~\ref{thm:strongmono}. Let $a^*$ be the equilibrium actions under unrestricted private communication, restricting attention to square-integrable equilibria in the unbounded case. For every $\varepsilon>0$ there is a finite-valued privacy-preserving public policy depending only on $(\omega,x)$ whose unique equilibrium in the same class induces actions $\widehat a$ with $\|\widehat a-a^*\|_2<\varepsilon$ on a coupling with the same state. The private policy need not satisfy \eqref{eq:partialadversarialAC}.
\end{theorem}

\begin{proof}
Existence and uniqueness follow from Appendix~\ref{app:continuousproofs}. Take the signals in Lemma~\ref{lem:partialprojections} and write $\mathcal J_i^k=\sigma(z_i,s_k)$. Put $g_i=\E[\Psi_i(a^*,\xi)\mid z_i,m_i]$ and $R_i=\Psi_i(a^*,\xi)-g_i$. Applying \eqref{eq:partialprojections} coordinatewise to $a_i^*$ and $R_i$ gives
\[
 \|a_i^*-\E[a_i^*\mid\mathcal J_i^k]\|_2\longrightarrow0,
 \qquad \|\E[R_i\mid\mathcal J_i^k]\|_2\longrightarrow0.
\]
Put $b_i^k=\E[a_i^*\mid\mathcal J_i^k]$ and let $\widehat a^k$ be the public equilibrium actions. Repeating \eqref{eq:gradient-comparison} with $g$ in place of $g^*$ adds at most
\[
 \left(\sum_i\|\E[R_i\mid\mathcal J_i^k]\|_2^2\right)^{1/2}
 \|\widehat a^k-b^k\|_2
\]
to its upper bound. This tends to zero by the uniform equilibrium bound in that appendix and $\|b^k\|_2\leq\|a^*\|_2$. The same monotonicity argument gives $\|\widehat a^k-a^*\|_2\to0$.
\end{proof}

\end{document}